\documentclass[11pt,letterpaper]{article}
\usepackage[T1]{fontenc}
\usepackage{lmodern,microtype}
\usepackage{amsmath,amssymb,amsthm,mathtools}
\usepackage[margin=1in]{geometry}
\usepackage{booktabs,array,enumitem,etoolbox,xcolor}
\usepackage[font=small]{caption}
\usepackage{tikz}
\usetikzlibrary{arrows.meta,calc,fit,positioning}
\usepackage[colorlinks=true,linkcolor=blue!60!black,citecolor=green!45!black,urlcolor=blue!60!black]{hyperref}
\usepackage[capitalize,nameinlink]{cleveref}

\definecolor{ecA}{HTML}{D55E00}
\definecolor{ecB}{HTML}{0072B2}
\definecolor{ecC}{HTML}{009E73}

\newtheorem{theorem}{Theorem}[section]
\newtheorem{lemma}[theorem]{Lemma}

\newtheorem{corollary}[theorem]{Corollary}
\theoremstyle{definition}
\newtheorem{definition}[theorem]{Definition}

\AddToHook{env/lemma/begin}{\crefalias{theorem}{lemma}}
\AddToHook{env/proposition/begin}{\crefalias{theorem}{proposition}}
\AddToHook{env/corollary/begin}{\crefalias{theorem}{corollary}}
\AddToHook{env/definition/begin}{\crefalias{theorem}{definition}}
\AddToHook{env/remark/begin}{\crefalias{theorem}{remark}}

\newcommand{\NC}{\mathsf{NC}}
\newcommand{\RNC}{\mathsf{RNC}}
\newcommand{\PM}{\mathsf{PM}}
\newcommand{\WPM}{\mathsf{WPM}}
\newcommand{\QNC}{\mathsf{Quasi\text{-}NC}}
\newcommand{\polylog}{\operatorname{polylog}}
\newcommand{\Oll}{\ddot{O}}                  
\newcommand{\mult}{\operatorname{mult}}

\newcommand{\Gq}{\widehat{G}}                 
\newcommand{\Greg}{G_{\mathrm{reg}}}          
\newcommand{\Hun}{H_{\mathrm{un}}}            
\newcommand{\Hfix}{H_{\mathrm{fix}}}          
\newcommand{\Hres}{H_{\mathrm{res}}}          
\newcommand{\Lfix}{L_{\mathrm{fix}}}          
\newcommand{\Ljoin}{L_{\mathrm{join}}}
\newcommand{\Lsep}{L_{\mathrm{sep}}}
\newcommand{\Mres}{M_{\mathrm{res}}}          
\newcommand{\Mdef}{M_{\mathrm{def}}}          
\newcommand{\Mwit}{M_{\mathrm{wit}}}          
\newcommand{\Gact}{\Gamma_{\mathrm{act}}}     
\newcommand{\Gout}{\Gamma_{\mathrm{out}}}     
\newcommand{\Kmix}{K_{\mathrm{mix}}}          
\newcommand{\dres}{d_{\mathrm{res}}}
\newcommand{\dmin}{d_{\min}}
\newcommand{\dstop}[1]{d_{\mathrm{stop},#1}}
\newcommand{\Ccut}{C_{\mathrm{cut}}}
\newcommand{\dcut}{\delta_{\mathrm{cut}}}
\newcommand{\asep}{\alpha_{\mathrm{sep}}}
\newcommand{\eps}{\varepsilon}

\newcommand{\sourcetag}[3]{\expandafter\def\csname sourcetag#1\endcsname{%
  \href{#3}{\textcolor{green!45!black}{[#2]}}}}
\newcommand{\citetag}[1]{\csname sourcetag#1\endcsname}
\sourcetag{aghp}{AGHP92}{https://doi.org/10.1002/rsa.3240030308}
\sourcetag{cgg}{CGGRT26}{https://eccc.weizmann.ac.il/report/2026/100/revision/2/download/}
\sourcetag{gg}{GG24}{https://doi.org/10.1145/3618260.3649668}
\sourcetag{ghy}{GHY26}{https://arxiv.org/abs/2611.38343}
\sourcetag{harris}{Har23}{https://doi.org/10.1002/rsa.21152}
\sourcetag{mt}{MT10}{https://doi.org/10.1145/1667053.1667060}
\sourcetag{mvv}{MVV87}{https://doi.org/10.1007/BF02579206}
\sourcetag{readk}{GLSS15}{https://doi.org/10.1002/rsa.20532}
\sourcetag{luby}{Lub86}{https://doi.org/10.1137/0215074}
\sourcetag{lpv}{LPV81}{https://doi.org/10.1109/TC.1981.6312171}
\sourcetag{tropp-user}{Tro12}{https://doi.org/10.1007/s10208-011-9099-z}
\sourcetag{tropp}{Tro11}{https://arxiv.org/abs/1101.3039}
\sourcetag{ahk12}{AHK12}{https://doi.org/10.4086/toc.2012.v008a006}
\sourcetag{pst95}{PST95}{https://doi.org/10.1287/moor.20.2.257}
\sourcetag{st}{ST17}{https://doi.org/10.1109/FOCS.2017.70}

\hypersetup{pdftitle={Vizing's theorem is in RNC}}

\title{Vizing's theorem is in \sf{RNC}}
\author{
  Yihwan Chae\thanks{Seoul National University. Email: \texttt{\{benedict0724,lisifu,lighton07,qwerasdfzxcl\}@snu.ac.kr}.}
  \and
  Jeff Giliberti\thanks{University of Maryland, College Park. Email: \texttt{\{jeffgili,hajiagha,ckyun\}@umd.edu}.}
  \and
  MohammadTaghi Hajiaghayi\footnotemark[2]
  \and
  Donghyeon Lee\footnotemark[1]
  \and
  Youchan Lee\footnotemark[1]
  \and
  Sanghoon Park\footnotemark[1]
  \and
  Changki Yun\footnotemark[2]
}
\date{}

\begin{document}
\maketitle

\begin{abstract}
We show that computing a $(\Delta+1)$-edge coloring of a graph with maximum degree $\Delta$ is in $\mathsf{RNC}$,\linebreak answering a long-standing open question in parallel computation (Problem B.9.3 of Greenlaw, Hoover, and Ruzzo, 1995).
Specifically, we give a deterministic $\mathsf{NC}$ reduction to weighted perfect matching.
By known parallel matching algorithms (Mulmuley, Vazirani, and Vazirani, 1987; Svensson and Tarnawski, 2017), the problem therefore lies in both $\mathsf{RNC}$ and deterministic $\mathsf{Quasi\text{-}NC}$.
\end{abstract}
\tableofcontents
\section{Introduction}\label{sec:intro}

A proper \emph{edge coloring} of a graph assigns colors to its edges so that
edges sharing an endpoint receive different colors. A graph of maximum degree
\(\Delta\) needs at least \(\Delta\) colors, and Vizing's theorem~\cite{vizing}
shows that \(\Delta+1\) colors suffice. Obtaining a \((\Delta+1)\)-edge
coloring is a natural goal for polynomial algorithms, since deciding whether a
graph admits a \(\Delta\)-edge coloring is \(\mathsf{NP}\)-hard~\cite{holyer}.

Vizing's proof extends to an \(O(mn)\)-time algorithm for a graph with \(n\)
vertices and \(m\) edges. Subsequent work improved this bound to
\(\widetilde{O}(m\sqrt{n})\)~\cite{arjomandi,gnklt} and later
\(O(m\sqrt{n})\)~\cite{sinnamon}. Recent breakthroughs broke the \(m\sqrt{n}\)
barrier~\cite{bccsz,assadi}, leading to a deterministic \(m^{1+o(1)}\)-time
algorithm~\cite{abbcsz-soda} and a randomized \(O(m\log\Delta)\)-time
algorithm~\cite{abbcsz-jacm} that nearly settle the problem in the sequential
setting.

In the parallel setting, by contrast, whether a \((\Delta+1)\)-edge coloring
can be computed in polylogarithmic depth with polynomial work (i.e.,
polylogarithmic time with polynomially many PRAM processors) remained open,
listed as Problem~B.9.3 in the book of Greenlaw, Hoover, and Ruzzo~\cite{ghr}.
Prior algorithms reduced the depth from \(\widetilde{O}(\Delta^7)\)~\cite{ks},
through smaller polynomial bounds in \(\Delta\)~\cite{lsh,ke,fm}, to
\(\widetilde{O}(\min\{\Delta,\sqrt{n}\})\)~\cite{ghy} (see \cref{tab:prior}),
achieving polylogarithmic depth only for \(\Delta = \polylog(n)\). Intuitively,
these algorithms share a \emph{local recoloring} viewpoint: they extend partial
colorings via augmenting-path operations that do not readily parallelize across
all \(\Delta\) colors at once.

On the other hand, there is a \emph{global} view of the problem. A
\((\Delta+1)\)-edge coloring is a partition of the edges into \(\Delta+1\)
disjoint matchings. This view succeeded for \(\Delta\)-edge coloring of
bipartite graphs~\cite{lpv}, since one can efficiently split the graph into two
graphs of half the maximum degree, yielding disjoint matchings after
\(O(\log\Delta)\) recursive splits. However, this approach fails to generalize
due to odd cuts in general graphs. Prior splitting-based
algorithms~\cite{ks,br,mnn,liang,fr} work around odd cuts by using extra
colors, and the global matching paradigm has rarely been pursued for exact
\((\Delta+1)\)-edge coloring.

In this work, we overcome the odd-cut obstruction and make the global matching
paradigm work for exact \((\Delta+1)\)-edge coloring on general graphs. At a
high level, we first preprocess the graph to remove problematic odd cuts. The
resulting graph can then be recursively split into balanced subgraphs, much as
in the bipartite case, to extract almost all color classes as matchings.
Finally, we color the remaining edges and undo the effects of preprocessing
using local recoloring techniques.

\subsection{Our results}\label{sec:results}

Throughout, the input graph \(G\) has \(n\) vertices and maximum degree
\(\Delta\). Our algorithm is fully deterministic given oracle calls to weighted
perfect matching (\(\WPM\)) with polynomially bounded integer weights. Note
that this weight bound is needed for parallel efficiency: on \(N\)-vertex
graphs with polynomially bounded integer weights, \(\WPM\) admits a randomized
algorithm with \(O(\log^2 N)\) depth and \(\operatorname{poly}(N)\)
work~\cite{mvv}, as well as a deterministic algorithm with \(O(\log^3 N)\)
depth and \(N^{O(\log^2 N)}\) work~\cite{st}. Let \(W_{\WPM}(N)\) and
\(D_{\WPM}(N)\) denote the work and depth of a single \(\WPM\) oracle call on
an \(N\)-vertex graph, depending on the choice of algorithm.

\begin{theorem}\label{thm:oracles}
There is a deterministic CREW PRAM algorithm that computes a proper
\((\Delta+1)\)-edge coloring of every \(n\)-vertex simple graph in
\(\operatorname{poly}(n)\cdot W_{\WPM}(O(n^2))\) work and
\(\polylog(n)\cdot D_{\WPM}(O(n^2))\) depth.
\end{theorem}

Combining \cref{thm:oracles} with the matching algorithms above yields our main
complexity bounds.

\begin{corollary}\label{cor:classes}
Given an \(n\)-vertex simple graph \(G\), the following hold.
\begin{enumerate}[label=\textup{(\alph*)},leftmargin=2em,itemsep=1pt,topsep=3pt]
\item There is a randomized CREW PRAM algorithm that, with high probability,
computes a proper \((\Delta+1)\)-edge coloring of \(G\) using polynomial work
and polylogarithmic depth.
\item There is a deterministic CREW PRAM algorithm that computes a proper
\((\Delta+1)\)-edge coloring of \(G\) using \(n^{O(\log^2 n)}\) work and
polylogarithmic depth.
\end{enumerate}
In particular, \((\Delta+1)\)-edge coloring is in \(\RNC \cap \QNC\).
\end{corollary}

\Cref{thm:oracles} also implies that if \(\WPM \in \NC\), then
\((\Delta+1)\)-edge coloring lies in \(\NC\) as well. This highlights the
importance of finding an \(\NC\) algorithm for weighted matching in general
graphs, following the recent resolution of the bipartite case~\cite{cgg}.

\begin{table}[htbp]
\centering
\caption{Parallel \((\Delta+1)\)-edge coloring algorithms on \(n\)-vertex simple graphs (\(\widetilde O\) hides polylogarithmic factors).}
\label{tab:prior}
\small
\setlength{\tabcolsep}{3.5pt}
\renewcommand{\arraystretch}{1.2}
\begin{tabular}{@{}llll@{}}
\toprule
Algorithm & Depth & Work & Model / notes \\
\midrule
\cite{ks} & \(\widetilde O(\Delta^{7})\) & \(\operatorname{poly}(n)\) & deterministic \\
\cite{lsh} & \(\widetilde O(\Delta^{4.5})\) & \(\operatorname{poly}(n)\) & det.; corrected in~\cite{ke} \\
\cite{ke} & \(\widetilde O(\Delta^{4})\) & \(\operatorname{poly}(n)\) & deterministic \\
\cite{fm} & \(\widetilde O(\Delta^{3})\) / \(\widetilde O(\Delta^{2})\) & \(\operatorname{poly}(n)\) & det.\ / rand. \\
\cite{ghy} & \(\widetilde O(\min\{\Delta,\sqrt n\})\) & \(\operatorname{poly}(n)\) & deterministic \\
\midrule
\multicolumn{4}{@{}l}{\emph{This paper}} \\
\cref{cor:classes} (a) & \(\polylog(n)\) & \(\operatorname{poly}(n)\) & rand. \\
\cref{cor:classes} (b) & \(\polylog(n)\) & \(n^{O(\log^2n)}\) & det. \\
\bottomrule
\end{tabular}
\end{table}

\paragraph{Related work.} In the PRAM model with more than \(\Delta+1\) colors,
Karloff and Shmoys~\cite{ks} gave an \(\RNC\) algorithm using
\(\Delta+O(\Delta^{1/2+\eps})\) colors, later derandomized to
\(\NC\)~\cite{br,mnn}, and further \(\NC\) algorithms for
\((1+\eps)\Delta\)-edge coloring were obtained in~\cite{liang,fr}. By contrast,
\((\Delta+1)\)-\emph{vertex} coloring has long been in \(\RNC\)~\cite{luby,abi}
and is now known to lie in deterministic \(\NC\)~\cite{rg,gk,gg}. In
distributed models, polylogarithmic-round algorithms achieve
\((1+\eps)\Delta\) colors in LOCAL~\cite{fgk,chlpu,gkmu,bbko,davies} and
\((1+\eps)\Delta+O(\sqrt{\log n})\) colors in CONGEST~\cite{bbko,bmv}. For
\((\Delta+1)\)- and \((\Delta+2)\)-edge coloring, however, recent breakthroughs
in LOCAL~\cite{sv,bernshteyn,christiansen,bd} and CONGEST~\cite{bnn} still
require round complexity polynomial in \(\Delta\). In the dynamic setting,
\((2\Delta-1)\)-edge coloring admits logarithmic deterministic update
time~\cite{bchn}, while \((1+\eps)\Delta\)-edge coloring achieves constant
randomized and subpolynomial deterministic update
time~\cite{dhz,christiansen,bcps,christiansen-soda26}. Finally, in the parallel
batch-dynamic model, polylogarithmic-depth algorithms have been developed for
orientation-based colorings~\cite{lsyds} and \((\Delta+1)\)-vertex
coloring~\cite{hm,gk-dyn}.

\subsection{Technical overview}\label{sec:overview}

When \(\Delta \le \Delta_0 = \Theta(\log^9 n)\), the deterministic algorithm
of~\cite{ghy} already colors \(G\) in depth
\(\widetilde{O}(\Delta) = \polylog(n)\), with no calls to \(\WPM\). The
challenge is the regime \(\Delta > \Delta_0\), where local recoloring methods
stall at depth polynomial in \(\Delta\) or at \(\sqrt{n}\). In this regime, we
first preprocess the graph, contracting small-boundary odd sets and withholding
a sparse matching, to raise every odd-cut capacity strictly above \(\Delta\).
We then extract all but \(\Theta(\log^4 n)\) color classes globally as
matchings, and finally color what remains: the residual multigraph, the
withheld matching, and the interiors of the contracted sets. Below, we outline
the randomized algorithm first and then describe how to derandomize it into a
reduction to \(\WPM\).

\paragraph{Global matching extraction and Edmonds' odd-cut condition.} A
matching supplies a whole color class, but removing classes one at a time takes
\(\Delta\) steps, so we must divide the problem into independent pieces.
Bipartite graphs can be split exactly into two subgraphs of half the degree,
and recursive splitting loses no colors~\cite{lpv}. Splitting along a random
vertex bipartition, as Karloff and Shmoys do, loses
\(\widetilde{O}(\sqrt{\Delta})\) colors~\cite{ks}. What makes the bipartite
case exact is the absence of odd cuts. To see their role, we take a multigraph
\(H\) of maximum degree at most \(d\) and join every vertex \(v\) to a new
\emph{hub} by \(d-d_H(v)\) \emph{spokes}. Every nonhub vertex of the resulting
\emph{block} has degree exactly \(d\), which we call the \emph{degree} of the
block. A \emph{complete class} selects one edge or spoke at every nonhub
vertex, and deleting it leaves a block of degree \(d-1\). By Edmonds' matching
polytope theorem~\cite{edmonds}, there is a distribution on complete classes
that selects every edge and spoke with probability exactly \(1/d\) if and only
if every odd set \(X\) of nonhub vertices has \emph{capacity}
\(|\partial X| \ge d\) (counting both edges and spokes). At capacity exactly
\(d\), every class in the support must cross \(X\) exactly once; deleting a
class that crosses it three times leaves capacity \(d-3\) at degree \(d-1\),
violating the criterion. The triangular prism illustrates this obstruction: its
three edges between the triangles form a perfect matching, yet deleting them
leaves two triangles without one. At capacity \(1.01d\), by contrast, a small
relative error per unit of degree is harmless. We therefore raise the capacity
of every nonsingleton odd set above the degree by a constant factor before
extraction, and preserve these lower bounds approximately throughout.

\paragraph{Contraction, reserve matchings, and effective resistance (\S\ref{sec:quotient}).}
We embed the input in a simple \(\Delta\)-regular graph \(\Greg\). There, any
set of \(k \le \Delta\) vertices has boundary at least
\(k(\Delta-k+1) \ge \Delta\), so an odd set with boundary below
\((1-\delta)\Delta\), for a small constant \(\delta\), has more than \(\Delta\)
vertices, and those of size \(O(\Delta)\) have dense interiors. We contract
disjoint such sets, chosen from a polynomial-size candidate list in increasing
order of boundary, to single vertices. Their boundary edges then receive
distinct colors, which is what batch insertion needs to complete each interior
at the end (\S\ref{sec:dense}). The remaining deficit lies on odd sets with
many uncontracted vertices. Replacing an edge of a matching by one spoke at
each endpoint preserves every degree and adds two to the capacity of every set
containing both endpoints. Because every replaced edge must be colored later,
however, only a sparse matching may be withheld, and this one matching must
land inside every deficient set. We extend a maximal matching of edges whose
endpoints are joined by \(\Omega(\Delta^2)\) walks of length three to a maximal
matching \(M\). A random reserve \(\Mres \subseteq M\), sampled at a small
constant rate, handles all large sets simultaneously, since concentration in
polynomially many vertex neighborhoods suffices. The remaining edges of the
three-walk matching form the \emph{deferred} edges \(\Mdef\), which handle sets
of moderate size: they stay in the block, and each extraction query treats a
small constant fraction of each deferred edge as separated into spokes,
withholding it only if a separated spoke is selected. The capacity of a
moderate set is then a convex combination of its joined capacity, slightly
below the degree, and its separated capacity, well above it, so the combination
exceeds the degree by a constant factor.

To preserve all odd-cut bounds simultaneously during extraction, we ground the
hub (deleting its row and column from the Laplacian), turning every capacity
into a quadratic form. Let \(\Ljoin\) be the grounded Laplacian with all
deferred edges joined and \(\Lfix\) that of the \emph{fixed} subgraph obtained
by deleting \(\Mdef\). Routing each deferred edge along its length-three walks
gives
\[
  \Lfix\;\preceq\;\Ljoin\;\preceq\;\bigl(1+O(1/\Delta)\bigr)\Lfix,
\]
so tracking the fixed and separated Laplacians controls both capacities
throughout extraction. Independently, every nonhub vertex has
\(\Omega(\Delta)\) edge-disjoint short paths to the hub in the fixed subgraph,
which bounds every effective resistance to the hub by \(O(1/\Delta)\) and makes
the matrix concentration bounds of \cref{sec:tunnels} effective.

\paragraph{Spectral splitting and multiplicative weights (\S\ref{sec:tunnels}).}
Two tools reduce the degree, from opposite ends. Spectral splitting divides a
block into two blocks of prescribed degrees. It samples a \emph{required} set
at the target rate and a small \emph{free} set from which an exact degree
correction is chosen. Matrix Chernoff bounds keep the tracked Laplacians
proportional no matter which free edges and spokes are chosen. Meanwhile,
Hoeffding bounds on one electrical-flow voltage per vertex of a bipartite
double cover control all edge currents and verify Tutte's \(f\)-factor
criterion, and a single perfect matching finds the correction. Its error grows
as the degree shrinks, so we split only down to degree
\(\dmin=\Theta(\log^2 n)\). From the low-degree end, multiplicative weights
over complete classes of a degree-\(d\) block builds a list of classes in which
every edge and spoke has frequency close to \(1/d\), in \(\widetilde{O}(d)\)
best responses. Each best response is a maximum-weight complete class, found by
one call to \(\WPM\) on an auxiliary graph where spokes are represented by a
clique of proxy vertices (solved via~\cite{mvv} in the randomized algorithm).

To combine the two tools, each round splits the current block into leaves of
degree \(\Theta(\log^5 n)\), dropping to \(\Theta(\log^4 n)\) once only
\(O(\log\log n)\) rounds remain (where larger per-round tolerances suffice).
Because a split partitions its parent exactly, split errors do not accumulate
across rounds when the residual leaves are merged. Every leaf supplies half of
its colors in batches, each batch taking one random class from every
degree-\(\Theta(\log^2 n)\) block of a fresh split, and matrix Freedman
controls the tracked Laplacians across all batches. After \(O(\log\Delta)\)
rounds, \(\Theta(\log^4 n)\) colors remain. Extraction makes \(O(\log^{10} n)\)
successive parallel rounds of \(\WPM\) calls, and takes \(O(\log^{12} n)\)
depth in the randomized algorithm.

\paragraph{Residual multigraph and withheld matching (\S\ref{sec:debts}).}
Extraction leaves a residual multigraph \(\Hres\) of maximum degree at most
\(\dres=\Theta(\log^4 n)\), whose parallel edges come from contraction, and a
withheld matching \(\Mwit\). Because of parallel edges, Vizing's bound does not
apply directly to \(\Hres\). Instead, before extraction we build tables that
group pairs of high multiplicity into bounded-size components, and we add dummy
parallel copies between contracted vertices that would obstruct bipartiteness
or have high multiplicity. After extraction, permuting parallel copies moves
all uncolored copies of each such contracted pair onto dummies, removing those
edges from \(\Hres\). Since extraction preserves normalized multiplicities, the
same tables split most of \(\Hres\) into bipartite pieces that are colored
exactly with \(\dres\) colors. The remaining edges all meet a set of centers
where one extra color suffices, and star rotations color them with \(\dres+1\)
colors in total; Appendix~\ref{app:local} adapts the star rotations
of~\cite{ghy} to multigraphs for this purpose.

Each edge of \(\Mwit\) is colored by a recoloring gadget: an ordered pair of
extracted colors from an \emph{outside palette} \(\Gout\) picks out four
auxiliary vertices, and the recoloring succeeds once three pairs among the
edge's two endpoints and these four vertices each miss a common color from a
small \emph{active palette} \(\Gact\) of size \(\Theta(\log^4 n)\). Kempe
exchanges arrange these shared missing colors one bit at a time, and
read-\(k\) concentration bounds control the counts of surviving gadgets.
Because errors in early rounds are damped by later bits, the repair needs only
\(|\Gout|=\Omega(|\Gact|^2\log n)\) outside colors, which is where the
threshold \(\Delta_0=\Theta(\log^9 n)\) comes from. Finally, parallel
Moser--Tardos resampling selects gadgets with pairwise disjoint auxiliary
vertices so all edges of \(\Mwit\) can be colored in parallel.

\paragraph{Contracted interiors via batch vertex insertion (\S\ref{sec:dense}).}
Every contracted set \(U\) now has distinct colors on its boundary edges, and
its interior is dense: it has \(O(\Delta)\) vertices and maximum degree at most
\(\Delta\). We must color the interior so that no vertex reuses a color of its
own boundary edges. We replace the exterior by a hub with one spoke for each
boundary edge and insert the vertices of \(U\) in random batches. Within each
batch, internal edges are sparse and easily colored; for edges entering a new
vertex, each already-inserted endpoint reserves several disjoint missing colors
per edge, and the danger is that all entering edges at a new vertex reserve
nearly the same colors. To break such correlations, we randomize the existing
coloring using rounds of Kempe exchanges on reflection pairs of the cyclic
palette, flipping a fair coin on each two-color component. Consecutive
reflections compose to a random shift that spreads every reserved color nearly
uniformly; because each coin touches at most two reservations, a conditional
Cauchy--Schwarz bound verifies Hall's condition at every new vertex, and a
bipartite matching colors the entering edges. A palette permutation finally
maps the colors of the spokes to the prescribed boundary colors.

\paragraph{Derandomization (\S\ref{sec:derandomize}).} We replace every random
choice by an explicit construction. Independent choices tested by counters are
derandomized by fooling finite-state tests, from which
Appendix~\ref{app:selection} also derives weighted discrepancy and independent
transversals with local conflict bounds (replacing Moser--Tardos resampling)
with explicit depth. Sampling tested by matrices is replaced by a simultaneous
rounding walk guided by a Golden--Thompson potential; for batch insertion, this
is paired with a spectral certificate for Hall's condition to derandomize the
reflection rounds. The ensemble class choices during extraction minimize
matrix-exponential potentials, and the Kempe switches of the repair come from a
small-bias space. All matching computations reduce to \(\WPM\): every best
response of multiplicative weights is one call to \(\WPM\), while the
\(f\)-factors of the splits and the bipartite matchings of the residual
coloring and batch insertion use only the zero-weight case. This gives
\cref{thm:oracles}.

\section{Preliminaries}\label{sec:prelim}

This section fixes notation and the model, defines the blocks on which the matching routines operate, and states every external result used later, each once and in the form used. The deterministic selection tools of \cref{sec:selection} are proved in Appendix~\ref{app:selection}, and the multigraph star-rotation lemmas adapted from~\cite{ghy}, which Sections~\ref{sec:residual} and~\ref{sec:dense} use, are proved in Appendix~\ref{app:local}.

\subsection{Notation and parallel model}\label{sec:model}

\paragraph{Graph notation and partial colorings.} The input \(G\) is a simple graph with \(n\) vertices and maximum degree \(\Delta\ge2\), and \(n\) is sufficiently large; smaller cases are trivial. Auxiliary objects have polynomial size, so their logarithms are \(O(\log n)\), and \(\log=\log_2\). We write \(\widetilde O(\cdot)\) to hide factors polynomial in \(\log n\), and \(\Oll(\cdot)\) to hide factors polynomial in \(\log\log n\). Auxiliary graphs are loopless multigraphs whose parallel edges carry their own identifiers and count separately in degrees, edge counts and boundaries. In a multigraph \(H\), \(d_H(v)\) is the degree of \(v\), \(N_H(v)\) its set of neighbors, \(N_H[v]=N_H(v)\cup\{v\}\), \(\mult_H(u,v)\) the number of edges joining \(u\) and \(v\), \(\partial_HX\) the set of edges with exactly one endpoint in \(X\), and \(E_H(X,Y)\) the set of edges joining disjoint sets \(X\) and \(Y\); we drop the subscript when \(H\) is clear.

A \emph{partial coloring} \(\varphi\) of \(H\) from a \emph{palette} \(\Gamma\) of \(q=|\Gamma|\) colors assigns colors to some of the edges; the other edges are \emph{blank}. It is \emph{proper} if colored edges sharing an endpoint have different colors. A color is \emph{missing} at \(v\) if no colored edge at \(v\) carries it, so a vertex with \(k_v\) blank edges misses at least \(q-d_H(v)+k_v\) colors. For colors \(a\ne b\), the \emph{\((a,b)\)-subgraph} \(H_\varphi^{a,b}\) is the spanning subgraph of the edges colored \(a\) or \(b\). If \(\varphi\) is proper, its components, the \emph{\((a,b)\)-components}, are paths, possibly single vertices, and even cycles, possibly of length two; a vertex misses one of \(a,b\) exactly when it ends a path component, and both exactly when it is isolated.

\begin{lemma}[Kempe exchanges]\label{lem:kempe}
Let \(\varphi\) be a proper partial coloring and \(a\ne b\). \textup{(a)}~Interchanging \(a\) and \(b\) on one \((a,b)\)-component gives a proper partial coloring with the same blank edges; missing colors change only at the ends of a path component, where a missing \(a\) becomes a missing \(b\) and vice versa. \textup{(b)}~Interchanges on distinct \((a,b)\)-components, and on components for disjoint color pairs, commute and can be applied simultaneously. \textup{(c)}~If every vertex holds a list of distinct missing colors, and the transposition of \(a\) and \(b\) is applied to the lists at every vertex of an interchanged component, then every list again consists of distinct missing colors.
\end{lemma}

\begin{proof}
Every vertex of the component has at most one edge of each color before and after the interchange, no other edge changes, and no vertex outside the component has an edge colored \(a\) or \(b\) into it; this gives (a). Distinct components, or disjoint pairs, change disjoint edge sets without changing each other's components, which gives (b). For (c), a vertex of the component misses \(a\) afterwards exactly when it missed \(b\) before, and a transposition keeps entries distinct.
\end{proof}

\paragraph{CREW PRAM model and standard primitives.} We use the CREW PRAM with \(O(\log n)\)-bit words, concurrent reads, exclusive writes, and unit-time arithmetic, comparison and bitwise operations on words. Depth is the number of parallel steps and work the number of operations. Randomized algorithms draw independent uniform bits, and an event holds \emph{with high probability} if for every fixed \(c>0\) it has probability at least \(1-n^{-c}\), where the constants of the algorithm may depend on \(c\); polynomially many such events hold together with high probability. A parallel round of calls to an algorithm for a search problem such as \(\WPM\) costs the depth of that algorithm, or one step in the oracle setting of \(\NC^{\WPM}\); preparing the calls and reading the answers count toward depth and work.

On inputs of polynomial size, the following take \(O(\log n)\) deterministic depth: prefix sums and parallel sums, minima and maxima; sorting~\cite{cole}; pointer jumping on functional graphs, which finds successors at distance \(2^i\), cycles, and the first terminal or cycle node reached, with its distance; component labels, endpoints and ranks in graphs of maximum degree two; depths, subtree sums and ancestor tests in rooted forests by Euler tours~\cite{jaja}; sums and products of integers and integer matrices of polynomial bit length; a prime in a given interval \([N,2N]\), by trial division; and a binary field \(\mathbb{F}_{2^k}\) of polynomial order with its multiplication and trace tables, by testing all polynomials of degree \(k\) for irreducibility. The following take \(O(\log^2n)\) depth: connected components and spanning forests~\cite{jaja}, determinants and adjugates of integer matrices of polynomial bit length~\cite{berkowitz}, and maximal independent sets and maximal matchings, randomized or deterministic~\cite{luby}.

\subsection{Blocks, complete classes, and weighted matching}\label{sec:blocks}

\begin{definition}[Degree-\(d\) blocks]\label{def:block}
Let \(d\ge1\) and let \(H\) be a loopless multigraph of maximum degree at most \(d\). The \emph{degree-\(d\) block} \(H^+\) of \(H\) is obtained by adding a new vertex \(z\), the \emph{hub}, and joining every \(v\in V(H)\) to \(z\) by \(d-d_H(v)\) parallel edges, its \emph{spokes}. The edges of \(H\) and the spokes are the \emph{objects} of the block, and every nonhub vertex has degree exactly \(d\) in \(H^+\). A \emph{complete class} is a set of objects containing exactly one object at every nonhub vertex: a matching \(M\) of \(H\) together with one spoke at each vertex of \(V(H)\setminus V(M)\). The hub may receive any number of spokes. The \emph{capacity} of a set \(X\subseteq V(H)\) is its boundary in the block,
\[
  \operatorname{cap}(X) \;=\; |\partial_{H^+}X| \;=\; |\partial_H X|+\sum_{v\in X}\bigl(d-d_H(v)\bigr) \;=\; d|X|-2\bigl|E(H[X])\bigr| .
\]
\end{definition}

Deleting a complete class lowers every nonhub degree by one and leaves the degree-\((d-1)\) block of \(H-M\), up to the identities of the spokes, so complete classes, rather than perfect matchings, are the units of color extraction. Our only search problem is \(\WPM\): given a simple graph on \(N\) vertices with nonnegative integer edge weights bounded by a polynomial in \(N\), return a maximum-weight perfect matching or report that none exists. Its special case with all weights zero, which returns any perfect matching, is \(\PM\). If some distribution on complete classes selects every object with probability exactly \(1/d\), then a class drawn from it has mean weight \(1/d\) times the total weight, so a complete class of maximum weight weighs at least as much. \Cref{lem:cc-rnc} finds such a class by a single call to \(\WPM\) on a proxy-clique graph built in \(O(\log n)\) deterministic depth.

\subsection{Matching criteria and parallel matching algorithms}\label{sec:criteria}

Odd cuts decide whether a block admits uniform marginals, through Edmonds' matching polytope theorem.

\begin{lemma}[Uniform marginals; from Edmonds~\cite{edmonds}]\label{lem:edmonds}
Let \(H^+\) be a degree-\(d\) block with \(d\ge1\). There is a distribution on complete classes that selects every object with probability exactly \(1/d\) if and only if \(\operatorname{cap}(X)\ge d\) for every vertex set \(X\subseteq V(H)\) of odd cardinality.
\end{lemma}

\begin{proof}
By Edmonds' theorem~\cite{edmonds}, \(x\equiv1/d\) on \(E(H)\) is a convex combination of matchings if and only if \(x(\delta_H(v))\le1\) for every \(v\), which holds since \(d_H(v)\le d\), and \(x(E(H[X]))\le(|X|-1)/2\) for every odd \(X\), which reads \(\operatorname{cap}(X)\ge d\). Draw a matching \(M\) from such a combination, and let every vertex \(v\) missed by \(M\) select one of its \(d-d_H(v)\) spokes uniformly; \(v\) is missed with probability \(1-d_H(v)/d\), so every spoke is selected with probability \(1/d\). Conversely, a complete class covers each vertex of an odd set \(X\) once, so it contains an object of \(\partial_{H^+}X\), and taking expectations gives \(\operatorname{cap}(X)\ge d\).
\end{proof}

For \(f:V(H)\to\mathbb{Z}_{\ge0}\), an \emph{\(f\)-factor} of \(H\) is a spanning subgraph in which every \(v\) has degree \(f(v)\). For disjoint vertex sets \(S,T\), write \(f(X)=\sum_{v\in X}f(v)\), and let \(\mathcal{Y}_{\mathrm{odd}}(S,T)\) be the family of components \(Y\) of \(H-(S\cup T)\) for which \(f(Y)+|E_H(Y,T)|\) is odd. Part~(a) below is Tutte's \(f\)-factor theorem~\cite{tutte}, and part~(b) is the standard incidence gadget.

\begin{lemma}[Exact factors; Tutte~\cite{tutte}]\label{lem:tutte}
Let \(H\) be a loopless multigraph and \(f:V(H)\to\mathbb{Z}_{\ge0}\) with \(f\le d_H\). \textup{(a)}~\(H\) has an \(f\)-factor if and only if all disjoint \(S,T\subseteq V(H)\) satisfy
\[
  f(S)-f(T)+\sum_{v\in T}d_{H-S}(v)\;\ge\;\bigl|\mathcal{Y}_{\mathrm{odd}}(S,T)\bigr| .
\]
\textup{(b)}~There is a simple graph \(H_{\mathrm{gad}}\) of polynomial size, built in \(O(\log n)\) depth, whose perfect matchings map onto the \(f\)-factors of \(H\) by a map computable in constant depth.
\end{lemma}

\begin{proof}[Proof of \textup{(b)}]
Replace every edge \(e=uv\) by adjacent \emph{incidence vertices} \(u_e,v_e\), and join each of \(f(v)\) new \emph{demand vertices} of \(v\) to all incidence vertices at \(v\). A perfect matching matches \(u_e\) and \(v_e\) either to each other or both to demand vertices, which puts \(e\) into the factor. Conversely, an \(f\)-factor \(F\) gives a perfect matching that joins the incidence vertices at \(v\) of the edges of \(F\) bijectively to the demand vertices of \(v\), and \(u_e\) to \(v_e\) for every \(e\notin F\).
\end{proof}

\begin{lemma}[Hall~\cite{hall}]\label{lem:hall}
A bipartite graph has a matching covering one side if and only if every set of vertices on that side has at least as many neighbors as elements.
\end{lemma}

Mulmuley, Vazirani, and Vazirani~\cite{mvv} isolate a maximum-weight perfect matching by a random perturbation of the weights and read it off determinants and adjugates of the weighted Tutte matrix over a prime field.

\begin{lemma}[Randomized weighted matching~\cite{mvv}]\label{lem:mvv}
There is a randomized CREW PRAM algorithm that, given a graph of polynomial size with nonnegative integer edge weights bounded by a polynomial in \(n\), runs in \(O(\log^2 n)\) depth and either returns a perfect matching or reports failure. If the graph has a perfect matching, then with probability at least \(1/2\) it returns a perfect matching of maximum weight. It never returns a set of edges that is not a perfect matching.
\end{lemma}

Running \(O(\log n)\) independent trials and keeping the heaviest returned matching makes the failure probability polynomially small whenever a perfect matching exists. Svensson and Tarnawski derandomized the isolation in general graphs, and, as in~\cite{mvv}, this extends to minimum-cost perfect matching with polynomially bounded costs~\cite{st}; the costs \(w_{\max}-w(e)\) turn \(\WPM\) into that problem.

\begin{lemma}[Deterministic weighted matching~\cite{st}]\label{lem:st}
A deterministic CREW PRAM solves \(\WPM\) on \(N\)-vertex graphs in work \(N^{O(\log^2N)}\) and depth \(O(\log^3N)\). In particular, \(\WPM\) and \(\PM\) are in deterministic \(\QNC\).
\end{lemma}

Bipartite multigraphs are colored exactly by recursive halving, with one perfect matching for every odd degree that the recursion meets.

\begin{lemma}[Bipartite edge coloring; after Lev, Pippenger, and Valiant~\cite{lpv}]\label{lem:bipartite-coloring}
Let \(H\) be a bipartite multigraph with polynomially many edges and maximum degree \(d\ge1\). A proper coloring of \(H\) with \(d\) colors can be computed deterministically in \(O(\log d\log n)\) depth and \(O(\log d)\) successive parallel rounds of calls to \(\PM\), and with high probability in \(O(\log d\log^2n)\) randomized depth by \cref{lem:mvv}. If \(d\) is a power of two, no matching call is needed and the depth is \(O(\log d\log n)\).
\end{lemma}

\begin{proof}
We use a variant of the algorithm of~\cite{lpv}. Pad the sides to equal size and make the graph \(d\)-regular by joining the missing degree slots of the two sides in order of rank, with parallel copies where necessary; the padding is deleted at the end. If \(d\) is even, pair the incidences at every vertex in order of identifier; the pairs decompose the edges into closed trails of even length, and coloring every trail alternately red and blue gives two \((d/2)\)-regular graphs, colored recursively on disjoint halves of the palette. If \(d\) is odd, the \(d\)-regular graph satisfies Hall's condition (\cref{lem:hall}), so the simple graph of its parallel classes has a perfect matching; we find one by a call to \(\PM\), or by \cref{lem:mvv} in the randomized algorithm, give it one color, and continue with the \((d-1)\)-regular remainder. There are \(O(\log d)\) levels. All graphs of one level have the same degree, so they make their calls to \(\PM\) in one parallel round, and a pairing level takes sorting and ranking along trails (Section~\ref{sec:model}).
\end{proof}

For graphs of polylogarithmic degree we use the deterministic algorithm of~\cite{ghy} as a black box; \(D_{\mathrm{low}}(n,\Delta)\) denotes its depth.

\begin{lemma}[Low-degree edge coloring~\cite{ghy}]\label{lem:low-degree}
A deterministic CREW PRAM computes a proper \((\Delta+1)\)-edge coloring of every \(n\)-vertex simple graph of maximum degree \(\Delta\) in polynomial work and depth \(D_{\mathrm{low}}(n,\Delta)=\widetilde O(\Delta)\).
\end{lemma}

\subsection{Concentration and matrix inequalities}\label{sec:concentration}

Let \(Z\) be a sum of independent random variables with values in \([0,1]\), and let \(\mu_-\le\mathbb{E}Z\le\mu_+\). The multiplicative Chernoff bounds~\cite{dp} give, for \(0<\eps\le1\),
\begin{equation}\label{eq:chernoff}
  \Pr\bigl[Z\ge(1+\eps)\mu_+\bigr]\le e^{-\eps^2\mu_+/3}
  \quad\text{and}\quad
  \Pr\bigl[Z\le(1-\eps)\mu_-\bigr]\le e^{-\eps^2\mu_-/2},
\end{equation}
and for \(\eps\ge1\) the upper tail is at most \(e^{-\eps\mu_+/3}\). Independent random variables \(X_1,\dots,X_N\) with \(\mathbb{E}X_i=0\) and \(x_i^-\le X_i\le x_i^+\) satisfy Hoeffding's inequality~\cite{hoeffding}: for \(\lambda\ge0\),
\begin{equation}\label{eq:hoeffding}
  \Pr\Bigl[\Bigl|\sum_iX_i\Bigr|\ge\lambda\Bigr]\le2\exp\Bigl(-\frac{2\lambda^2}{\sum_i(x_i^+-x_i^-)^2}\Bigr);
\end{equation}
for independent uniform signs \(\eps_i\) and reals \(x_i\), this bounds the probability that \(|\sum_ix_i\eps_i|\ge\lambda\) by \(2\exp(-\lambda^2/(2\sum_ix_i^2))\). Symmetric matrices \(Y_1,Y_2\) of the same order satisfy the Golden--Thompson inequality~\cite{golden,thompson}:
\begin{equation}\label{eq:golden-thompson}
  \operatorname{tr}e^{Y_1+Y_2}\le\operatorname{tr}\bigl(e^{Y_1}e^{Y_2}\bigr).
\end{equation}
We use four heavier tools as stated below: Tropp's matrix Chernoff bound in its simplified form for \(0\le\eps\le1\), his matrix Freedman inequality, the read-\(k\) bound of Gavinsky, Lovett, Saks, and Srinivasan with its relative-entropy exponent bounded below by \(2\eps^2\), and the parallel resampling algorithm of Moser and Tardos.

\begin{lemma}[Matrix Chernoff~{\cite[Theorem~1.1]{tropp-user}}]\label{lem:matrix-chernoff}
Let \(Z_1,\dots,Z_N\) be independent random positive semidefinite matrices of order \(N_0\) with \(\lambda_{\max}(Z_i)\le 1\) almost surely, and let \(\lambda_{\min}\bigl(\sum_i\mathbb{E}Z_i\bigr)\ge\mu_{\min}\) and \(\lambda_{\max}\bigl(\sum_i\mathbb{E}Z_i\bigr)\le\mu_{\max}\). For \(0\le\eps\le1\),
\begin{align*}
  \Pr\Bigl[\lambda_{\min}\Bigl(\sum_iZ_i\Bigr)\le(1-\eps)\mu_{\min}\Bigr]&\le N_0\,e^{-\eps^2\mu_{\min}/2},\\
  \Pr\Bigl[\lambda_{\max}\Bigl(\sum_iZ_i\Bigr)\ge(1+\eps)\mu_{\max}\Bigr]&\le N_0\,e^{-\eps^2\mu_{\max}/3} .
\end{align*}
\end{lemma}

\begin{lemma}[Matrix Freedman~{\cite[Theorem~1.1]{tropp}}]\label{lem:freedman}
Let \((Z_k)_{k\ge1}\) be a martingale difference sequence of symmetric matrices of order \(N_0\) with \(\lambda_{\max}(Z_k)\le 1\) almost surely, and let \(\langle Z\rangle_k=\sum_{j\le k}\mathbb{E}\bigl[Z_j^2\bigm|Z_1,\dots,Z_{j-1}\bigr]\) be its predictable quadratic variation. For all \(\lambda\ge0\) and \(v_0>0\),
\[
  \Pr\Bigl[\exists k:\ \lambda_{\max}\Bigl(\sum_{j\le k}Z_j\Bigr)\ge\lambda\ \text{ and }\ \|\langle Z\rangle_k\|\le v_0\Bigr]\;\le\;N_0\exp\Bigl(-\frac{\lambda^2/2}{v_0+\lambda/3}\Bigr).
\]
\end{lemma}

\begin{lemma}[Read-\(k\) families~{\cite[Theorem~1.1]{readk}}]\label{lem:readk}
Let \(X_1,\dots,X_N\) be independent random variables, and let \(Y_1,\dots,Y_r\in\{0,1\}\) be functions of them such that every \(X_i\) influences at most \(k\) of the \(Y_j\). Let \(\bar p=\frac1r\sum_j\mathbb{E}Y_j\). For every \(\eps>0\),
\[
  \Pr\Bigl[\sum_jY_j\ge(\bar p+\eps)r\Bigr]\le e^{-2\eps^2r/k}\quad\text{and}\quad
  \Pr\Bigl[\sum_jY_j\le(\bar p-\eps)r\Bigr]\le e^{-2\eps^2r/k}.
\]
\end{lemma}

\begin{lemma}[Parallel resampling~\cite{mt}]\label{lem:mt}
Let \(m\) events be determined by independent random variables, and suppose that each event shares variables with at most \(d_{\mathrm{dep}}\ge1\) others and has probability at most \((1-\eps)/(e(d_{\mathrm{dep}}+1))\) for a fixed \(\eps\in(0,1)\). Start from a uniformly random assignment, and in each round resample the variables of a maximal independent set of violated events in the dependency graph. With high probability, an assignment violating no event is reached within \(O(\eps^{-1}(\log m+\log n))\) rounds.
\end{lemma}

The condition of \cref{lem:mt} is the asymmetric local lemma with the weight \(1/(d_{\mathrm{dep}}+1)\) on every event, and every round finds its maximal independent set as in Section~\ref{sec:model}.

\subsection{Deterministic selection tools}\label{sec:selection}

Our deterministic algorithms replace random choices by explicit polynomial lists of candidates and keep one that is at least as good as the average. Pairwise independent marks, small-bias bits and the fooling of finite-state tests suffice. From the last we derive weighted discrepancy and independent transversals with local conflict bounds. Deterministic parallel algorithms for both are known~\cite{gg,harris}, but with polylogarithmic depth of unspecified exponent, so we state versions with explicit depth and prove them, together with the fooling lemma, in Appendix~\ref{app:selection}.

\begin{lemma}[Pairwise independent marks]\label{lem:pairwise}
Let \(p'\) be a prime and \(0\le k_{\mathrm{mark}}\le p'\). For a uniformly random \((\lambda_0,\lambda_1)\in\mathbb{F}_{p'}^2\), the values \(\lambda_0x+\lambda_1\) at distinct \(x\in\mathbb{F}_{p'}\) are uniform and pairwise independent, since \((\lambda_0,\lambda_1)\mapsto(\lambda_0x+\lambda_1,\lambda_0x'+\lambda_1)\) is a bijection for \(x\ne x'\). Hence marking \(x\) when \(\lambda_0x+\lambda_1\in\{0,\dots,k_{\mathrm{mark}}-1\}\) gives pairwise independent marks of rate exactly \(k_{\mathrm{mark}}/p'\).
\end{lemma}

\begin{lemma}[Small-bias bits~\cite{aghp}]\label{lem:small-bias}
Let \(N\ge1\) and \(0<\eps_{\mathrm{bias}}\le1\) with \(N/\eps_{\mathrm{bias}}\) polynomial in \(n\). There is an explicit list of polynomially many assignments in \(\{0,1\}^N\), computable in \(O(\log^2n)\) depth, such that for a uniformly random list element and every nonempty \(\Lambda\subseteq[N]\), the parity \(\sum_{i\in\Lambda}b_i\) has bias at most \(\eps_{\mathrm{bias}}\). Consequently, every conjunction of literals on distinct bits has probability within \(\eps_{\mathrm{bias}}\) of its probability under independent fair bits.
\end{lemma}

The list of~\cite{aghp} consists of the vectors \((\operatorname{Tr}(y\,x^i))_{i\le N}\) for all \(x,y\) in a binary field of order at least \(N/\eps_{\mathrm{bias}}\), built as in Section~\ref{sec:model}; the claim on conjunctions follows by expanding the indicator of a conjunction of \(j\) literals into \(2^j\) parities.

A \emph{test} is a deterministic automaton that reads a sequence of symbols in a fixed order, changing its state by a transition table that may depend on the position, and whose final state determines a \emph{value} in \([0,1]\). Most of our random choices are tested by \emph{counters}, tests that track a partial sum of the bits or signs read and fail if it ends outside a prescribed range; counters with partial sums of polynomial range have polynomially many states.

\begin{lemma}[Fooling finite-state tests]\label{lem:fooling}
Let \(X_1,\dots,X_N\) be independent random symbols with explicitly given rational distributions, and let \(m\) tests read \(X_1,\dots,X_N\) in order. Suppose that \(N\), \(m\), the numbers of symbols and states, the bit lengths of the probabilities and the inverse of an accuracy \(\eps_{\mathrm{fool}}>0\) are polynomial in \(n\). A deterministic CREW PRAM finds, in \(O(\log^2n)\) depth, a sequence \(x\) in the support of \((X_1,\dots,X_N)\) whose total value over the \(m\) tests is at most its expectation under \((X_1,\dots,X_N)\) plus \(\eps_{\mathrm{fool}}\).
\end{lemma}

\begin{lemma}[Weighted discrepancy]\label{lem:gg}
There is an absolute constant \(C_{\mathrm{disc}}\) such that, given rational vectors \(x_1,\dots,x_m\in\mathbb{Q}^N\) of polynomial size with \(m\ge2\), a deterministic CREW PRAM computes in \(O(\log^2n)\) depth signs \(\eps\in\{-1,1\}^N\) with
\[
  \Bigl|\sum_{i\le N}x_{j,i}\,\eps_i\Bigr|\;\le\;C_{\mathrm{disc}}\sqrt{\log m}\;\|x_j\|_2\qquad\text{for } j\le m .
\]
\end{lemma}

An \emph{independent transversal} of a graph whose vertices are partitioned into parts is an independent set with exactly one vertex in every part. Harris~\cite{harris} finds one deterministically when every part has at least \((4+\eta_{\mathrm{IT}})d_{\max}\) vertices, for maximum degree \(d_{\max}\) and a fixed \(\eta_{\mathrm{IT}}>0\). Our parts are much larger and have few conflicts with any single other part, which allows a short construction of explicit depth.

\begin{lemma}[Independent transversals with local conflict bounds]\label{lem:harris}
For every \(c_0>0\) there is a constant \(C_{\mathrm{IT}}\) with the following property. Let a graph with at most \(n^{c_0}\) vertices have its vertex set partitioned into parts of a common size \(k_{\mathrm{part}}\ge C_{\mathrm{IT}}\log n\), ignoring edges inside parts, and suppose that every vertex has at most \(k_{\mathrm{part}}/256\) neighbors in total and at most \(k_{\mathrm{part}}/(C_{\mathrm{IT}}\log n)\) neighbors in any one part. A deterministic CREW PRAM finds an independent transversal in \(O(\log^6n)\) depth.
\end{lemma}

\section{Preparing the quotient graph for matching extraction}\label{sec:quotient}

Throughout Sections~\ref{sec:quotient}--\ref{sec:debts}, we assume \(\Delta>\Delta_0=\Ccut\log^9n\). Section~\ref{sec:overview} identified the obstacle to extracting color classes in parallel: by \cref{lem:edmonds}, a degree-\(d\) block admits uniform marginals only if every odd cut has capacity at least \(d\), and a cut of capacity exactly \(d\) forces every class of the distribution to cross it exactly once. An approximate procedure cannot respect such constraints, so before extraction begins we raise the capacity of every nonsingleton odd cut above the degree by a fixed factor. This section prepares the initial block, of degree \(\Delta\), in three steps.
\begin{itemize}[leftmargin=1.5em,itemsep=1pt,topsep=3pt]
\item \Cref{sec:contract} embeds \(G\) in a simple \(\Delta\)-regular graph and contracts disjoint odd sets of small boundary. Their interiors are completed at the very end by \cref{cor:boundary} (proved in Section~\ref{sec:dense}), and afterwards every odd set of moderate size has capacity at least \((1-\tfrac{17}{16}\dcut)\Delta\), while odd sets with few uncontracted vertices have capacity strictly above \(\Delta\).
\item \Cref{sec:walks} raises the remaining odd-cut capacities above \(\Delta\) by replacing a sparse matching of uncontracted edges with hub spokes, partly before and partly during extraction, and proves the two spectral facts that let Section~\ref{sec:tunnels} preserve these lower bounds: every vertex is close to the hub in effective resistance, and the deferred edges carry a vanishing fraction of the Laplacian.
\item \Cref{sec:preclear} prepares the residual coloring of Section~\ref{sec:residual}: it records tables that group heavy pairs of the quotient into components of bounded size, and pre-clears the pairs of contracted vertices that these components would otherwise obstruct.
\end{itemize}
The contraction and the matchings are deterministic. The only random choices of this section, the reserve and the tables, succeed with high probability and are derandomized in Section~\ref{sec:derandomize}.

\paragraph{Constants.} We fix absolute constants
\begin{align*}
  \eps_{\mathrm{wit}}&=2^{-17}, & p=\eps_{\mathrm{deg}}=\asep&=2^{-26}, & \eta&=2^{-5}, & \dcut&=2^{-35},\\
  c_{\mathrm{walk}}&=\tfrac1{16}, & c_{\mathrm{match}}&=\tfrac14,
\end{align*}
and \(C_{\mathrm{cap}}=2^{38}\), \(C_{\mathrm{un}}=2C_{\mathrm{cap}}+5\), \(C_{\mathrm{int}}=2^{80}\), \(C_{\mathrm{size}}=2^{82}\). The proofs use only the following relations among them, all of which hold:
\begin{align*}
  2\dcut&<\tfrac12\asep\eta, & C_{\mathrm{cap}}&\ge(1+\eta)\Bigl(1+\frac1{\dcut}\Bigr), & C_{\mathrm{un}}&>2C_{\mathrm{cap}}+4,\\
  C_{\mathrm{size}}&>C_{\mathrm{int}}+\frac{1+\eta}{\dcut}+1, & C_{\mathrm{int}}&\ge\frac{400(1+C_{\mathrm{cap}})}{p}.
\end{align*}
The constant \(\eps_{\mathrm{wit}}\) enters only in Section~\ref{sec:repair}, and \(\eps_{\mathrm{dum}}\le\min\{\dcut/4,\ \dcut^2/256,\ \eta\dcut/32\}\) is a further absolute constant bounding the spokes spent on pre-clearing. Since \(\Delta>\Ccut\log^9n\) with \(\Ccut\) large, every inequality below that requires \(\Delta\) to be large in terms of these constants holds.

\subsection{Regular completion and contracting small-boundary odd sets}\label{sec:contract}

All odd-cut estimates of Sections~\ref{sec:quotient}--\ref{sec:debts} are carried out in a simple regular graph, given by the following completion; it has \(4n\) vertices, so it changes no logarithm by more than a constant.

\begin{lemma}[Regular completion]\label{lem:regular}
Every simple graph \(G\) on \(n\) vertices with maximum degree \(\Delta\ge1\) is an induced subgraph of a simple \(\Delta\)-regular graph \(\Greg\) on \(4n\) vertices. A CREW PRAM constructs \(\Greg\) in \(O(\log n)\) depth.
\end{lemma}

\begin{proof}
Add \(n\) auxiliary vertices indexed by \(\mathbb{Z}/n\mathbb{Z}\). In vertex order, give each original vertex \(v\) the next \(\Delta-d_G(v)\) indices in cyclic order and join \(v\) to those auxiliary vertices. Each interval has length at most \(\Delta<n\), so the neighbors it assigns are distinct, and all intervals together traverse one consecutive cyclic sequence of length \(n\Delta-2|E(G)|\le n\Delta\). Hence the auxiliary degrees differ by at most one and are at most \(\Delta\), so every auxiliary vertex has deficit \(t\) or \(t+1\) from \(\Delta\), for some integer \(0\le t\le\Delta\).

Now take two copies of this graph. Join auxiliary vertex \(i\) of the first copy to the auxiliary vertices \(i+1,\dots,i+t\) of the second copy, indices modulo \(n\); this adds exactly \(t\) edges at every auxiliary vertex of either copy. Finally join the two copies of each auxiliary vertex of deficit \(t+1\). The offsets \(0,1,\dots,t\) are distinct modulo \(n\) because \(t\le\Delta<n\), so the graph is simple, and every vertex now has degree exactly \(\Delta\). The original graph is untouched and induced in each copy. The intervals are prefix sums of the deficits, so every edge is listed in \(O(\log n)\) depth.
\end{proof}

Let \(\Greg\) be the simple \(\Delta\)-regular completion of \(G\) given by \cref{lem:regular}. In \(\Greg\), a set of \(k\le\Delta\) vertices sends at least \(k(\Delta-k+1)\ge\Delta\) edges out, so an odd set with boundary below \(\Delta\) has more than \(\Delta\) vertices, and if its boundary is below \((1-\dcut)\Delta\) its interior is dense. Such sets are the obstacles to uniform marginals, and we remove them by contraction: a contracted set becomes a single vertex, all its boundary edges meet there, and their colors are forced to be distinct, which is exactly the condition under which \cref{cor:boundary} later completes the interior. The difficulty is that small-boundary odd sets may be exponentially many and may overlap arbitrarily. We list polynomially many candidates that contain a near-optimal odd subset of every small-boundary odd set (\cref{lem:candidates}), and then choose maximal disjoint families of candidates in increasing order of boundary (\cref{lem:contraction}).

\begin{definition}[Quotients]\label{def:quotient}
Let \(U_i\subseteq V(\Greg)\), for \(i\) in an index set \(I_{\mathrm{con}}\), be disjoint odd sets with \(|\partial U_i|<\Delta\). The \emph{quotient} \(\Gq\) contracts every \(U_i\) to a vertex \(\hat u_i\), deletes the edges inside \(U_i\), and keeps all other edges with their identifiers; for every edge of \(\Gq\) we record its two endpoints in \(\Greg\). The vertices \(\hat u_i\) are \emph{contracted}, the others \emph{uncontracted}; \(V_{\mathrm{un}}\) is the set of uncontracted vertices, and \(\Hun=\Gq[V_{\mathrm{un}}]=\Greg[V_{\mathrm{un}}]\) is a simple graph. A contracted vertex \(\hat u_i\) has degree \(|\partial U_i|\), and an uncontracted vertex has degree \(\Delta\). We work in the degree-\(\Delta\) block of \(\Gq\), whose hub receives \(\Delta-|\partial U_i|\) \emph{deficit spokes} at \(\hat u_i\), and write \(\operatorname{cap}(X)\) for capacities in this block. For \(X\subseteq V(\Gq)\), let \(\widehat X\subseteq V(\Greg)\) replace every contracted vertex \(\hat u_i\in X\) by \(U_i\).
\end{definition}

Every \(U_i\) has odd size, so \(|\widehat X|\equiv|X|\pmod 2\). The boundary of \(X\) in the block consists of the edges of \(\Greg\) leaving \(\widehat X\) and the deficit spokes at the contracted vertices of \(X\), so
\begin{equation}\label{eq:cap-identity}
  \operatorname{cap}(X)\;=\;|\partial_{\Greg}\widehat X|+\sum_{\hat u_i\in X}\bigl(\Delta-|\partial U_i|\bigr).
\end{equation}

\begin{lemma}[Candidate lists]\label{lem:candidates}
Fix an integer \(C_{\mathrm{lst}}\ge1\) and \(0<\delta_{\mathrm{lst}}<1\), and let \(\Delta\) be large in terms of \(C_{\mathrm{lst}}\). In \(O(\log^2n)\) deterministic depth one can construct a polynomial-size list \(\mathcal{L}\) of odd subsets of \(V(\Greg)\) with the following property: for every odd \(S\subseteq V(\Greg)\) with \(|S|\le C_{\mathrm{lst}}\Delta\) and \(|\partial S|<\Delta\), the list contains an odd \(T\subseteq S\) with \(|\partial T|\le|\partial S|+\delta_{\mathrm{lst}}\Delta\).
\end{lemma}

\begin{proof}
A candidate for \(S\) is assembled from a few large pieces. Most vertices of \(S\) have almost all of their neighbors in \(S\) and share many neighbors with each other, so clustering vertices by common neighbors recovers \(S\) up to a bounded number of exceptional vertices. We guess the exceptions by hashing, attach the remaining vertices through a common index, and finally group the pieces of \(S\) into a connected group of odd size. Every guess ranges over a polynomial family, and the list collects the outcomes of all of them.

\emph{Exceptional vertices.} Put \(t_0=\Delta/(32C_{\mathrm{lst}})\). For a given \(S\), let \(E_S\) consist of the vertices of \(S\) with at least \(t_0\) neighbors outside \(S\) and the vertices outside \(S\) with at least \(t_0\) neighbors in \(S\). Both sums of crossing degrees equal \(|\partial S|<\Delta\), so \(|E_S|<2\Delta/t_0=64C_{\mathrm{lst}}\).

\emph{Red and blue vertices.} Let \(k_{\mathrm{hash}}\) be the least power of two that is at least \(2048C_{\mathrm{lst}}^2\), and let \(\mathbb{F}\) be a binary field of order at least \(\max\{k_{\mathrm{hash}},4n\}\), constructed as in Section~\ref{sec:model}. For \(a\in\mathbb{F}\), the \emph{class} of a vertex \(v\) is the first \(\log k_{\mathrm{hash}}\) bits of \(av\); for distinct \(u,v\), the product \(a(u-v)\) is uniform over uniform \(a\), so the two share a class with probability exactly \(1/k_{\mathrm{hash}}\). For every \(a\) and every set of at most \(64C_{\mathrm{lst}}\) classes, color the vertices of these classes red and all other vertices blue. If the classes are those meeting \(E_S\), the expected number of red vertices of \(S\setminus E_S\) is at most \(|S||E_S|/k_{\mathrm{hash}}\le\Delta/32\). So for some \(a\) all of \(E_S\) is red and \(S\) contains at most \(\Delta/32+64C_{\mathrm{lst}}\le\Delta/16\) red vertices; we call such a coloring \emph{good} for \(S\).

\emph{Blue clusters.} Join two blue vertices if they have at least \(4t_0\) common neighbors in \(\Greg\). Under a good coloring, a blue vertex of \(S\) and a blue vertex outside \(S\) have fewer than \(2t_0\) common neighbors, fewer than \(t_0\) on each side of \(\partial S\), so every cluster (component of this graph) that meets \(S\) lies inside \(S\). Let \(S'\) be the set of blue vertices of \(S\). Every \(u\in S'\) has at least \(\Delta-t_0-\Delta/16\ge3\Delta/4\) neighbors in \(S'\), so counting walks of length two from \(u\) inside \(S'\) gives
\[
  \sum_{w\in S'}\operatorname{codeg}(u,w)\;\ge\;\Bigl(\frac{3\Delta}4\Bigr)^2\;=\;\frac{9\Delta^2}{16}.
\]
The vertices \(w\) with \(\operatorname{codeg}(u,w)<4t_0\) contribute less than \(4t_0|S|\le\Delta^2/8\), and every other \(w\) contributes at most \(\Delta\), so at least \(7\Delta/16\) vertices are joined to \(u\). Hence every cluster inside \(S\) has more than \(\Delta/3\) vertices, and at most \(3C_{\mathrm{lst}}\) clusters cover \(S'\).

\emph{Attaching red vertices.} Let \(k_{\mathrm{att}}\) be the least power of two that is at least \(4\Delta\). A red vertex with \(d_b\ge3\Delta/5\) blue neighbors \(w_0,\dots,w_{d_b-1}\), listed by identifier, is attached, for a common index \(i<k_{\mathrm{att}}\), to the cluster of \(w_{\lfloor id_b/k_{\mathrm{att}}\rfloor}\); a red vertex with fewer than \(3\Delta/5\) blue neighbors forms a singleton. The \emph{parts} are the clusters with their attached red vertices, and the singletons. For uniform \(i\), a fixed blue neighbor is the chosen one with probability at most
\[
  \frac1{d_b}+\frac1{k_{\mathrm{att}}}\;\le\;\frac5{3\Delta}+\frac1{4\Delta}\;=\;\frac{23}{12\Delta} .
\]
An attachment that joins a red vertex to a part on the other side of \(\partial S\) uses an edge of \(\partial S\), chosen at its red end, so the expected number of such crossing attachments is at most \(23|\partial S|/(12\Delta)<2\), and some index makes at most one. We try every index and every choice of at most one red vertex that forms a singleton instead of being attached. A red vertex of \(S\) with fewer than \(3\Delta/5\) blue neighbors has more than \(\Delta-3\Delta/5-\Delta/16>\Delta/3\) neighbors outside \(S\), and since \(|\partial S|<\Delta\) there are at most two such vertices. So, for the right choices, \(S\) is a union of at most \(k_{\mathrm{pt}}=3C_{\mathrm{lst}}+3\) parts.

\emph{Grouping parts.} Join two distinct parts if at least \(\delta_{\mathrm{lst}}\Delta/k_{\mathrm{pt}}^2\) edges of \(\Greg\) run between them. A part inside \(S\) is joined to fewer than \(k_{\mathrm{pt}}\) parts inside \(S\) and, since the edges to the others lie in \(\partial S\), to at most \(k_{\mathrm{pt}}^2/\delta_{\mathrm{lst}}\) parts outside; so deleting all parts of degree above \(d_{\mathrm{aux}}=\lceil k_{\mathrm{pt}}+k_{\mathrm{pt}}^2/\delta_{\mathrm{lst}}\rceil\) keeps every part of \(S\). The components induced on the parts of \(S\) group \(S\), and fewer than \(k_{\mathrm{pt}}^2\cdot\delta_{\mathrm{lst}}\Delta/k_{\mathrm{pt}}^2=\delta_{\mathrm{lst}}\Delta\) edges of \(\Greg[S]\) join different groups. Since \(|S|\) is odd, some group has an odd union \(T\subseteq S\), and \(|\partial T|<|\partial S|+\delta_{\mathrm{lst}}\Delta\).

\emph{Listing.} The list \(\mathcal{L}\) contains every singleton and, for every choice of \(a\), red classes, index and exception, every odd union of at most \(k_{\mathrm{pt}}\) parts of total size at most \(C_{\mathrm{lst}}\Delta\) visited by a walk of at most \(2k_{\mathrm{pt}}\) steps in the pruned part graph that starts at a part of size at least \((\Delta+1)/k_{\mathrm{pt}}\) and follows neighbor indices in \([d_{\mathrm{aux}}]\). If \(|\partial S|+\delta_{\mathrm{lst}}\Delta\ge\Delta\), any single vertex of \(S\) qualifies. Otherwise the odd group \(T\) above has \(|\partial T|<\Delta\), hence \(|T|\ge\Delta+1\), and one of its at most \(k_{\mathrm{pt}}\) parts has at least \((\Delta+1)/k_{\mathrm{pt}}\) vertices; a walk around a spanning tree of the group from that part visits exactly its parts.

\emph{Size and depth.} There are \(O(n)\) choices of \(a\), \(O(1)\) choices of red classes, \(O(\Delta)\) indices, \(O(n)\) exceptions, \(O(n)\) starting parts and \(d_{\mathrm{aux}}^{2k_{\mathrm{pt}}}=O(1)\) walks, so the list has polynomial size. Codegrees are entries of the square of the adjacency matrix, clusters are components, and part degrees are sums, so the primitives of Section~\ref{sec:model} build the list in \(O(\log^2n)\) depth.
\end{proof}

We now choose the sets to contract. Boundary values in \([0,(1-\dcut)\Delta)\) are split into consecutive half-open \emph{bins} of length \(\dcut\Delta/8\), numbered \(0,\dots,m_{\mathrm{bin}}\) in increasing order (the last one truncated), so \(m_{\mathrm{bin}}<8/\dcut\). Fix an integer \(C_{\mathrm{base}}\ge\max\{C_{\mathrm{size}},C_{\mathrm{un}}\}\) and an integer \(k_{\mathrm{mul}}>(1+\dcut/8)/\dcut\), and define size bounds \(C_{\mathrm{sz}}(m_{\mathrm{bin}})=C_{\mathrm{base}}\) and \(C_{\mathrm{sz}}(i)=C_{\mathrm{base}}+k_{\mathrm{mul}}C_{\mathrm{sz}}(i+1)\) for \(i<m_{\mathrm{bin}}\). The interior size constant of \cref{lem:hub} (Section~\ref{sec:dense}) is \(C_{\mathrm{ord}}=C_{\mathrm{sz}}(0)\).

\begin{lemma}[Contraction]\label{lem:contraction}
In \(O(\log^2n)\) deterministic depth one can select disjoint odd sets \(U_i\subseteq V(\Greg)\), \(i\in I_{\mathrm{con}}\), each with \(|U_i|\le C_{\mathrm{ord}}\Delta\) and \(|\partial U_i|<(1-\dcut)\Delta\), such that every odd \(X\subseteq V(\Gq)\) with \(h\) uncontracted and \(k\) contracted vertices satisfies
\begin{align}
  \operatorname{cap}(X)&\;\ge\;\bigl(1-\tfrac{17}{16}\dcut\bigr)\Delta &&\text{if } 3\le|X|\le C_{\mathrm{size}}\Delta,\label{eq:cap-moderate}\\
  \operatorname{cap}(X)&\;\ge\;\bigl(1+\tfrac18\dcut\bigr)\Delta &&\text{if } k\ge2\ \text{and}\ h<C_{\mathrm{un}}.\label{eq:cap-few}
\end{align}
\end{lemma}

\begin{proof}
\emph{Selection.} Apply \cref{lem:candidates} once, with \(C_{\mathrm{lst}}=C_{\mathrm{ord}}\) and \(\delta_{\mathrm{lst}}=\dcut/32\). Process the bins in increasing order. In bin \(i\), take the listed sets whose boundary lies in bin \(i\) and whose size is at most \(C_{\mathrm{sz}}(i)\Delta\), discard those meeting a set selected earlier, and select a maximal disjoint subfamily of the rest, as a maximal independent set of their intersection graph~\cite{luby}. Then every listed set that satisfies the size bound of its bin meets a set selected in its own bin or earlier. There are \(O(1/\dcut)\) bins, each taking \(O(\log^2n)\) depth.

\emph{Sets of uncontracted vertices.} Let \(X\) violate \eqref{eq:cap-moderate}. If \(X\) has no contracted vertex, then \(X\) is an odd set of \(\Greg\) with \(|X|\le C_{\mathrm{size}}\Delta\le C_{\mathrm{ord}}\Delta\) and \(|\partial X|=\operatorname{cap}(X)<\Delta\), so the list contains an odd \(T\subseteq X\) with
\[
  |\partial T|\;\le\;|\partial X|+\tfrac1{32}\dcut\Delta\;<\;\bigl(1-\tfrac{17}{16}\dcut+\tfrac1{32}\dcut\bigr)\Delta\;<\;(1-\dcut)\Delta,
\]
of size at most \(C_{\mathrm{size}}\Delta\le C_{\mathrm{sz}}(j)\Delta\) for its bin \(j\). So \(T\) meets a selected set; but \(T\) consists of uncontracted vertices, a contradiction.

\emph{Sets with contracted vertices.} Now let \(X\) violate \eqref{eq:cap-moderate} or \eqref{eq:cap-few} and contain \(k\ge1\) contracted vertices. Each of them contributes more than \(\dcut\Delta\) to \eqref{eq:cap-identity}, and \(\operatorname{cap}(X)<(1+\dcut/8)\Delta\) in both cases, so \(k<(1+\dcut/8)/\dcut<k_{\mathrm{mul}}\); also \(h\le C_{\mathrm{base}}\Delta\). For every contracted \(\hat u_i\in X\), \eqref{eq:cap-identity} gives, in the two cases,
\begin{align*}
  |\partial\widehat X|&\;<\;\bigl(1-\tfrac{17}{16}\dcut\bigr)\Delta-\bigl(\Delta-|\partial U_i|\bigr)\;<\;|\partial U_i|-\dcut\Delta,\\
  |\partial\widehat X|&\;<\;\bigl(1+\tfrac18\dcut\bigr)\Delta-\bigl(\Delta-|\partial U_i|\bigr)-(k-1)\dcut\Delta\;\le\;|\partial U_i|-\tfrac78\dcut\Delta,
\end{align*}
using \(k\ge2\) in the second case. Let \(i_0\) be the earliest bin of a selected set \(U_i\subseteq\widehat X\). Every selected set meeting \(\widehat X\) lies inside \(\widehat X\), since uncontracted vertices belong to no selected set, and was selected in bin \(i_0\) or later; its size is at most \(C_{\mathrm{sz}}(i_0)\Delta\). Hence
\[
  |\widehat X|\;\le\;h+k\,C_{\mathrm{sz}}(i_0)\Delta\;\le\;\bigl(C_{\mathrm{base}}+k_{\mathrm{mul}}C_{\mathrm{sz}}(i_0)\bigr)\Delta\;=\;C_{\mathrm{sz}}(i_0-1)\Delta,
\]
where \(i_0\ge1\) because \(|\partial U_{i}|>\tfrac78\dcut\Delta\) for the set of bin \(i_0\). The set \(\widehat X\) is odd with \(|\partial\widehat X|<\Delta\), so the list contains an odd \(T\subseteq\widehat X\) with
\[
  |\partial T|\;\le\;|\partial\widehat X|+\tfrac1{32}\dcut\Delta\;<\;|\partial U_i|-\tfrac34\dcut\Delta
\]
for the set \(U_i\) of bin \(i_0\). So the bin \(j\) of \(T\) precedes \(i_0\), and \(|T|\le C_{\mathrm{sz}}(i_0-1)\Delta\le C_{\mathrm{sz}}(j)\Delta\). Thus \(T\) meets a set selected in bin \(j\) or earlier, which must lie inside \(\widehat X\) and was selected in bin \(i_0\) or later, a contradiction.
\end{proof}

Every selected set has more than \(\Delta\) vertices, and its interior is completed at the end by \cref{cor:boundary} with \(\delta=\dcut\).

\subsection{Reserve matchings, odd-cut bounds, and effective resistance}\label{sec:walks}

Hub spokes are coupons for unused colors: a spoke at \(v\) is an incidence that a complete class may use instead of an edge, and the capacity of a vertex set is its boundary in the block, spokes included. Grounding the hub, that is, deleting its row and column from the Laplacian, turns every capacity into a quadratic form: if \(L\) is the grounded Laplacian of a block and \(\mathbf 1_X\) the indicator vector of \(X\), then \(\operatorname{cap}(X)=\mathbf 1_X^{\top}L\,\mathbf 1_X\). A spectral approximation of \(L\) therefore controls all capacities simultaneously, and Section~\ref{sec:tunnels} maintains such approximations throughout extraction. Two facts make this possible, and both are proved here. Every vertex has \(\Omega(\Delta)\) edge-disjoint short paths to the hub, so its effective resistance to the hub is \(O(1/\Delta)\) and no single edge carries much of any cut; this is what lets random splitting concentrate. And the edges whose fate is deferred to extraction carry a vanishing fraction of the Laplacian; the three-step walks that select them give a direct comparison.

The remaining deficit after contraction lies on odd sets with many uncontracted vertices. Replacing an edge of a matching by one spoke at each endpoint preserves every nonhub degree and adds two to the capacity of every set containing both endpoints. The catch is that every replaced edge must be colored later by the repair of Section~\ref{sec:repair}, so only a sparse matching can be withheld, and this single matching must land inside every low-capacity odd set simultaneously. For sets of moderate size we use a maximal matching of edges with many three-step walks; for large sets, a random reserve of a maximal matching.

\paragraph{Eligible vertices and the matchings.} Let
\[
  V_0=\{v\in V_{\mathrm{un}}:\ d_{\Hun}(v)\ge(1-\eps_{\mathrm{deg}})\Delta\}\quad\text{and}\quad
  V_1=\{v\in V_0:\ |N_{\Hun}(v)\cap V_0|\ge(1-\eps_{\mathrm{deg}})\Delta\};
\]
the vertices of \(V_1\) are \emph{eligible}. Write \(\mathrm{wk}_3(u,v)\) for the number of walks of length three from \(u\) to \(v\) in \(\Hun\), and call an edge \(uv\) of \(\Hun[V_1]\) \emph{qualifying} if \(\mathrm{wk}_3(u,v)\ge c_{\mathrm{walk}}\Delta^2/C_{\mathrm{int}}\). Let \(M_0\) be a maximal matching of the qualifying edges, let \(M\supseteq M_0\) be a maximal matching of \(\Hun[V_1]\), let the \emph{reserve} \(\Mres\subseteq M\) contain every edge of \(M\) independently with probability \(p\), and let \(\Mdef=M_0\setminus\Mres\) be the \emph{deferred} edges. Walk counts are entries of the cube of the adjacency matrix, and both matchings are maximal independent sets of line graphs, so both are computed in \(O(\log^2n)\) deterministic depth (Section~\ref{sec:model}).

\paragraph{Representations.} Replace every edge of \(\Mres\) by two \emph{reserve spokes}, one at each endpoint. A deferred edge has two representations: \emph{joined}, as the edge itself, and \emph{separated}, as one spoke at each endpoint. The \emph{joined block} keeps all deferred edges joined, the \emph{separated block} separates all of them, and the \emph{fixed subgraph} \(\Hfix\) deletes them, keeping every other edge and spoke. Their capacities are \(\operatorname{cap}_{\mathrm{join}}\) and \(\operatorname{cap}_{\mathrm{sep}}\), and their grounded Laplacians are \(\Ljoin\), \(\Lsep\) and \(\Lfix\). The \emph{common-hub double cover} \(\Hfix^{\mathrm{dbl}}\) has two copies \(v^+,v^-\) of every nonhub vertex and one hub \(z\); every edge \(uv\) of \(\Hfix\) lifts to \(u^+v^-\) and \(u^-v^+\), every spoke \(vz\) to \(v^+z\) and \(v^-z\), and \(L_{\mathrm{dbl}}\) is its grounded Laplacian. Since a replaced edge inside \(X\) adds two to the capacity of \(X\) and a replaced crossing edge adds nothing,
\[
  \operatorname{cap}_{\mathrm{join}}(X)=\operatorname{cap}(X)+2|\Mres[X]|\quad\text{and}\quad
  \operatorname{cap}_{\mathrm{sep}}(X)=\operatorname{cap}(X)+2\bigl|(M_0\cup\Mres)[X]\bigr|,
\]
where \(F[X]\) denotes the edges of \(F\) with both endpoints in \(X\).

\begin{lemma}[The reserve]\label{lem:reserve}
With high probability, for every \(v\in V_{\mathrm{un}}\), the number of endpoints of \(\Mres\) in \(N_{\Hun}(v)\) differs from its mean by at most \(p\Delta/100\). In particular, every such neighborhood contains at most \(2p\Delta\) endpoints of \(\Mres\), and at least \(p\Delta/20\) of them if it contains at least \(\Delta/10\) endpoints of \(M\).
\end{lemma}

\begin{proof}
The count is \(\sum_{e\in M}a_e\mathbf 1[e\in\Mres]\), where \(a_e\in\{0,1,2\}\) is the number of endpoints of \(e\) in \(N_{\Hun}(v)\). Hence \(\sum_ea_e\le\Delta\) and \(\sum_ea_e^2\le2\Delta\), and Hoeffding's inequality \eqref{eq:hoeffding} bounds the probability of a deviation above \(p\Delta/100\) by
\[
  2\exp\Bigl(-\frac{2(p\Delta/100)^2}{2\Delta}\Bigr)\;=\;2\exp\Bigl(-\frac{p^2\Delta}{10^4}\Bigr),
\]
which is polynomially small since \(\Delta>\Delta_0\). The mean is at most \(p\Delta\), and at least \(p\Delta/10\) when the neighborhood contains \(\Delta/10\) endpoints of \(M\).
\end{proof}

For an odd set \(X\), let \(T=X\cap V_{\mathrm{un}}\) be its uncontracted part, \(h=|T|\), \(k=|X|-h\), and let \(\operatorname{cap}_{\Hun}(T)=\Delta h-2|E(\Hun[T])|\) be the capacity of \(T\) in the degree-\(\Delta\) block of \(\Hun\).

\begin{lemma}[Three-walk matchings]\label{lem:walks}
Let \(X\subseteq V(\Gq)\) be odd with \(|X|\ge3\) and \(\operatorname{cap}(X)\le(1+\eta)\Delta\).
\begin{enumerate}[label=\textup{(\alph*)},leftmargin=2em,itemsep=1pt,topsep=3pt]
\item \(k<(1+\eta)/\dcut\) and \(\operatorname{cap}_{\Hun}(T)\le C_{\mathrm{cap}}\Delta\).
\item If \(h<\Delta/2\), then \(h\le2C_{\mathrm{cap}}\).
\item If \(\Delta/2\le h\le C_{\mathrm{int}}\Delta\), then \(2|M_0[T]|\ge c_{\mathrm{match}}\Delta\).
\item If \(h\ge C_{\mathrm{int}}\Delta\) and the conclusion of \cref{lem:reserve} holds, then \(2|\Mres[T]|\ge2\Delta\).
\end{enumerate}
\end{lemma}

\begin{proof}
(a) Every contracted vertex of \(X\) contributes more than \(\dcut\Delta\) to \eqref{eq:cap-identity}, so \(k\dcut\Delta<(1+\eta)\Delta\). The edges of \(\Gq[X]\) at contracted vertices number at most \(k\Delta\), so
\begin{align*}
  \operatorname{cap}_{\Hun}(T)&\;=\;\operatorname{cap}(X)-k\Delta+2|E(\Gq[X])\setminus E(\Hun[T])|\\
  &\;\le\;\operatorname{cap}(X)+k\Delta\;\le\;(1+\eta)\Bigl(1+\frac1{\dcut}\Bigr)\Delta\;\le\;C_{\mathrm{cap}}\Delta .
\end{align*}

(b) As \(\Hun\) is simple, \(\operatorname{cap}_{\Hun}(T)\ge h(\Delta-h+1)\ge h\Delta/2\) for \(h<\Delta/2\).

(c) \emph{Good vertices.} Call \(v\in T\) \emph{good} if it has at least \((1-\eps_{\mathrm{deg}}/2)\Delta\) neighbors in \(T\). Every other vertex of \(T\) contributes more than \(\eps_{\mathrm{deg}}\Delta/2\) to \(\operatorname{cap}_{\Hun}(T)\), so at most \(2C_{\mathrm{cap}}/\eps_{\mathrm{deg}}\) vertices of \(T\) are not good. Hence the graph \(H_{\mathrm{good}}\) induced on the \(n_{\mathrm{g}}\) good vertices has minimum degree at least \((1-\eps_{\mathrm{deg}})\Delta\), and the good vertices are eligible.

\emph{Many qualifying edges.} Let \(\mathrm{wk}_3^{\mathrm{good}}\) count walks of length three in \(H_{\mathrm{good}}\). A closed walk of length four is an oriented edge \((u,v)\) followed by a walk of length three from \(v\) back to \(u\), so, summing over oriented edges and using the Cauchy--Schwarz inequality over the \(n_{\mathrm{g}}^2\) ordered pairs,
\[
  \sum_{(u,v)}\mathrm{wk}_3^{\mathrm{good}}(v,u)\;=\;\sum_{u,w}\operatorname{codeg}(u,w)^2\;\ge\;\frac1{n_{\mathrm{g}}^2}\Bigl(\sum_{x}d_{H_{\mathrm{good}}}(x)^2\Bigr)^2\;\ge\;(1-\eps_{\mathrm{deg}})^4\Delta^4 .
\]
There are at most \(n_{\mathrm{g}}\Delta\le C_{\mathrm{int}}\Delta^2\) oriented edges, those below the qualifying threshold contribute less than \(c_{\mathrm{walk}}\Delta^4\), and each contributes at most \(\Delta^2\). Since walks in \(H_{\mathrm{good}}\) are walks in \(\Hun\), at least \(((1-\eps_{\mathrm{deg}})^4-c_{\mathrm{walk}})\Delta^2\ge0.8\Delta^2\) oriented edges, hence at least \(0.4\Delta^2\) edges, of \(H_{\mathrm{good}}\) are qualifying.

\emph{Few of them leave \(T\).} By maximality, every qualifying edge of \(H_{\mathrm{good}}\) has an endpoint covered by \(M_0\), and a covered vertex covers at most \(\Delta\) of them, so \(M_0\) covers at least \(0.4\Delta\) vertices of \(T\). Let \(d_{\mathrm{cr}}(v)\) be the number of edges of \(\partial_{\Hun}T\) at \(v\). If an edge \(uv\in M_0\) crosses \(T\), its walks of length three leave \(T\) at the first, middle or last step, so
\[
  \frac{c_{\mathrm{walk}}\Delta^2}{C_{\mathrm{int}}}\;\le\;\mathrm{wk}_3(u,v)\;\le\;\bigl(d_{\mathrm{cr}}(u)+d_{\mathrm{cr}}(v)\bigr)\Delta+2|\partial_{\Hun}T|\;\le\;\bigl(d_{\mathrm{cr}}(u)+d_{\mathrm{cr}}(v)\bigr)\Delta+2C_{\mathrm{cap}}\Delta ,
\]
and one endpoint has \(d_{\mathrm{cr}}\ge c_{\mathrm{walk}}\Delta/(4C_{\mathrm{int}})\) once \(\Delta\) is large. Since \(\sum_vd_{\mathrm{cr}}(v)=2|\partial_{\Hun}T|\le2C_{\mathrm{cap}}\Delta\), at most \(8C_{\mathrm{cap}}C_{\mathrm{int}}/c_{\mathrm{walk}}\) vertices have this crossing degree, and so at most that many edges of \(M_0\) cross \(T\). Therefore \(2|M_0[T]|\ge0.4\Delta-8C_{\mathrm{cap}}C_{\mathrm{int}}/c_{\mathrm{walk}}\ge\Delta/4=c_{\mathrm{match}}\Delta\).

(d) \emph{Many matched good vertices.} Define good vertices as in (c); again at most \(2C_{\mathrm{cap}}/\eps_{\mathrm{deg}}\) vertices of \(T\) are not good, and the good vertices induce minimum degree at least \((1-\eps_{\mathrm{deg}})\Delta\) and are eligible. Let \(m_{\mathrm{g}}\) and \(n_{\mathrm{g}}-m_{\mathrm{g}}\) be the numbers of matched and unmatched good vertices. By maximality of \(M\) in \(\Hun[V_1]\), every good neighbor of an unmatched good vertex is matched, so counting the edges between them,
\[
  (n_{\mathrm{g}}-m_{\mathrm{g}})(1-\eps_{\mathrm{deg}})\Delta\;\le\;m_{\mathrm{g}}\Delta ,
\]
and hence \(m_{\mathrm{g}}\ge n_{\mathrm{g}}/3\).
Let \(n_{10}\) be the number of good vertices with at least \(\Delta/10\) matched neighbors. Counting pairs of a matched good vertex and a good neighbor,
\[
  \frac{n_{\mathrm{g}}}3(1-\eps_{\mathrm{deg}})\Delta\;\le\;n_{10}\Delta+(n_{\mathrm{g}}-n_{10})\frac{\Delta}{10} ,
\]
and hence \(n_{10}\ge n_{\mathrm{g}}/5\).

\emph{Many reserved edges inside \(T\).} By \cref{lem:reserve}, each of these \(n_{10}\) vertices has at least \(p\Delta/20\) endpoints of \(\Mres\) among its neighbors. A reserve endpoint inside \(T\) is counted at most \(\Delta\) times in the sum of these counts, and the endpoints outside \(T\) are counted at most \(|\partial_{\Hun}T|\le C_{\mathrm{cap}}\Delta\) times in total, so at least \(pn_{\mathrm{g}}/100-C_{\mathrm{cap}}\) reserve endpoints lie in \(T\). At most \(C_{\mathrm{cap}}\Delta\) of them have their mate outside \(T\). Since \(n_{\mathrm{g}}\ge h-2C_{\mathrm{cap}}/\eps_{\mathrm{deg}}\) and \(h\ge C_{\mathrm{int}}\Delta\),
\[
  2|\Mres[T]|\;\ge\;\frac{p\,n_{\mathrm{g}}}{100}-C_{\mathrm{cap}}-C_{\mathrm{cap}}\Delta\;\ge\;\frac{pC_{\mathrm{int}}\Delta}{200}-2C_{\mathrm{cap}}\Delta\;\ge\;2\Delta .
\qedhere
\]
\end{proof}

\begin{lemma}[Capacities of the two representations]\label{lem:two-caps}
Assume the conclusions of \cref{lem:contraction,lem:reserve}. Every odd \(X\subseteq V(\Gq)\) with \(|X|\ge3\) satisfies
\begin{align*}
  \operatorname{cap}_{\mathrm{join}}(X),\ \operatorname{cap}_{\mathrm{sep}}(X)&\;\ge\;\bigl(1+\tfrac18\dcut\bigr)\Delta &&\text{if } h<C_{\mathrm{un}},\\
  \operatorname{cap}_{\mathrm{join}}(X)\;\ge\;\bigl(1-\tfrac{17}{16}\dcut\bigr)\Delta,\quad\operatorname{cap}_{\mathrm{sep}}(X)&\;\ge\;(1+\eta)\Delta &&\text{if } h\ge C_{\mathrm{un}}.
\end{align*}
\end{lemma}

\begin{proof}
Both capacities are at least \(\operatorname{cap}(X)\), so we may assume \(\operatorname{cap}(X)\le(1+\eta)\Delta\).

\emph{Few uncontracted vertices.} Let \(h<C_{\mathrm{un}}\). If \(k\ge2\), apply \eqref{eq:cap-few}. If \(k=0\), then \(X\subseteq V_{\mathrm{un}}\) and \(\operatorname{cap}(X)\ge h(\Delta-h+1)\ge3(\Delta-C_{\mathrm{un}})\). If \(k=1\), with contracted vertex \(\hat u_i\), then \(h\ge2\) is even, \(\Hun[T]\) has at most \(h(h-1)/2\) edges and \(\hat u_i\) has fewer than \((1-\dcut)\Delta\) edges, so
\[
  \operatorname{cap}(X)\;\ge\;\Delta(h+1)-h(h-1)-2(1-\dcut)\Delta\;\ge\;(1+2\dcut)\Delta-C_{\mathrm{un}}^2 .
\]
For large \(\Delta\) each case gives at least \((1+\dcut/8)\Delta\).

\emph{Many uncontracted vertices.} Let \(h\ge C_{\mathrm{un}}>2C_{\mathrm{cap}}+4\); then \(h\ge\Delta/2\) by \cref{lem:walks}(b). If \(h\ge C_{\mathrm{int}}\Delta\), then \cref{lem:walks}(d) gives \(\operatorname{cap}_{\mathrm{sep}}(X)\ge\operatorname{cap}_{\mathrm{join}}(X)\ge2|\Mres[T]|\ge2\Delta\). Otherwise \(|X|=h+k<C_{\mathrm{int}}\Delta+(1+\eta)/\dcut\le C_{\mathrm{size}}\Delta\), so \eqref{eq:cap-moderate} and \cref{lem:walks}(c) give
\begin{align*}
  \operatorname{cap}_{\mathrm{join}}(X)&\;\ge\;\operatorname{cap}(X)\;\ge\;\bigl(1-\tfrac{17}{16}\dcut\bigr)\Delta,\\
  \operatorname{cap}_{\mathrm{sep}}(X)&\;\ge\;\operatorname{cap}(X)+2|M_0[T]|\;\ge\;\bigl(1-\tfrac{17}{16}\dcut+c_{\mathrm{match}}\bigr)\Delta\;\ge\;(1+\eta)\Delta .
\qedhere
\end{align*}
\end{proof}

The next lemma is the source of all leverage bounds in Section~\ref{sec:tunnels}. Its proof grows edge-disjoint paths to the hub outward from the vertices that have them for structural reasons: contracted vertices have many deficit spokes, vertices with many edges to contracted vertices reach those spokes in two steps, and vertices with many reserved neighbors reach the reserve spokes in two steps. Maximality of the matching \(M\) shows that every other vertex sees many vertices of these kinds.

\begin{lemma}[Short paths to the hub]\label{lem:hub-paths}
Suppose that every contracted vertex has at least \((\dcut-\eps_{\mathrm{dum}})\Delta\) deficit spokes and that the conclusion of \cref{lem:reserve} holds. There are constants \(c_{\mathrm{path}}>0\) and \(\ell_{\mathrm{path}}=5\) such that, in \(\Hfix\) and in \(\Hfix^{\mathrm{dbl}}\), every nonhub vertex has at least \(c_{\mathrm{path}}\Delta\) edge-disjoint paths of length at most \(\ell_{\mathrm{path}}\) to the hub. Consequently every nonhub vertex has effective resistance at most \(C_{\mathrm{res}}/\Delta\) to the hub in both graphs, where \(C_{\mathrm{res}}=\ell_{\mathrm{path}}/c_{\mathrm{path}}\).
\end{lemma}

\begin{proof}
\emph{Extension.} Say that a vertex has the \emph{\((c_1,\ell)\)-property} if it has at least \(c_1\Delta\) edge-disjoint paths of length at most \(\ell\) to the hub. Suppose that a vertex \(v\) is joined by edges of \(\Hfix\) to distinct vertices \(w_1,\dots,w_{k_{\mathrm{nb}}}\) with the \((c_1,\ell)\)-property, where \(k_{\mathrm{nb}}=\lceil\min\{c_2,c_1/(\ell+2)\}\Delta\rceil\). Process them in order. If the edge \(vw_j\) is still unused, extend it by a path of \(w_j\) that avoids all edges used so far, and cut the resulting walk at its last visit to \(v\). Every new path uses exactly one edge at \(v\) and at most \(\ell+1\) edges in total, so before step \(j\) at most \((j-1)(\ell+1)+1<c_1\Delta\) edges are blocked, each blocking at most one path of \(w_j\), and the extension exists. A neighbor is skipped only if an earlier path used its edge, which happens at most once per path, so at least half of the \(w_j\) start paths, and \(v\) has the \((\frac12\min\{c_2,c_1/(\ell+2)\},\ell+1)\)-property.

\emph{Cases.} Deleting the deferred edges removes at most one edge at every vertex, since they form a matching.
\begin{enumerate}[label=\textup{(\roman*)},leftmargin=2em,itemsep=1pt,topsep=3pt]
\item A contracted vertex has at least \((\dcut-\eps_{\mathrm{dum}})\Delta\ge\dcut\Delta/2\) spokes, paths of length one.
\item An uncontracted vertex with at least \(\eps_{\mathrm{deg}}\Delta/2\) edges to contracted vertices takes at most \(\dcut\Delta/2\) of these edges at each contracted neighbor and extends each of them by a distinct spoke at that neighbor, which has at least \(\dcut\Delta/2\) spokes; this gives \(\min\{\eps_{\mathrm{deg}},\dcut\}\Delta/2\) paths of length two.
\item A vertex of \(V_{\mathrm{un}}\setminus V_0\) has more than \(\eps_{\mathrm{deg}}\Delta\) edges to contracted vertices; apply (ii).
\item A vertex of \(V_0\setminus V_1\) has more than \(\eps_{\mathrm{deg}}\Delta\) edges to contracted vertices or to \(V_{\mathrm{un}}\setminus V_0\), hence at least \(\eps_{\mathrm{deg}}\Delta/2\) of one kind; apply (ii), or extend from (iii).
\item A vertex of \(V_1\) with fewer than \(\Delta/2\) neighbors in \(V_1\) has more than \(\Delta/2\) edges to contracted vertices or to \(V_{\mathrm{un}}\setminus V_1\); apply (ii), or extend from (iii) and (iv).
\item A vertex with at least \(\Delta/4\) neighbors matched by \(M\) has, by \cref{lem:reserve}, at least \(p\Delta/20\) neighbors with a reserve spoke; at most one of these is its own mate, and the others give paths of length two.
\item Let \(v\in V_1\) have at least \(\Delta/2\) neighbors in \(V_1\) and fewer than \(\Delta/4\) matched neighbors. Then at least \(\Delta/4\) of its neighbors in \(V_1\) are unmatched. By maximality of \(M\) in \(\Hun[V_1]\), every neighbor in \(V_1\) of such a vertex is matched; so each of them falls under (v) or (vi). Extend from these.
\end{enumerate}
Each extension adds one to the length, and the longest chain of extensions, through (iii), (iv), (v) and (vii), starts from length two, so all lengths are at most five; every constant involved is absolute.

\emph{Double cover and resistance.} A path \(v=x_0,x_1,\dots,x_\ell=z\) lifts to a path from \(v^+\), alternating between the two copies and ending at the common hub, and edge-disjoint paths lift to edge-disjoint paths; the same holds from \(v^-\). Finally, a unit flow split equally over \(t\) edge-disjoint paths of length at most \(\ell\) has energy at most \(t\cdot\ell\cdot t^{-2}=\ell/t\), and by Thomson's principle the effective resistance is at most the energy of any unit flow.
\end{proof}

Finally, the deferred edges are spectrally negligible. Every deferred edge \(vw\) is qualifying, so its endpoints are joined by many walks of length three through fixed edges, and no fixed edge lies on many such walks. Routing the potential difference \(x_v-x_w\) along these walks bounds the energy of all deferred edges by a small multiple of the energy of the fixed subgraph.

\begin{lemma}[Spectral comparison]\label{lem:comparison}
With the absolute constant \(C_{\mathrm{cmp}}=36C_{\mathrm{int}}/c_{\mathrm{walk}}\),
\[
  \Lfix\;\preceq\;\Ljoin\;\preceq\;\Bigl(1+\frac{C_{\mathrm{cmp}}}{\Delta}\Bigr)\Lfix .
\]
\end{lemma}

\begin{proof}
For a vector \(x\) on the nonhub vertices, extended by \(x_z=0\), we have \(x^\top\Ljoin x=x^\top\Lfix x+\sum_{vw\in\Mdef}(x_v-x_w)^2\), which gives the lower bound.

\emph{Walks avoiding \(M\).} Orient every deferred edge \(vw\) and let \(\mathcal{P}_{vw}\) be the set of walks \(v=a_0,a_1,a_2,a_3=w\) in \(\Hun\) that use no edge of \(M\). At each of the three positions at most \(\Delta\) of the walks counted by \(\mathrm{wk}_3(v,w)\) use an edge of \(M\): at the first position that edge is \(vw\) itself, at the last position it is \(vw\), and at the middle position \(a_2\) is the mate of \(a_1\). Hence
\[
  |\mathcal{P}_{vw}|\;\ge\;\frac{c_{\mathrm{walk}}\Delta^2}{C_{\mathrm{int}}}-3\Delta\;\ge\;\frac{c_{\mathrm{walk}}\Delta^2}{2C_{\mathrm{int}}},
\]
and every walk in \(\mathcal{P}_{vw}\) uses only edges of \(\Hfix\).

\emph{Load.} Over all deferred edges, every edge \(e\) of \(\Hun\) appears at most \(2\Delta\) times at each position. At the first position an orientation of \(e\) fixes \(a_0\), hence its mate \(a_3\), leaving at most \(\Delta\) choices of \(a_2\); the last position is symmetric; at the middle position an orientation leaves at most \(\Delta\) choices of \(a_0\), whose mate is \(a_3\).

\emph{Energy.} By the Cauchy--Schwarz inequality \((y_1+y_2+y_3)^2\le3(y_1^2+y_2^2+y_3^2)\), averaging over the walks and summing over the deferred edges,
\begin{align*}
  \sum_{vw\in\Mdef}(x_v-x_w)^2
  &\;\le\;\sum_{vw\in\Mdef}\frac{3}{|\mathcal{P}_{vw}|}\sum_{(a_0,\dots,a_3)\in\mathcal{P}_{vw}}\ \sum_{i<3}(x_{a_i}-x_{a_{i+1}})^2\\
  &\;\le\;\frac{2C_{\mathrm{int}}}{c_{\mathrm{walk}}\Delta^2}\cdot3\cdot3\cdot2\Delta\sum_{uu'\in E(\Hun)\setminus M}(x_u-x_{u'})^2\;\le\;\frac{36C_{\mathrm{int}}}{c_{\mathrm{walk}}\Delta}\,x^\top\Lfix x .
\qedhere
\end{align*}
\end{proof}

The walks avoid the contracted vertices and the hub, so the pre-clearing of the next subsection does not affect \cref{lem:comparison}.

\subsection{Heavy-pair tables and dummy parallel edges}\label{sec:preclear}

Extraction will leave a residual multigraph of polylogarithmic degree \(\dres\) in which an uncontracted vertex may be joined to a contracted vertex by many parallel edges. Section~\ref{sec:residual} colors it by dividing the residual palette into groups and distributing the copies of each heavy pair among the groups according to tables fixed in advance; within a group, the heavy pairs form components of bounded size, and the subpalettes of the group see bipartite graphs. This imposes two requirements now. The tables must be computed from \(\Gq\) alone, before extraction, because the residual multiplicities are only known afterwards; Section~\ref{sec:tunnels} preserves normalized multiplicities closely enough for the same tables to remain valid. And no residual edge may join two contracted vertices of one component, since a bipartition would put them on the same side. Such edges are removed in advance by \emph{pre-clearing}: we pay for a few dummy parallel copies of each offending pair with deficit spokes, so that at the end of extraction only dummy copies remain uncolored.

\paragraph{Heavy pairs and constants.} Call an uncontracted vertex \(v\) a \emph{row} if it has a contracted neighbor \(\hat u\) with \(\mult_{\Gq}(v,\hat u)\ge\dcut\Delta/4\), and call the contracted vertices \emph{columns}. The \emph{heavy-pair graph} \(H_{\mathrm{hvy}}\) is the bipartite graph on rows and columns with an edge \(e=v\hat u\) whenever \(\mult_{\Gq}(v,\hat u)\ge\Delta/(2C_{\mathrm{mult}}\log n)\), weighted by \(x_e=\mult_{\Gq}(v,\hat u)/\Delta\); write \(x_v\) and \(x_{\hat u}\) for the weighted degrees. Then \(\dcut/4\le x_v\le1\) at every row and \(x_{\hat u}\le1\) at every column. The constants of the tables depend only on \(\dcut\). For this subsection only their hierarchy \(1\gg\dcut\gg k_{\mathrm{tab}}^{-1}\gg\eps_{\mathrm{rel}}\gg\eps_{\mathrm{sh}}\) matters; one explicit choice is
\begin{align*}
  k_{\mathrm{tab}}&=\lceil16000/\dcut^2\rceil, &
  \eps_{\mathrm{dsg}}&=\min\{\dcut/16,\ 1/(8k_{\mathrm{tab}})\}, &
  k_{\mathrm{dsg}}&=\lceil1/\eps_{\mathrm{dsg}}\rceil,\\
  \eps_{\mathrm{tab}}&=\frac{\eps_{\mathrm{dsg}}}{2000(k_{\mathrm{dsg}}+1)}, &
  \eps_{\mathrm{rsv}}&=\frac{\eps_{\mathrm{tab}}}{1000}, &
  \eps_{\mathrm{rel}}&=\frac{\eps_{\mathrm{rsv}}\dcut}{4000},\\
  \eps_{\mathrm{sh}}&=\frac{\eps_{\mathrm{rel}}}{100}, &
  k_{\mathrm{sh}}&=\Bigl\lfloor(2k_{\mathrm{tab}}+5)\Bigl(1+\frac{k_{\mathrm{tab}}}{\eps_{\mathrm{sh}}}\Bigr)\Bigr\rfloor+1, &
  k_{\mathrm{diam}}&=4(k_{\mathrm{sh}}+2k_{\mathrm{tab}}+3),
\end{align*}
\(C_{\mathrm{tab}}=(k_{\mathrm{tab}}+3)^{k_{\mathrm{diam}}+1}\), \(C_{\mathrm{mult}}=\lceil1200C_{\mathrm{tab}}/\eps_{\mathrm{tab}}^2\rceil\), and \(\eps_{\mathrm{mult}}\le\eps_{\mathrm{rel}}/200\). The constants \(\eps_{\mathrm{dsg}}\), \(k_{\mathrm{dsg}}\), \(\eps_{\mathrm{tab}}\) and \(\eps_{\mathrm{rsv}}\) are used in Section~\ref{sec:residual}; they are fixed here because \(C_{\mathrm{mult}}\) depends on them. A \emph{table} is a nonnegative function on \(E(H_{\mathrm{hvy}})\), and its \emph{support graph} consists of its positive entries.

\begin{lemma}[Tables of heavy pairs]\label{lem:tables}
With high probability, a randomized CREW PRAM constructs in \(O(\log^3n)\) depth tables \(y^{(1)},\dots,y^{(g)}\), where \(g\) is a power of two with \(g=\Theta(\log^2n)\), such that every table \(y\) satisfies
\begin{enumerate}[label=\textup{(\roman*)},leftmargin=2em,itemsep=1pt,topsep=3pt]
\item \(\sum_{e\ni v}y_e=x_v\) at every row \(v\), and \(\sum_{e\ni\hat u}y_e\le x_{\hat u}+\dcut/128\) at every column \(\hat u\);
\item every positive entry is at least \(1/k_{\mathrm{tab}}\), and every component of the support graph has at most \(C_{\mathrm{tab}}\) vertices;
\end{enumerate}
and the mean table satisfies \((1-\eps_{\mathrm{rel}}/2)x_e\le\frac1g\sum_iy^{(i)}_e\le(1+\eps_{\mathrm{rel}}/2)x_e\) for every edge \(e\).
\end{lemma}

\begin{proof}
We first build integer tables whose average reproduces the weights, then remove all cycles from their supports by an unbiased random walk, then cut the resulting trees into pieces of bounded diameter by moving mass down bands of levels, and finally sample.

\emph{Integer tables.} For a row \(v\) put \(k_v=\lfloor k_{\mathrm{tab}}x_v\rfloor\ge1\) and \(\lambda_v=x_v/k_v\), so that \(1/k_{\mathrm{tab}}\le\lambda_v\le1/(k_{\mathrm{tab}}-4/\dcut)\). Let \(k_{\mathrm{rd}}\) be a power of two with \(80\log^2n/\eps_{\mathrm{rel}}\le k_{\mathrm{rd}}<160\log^2n/\eps_{\mathrm{rel}}\). In every row, round the numbers \(k_{\mathrm{rd}}x_e/\lambda_v\), which sum to \(k_{\mathrm{rd}}k_v\), to integers \(n_e\) with \(|n_e-k_{\mathrm{rd}}x_e/\lambda_v|<1\) and the same sum, rounding up the largest fractional parts. Split row \(v\) into \(k_v\) vertices of degree exactly \(k_{\mathrm{rd}}\), and column \(\hat u\) into as few vertices of degree at most \(k_{\mathrm{rd}}\) as possible, distributing the \(n_e\) copies of each edge in index order. By \cref{lem:bipartite-coloring}, with \(k_{\mathrm{rd}}\) a power of two, the copies split into \(k_{\mathrm{rd}}\) matchings covering every row vertex, and matching \(j\) defines an integer table \(f_j\) with row sums \(k_v\). A column has at most \(2C_{\mathrm{mult}}\log n\le k_{\mathrm{rd}}\) heavy edges, each rounded up by less than one, so it is split into at most \(k_{\mathrm{tab}}x_{\hat u}+2\) vertices, and every column sum of \(f_j\) is at most \(k_{\mathrm{tab}}x_{\hat u}+2\). The mean of the scaled entry \(\lambda_vf_j(e)\) over \(j\) is \(\lambda_vn_e/k_{\mathrm{rd}}\), within \(1/k_{\mathrm{rd}}\) of \(x_e\).

\emph{Eliminating cycles.} Each table \(f\) is processed by a random walk of
\[
  k_{\mathrm{it}}\;=\;4k_{\mathrm{tab}}^2\Bigl\lceil\ln\bigl(k_{\mathrm{tab}}^2|E(H_{\mathrm{hvy}})|\bigr)+(c+3)\ln n\Bigr\rceil\;=\;O(\log n)
\]
steps, where \(c\) is the failure exponent. In a step, take a spanning forest of the support of \(f\), give every fundamental cycle an independent fair bit, and let \(F_{\mathrm{even}}\) be the symmetric difference of the cycles whose bit is one. This edge set has even degrees, and it contains every non-bridge of the support with probability \(1/2\). Pair its edges at every vertex into closed trails, of even length since the graph is bipartite, let \(f^{\mathrm{alt}}\) alternate \(+1\) and \(-1\) along every trail and vanish elsewhere, and replace \(f\) by \(f+f^{\mathrm{alt}}\) or \(f-f^{\mathrm{alt}}\) with probability \(1/2\) each. Both are nonnegative integer tables, because positive entries are at least one, with the same row and column sums, supports inside that of \(f\), and average \(f\). Entries are at most \(k_{\mathrm{tab}}\), so the potential
\[
  \Phi(f)\;=\;\sum_{e}f_e(2k_{\mathrm{tab}}-f_e),
\]
summed over the non-bridges \(e\) of the support, lies in \([0,k_{\mathrm{tab}}^2|E(H_{\mathrm{hvy}})|]\), and it is at least one whenever the support has a cycle. Supports only shrink, so a bridge stays a bridge. A changed non-bridge changes by a fair \(\pm1\), which lowers its summand by exactly one in expectation, and every non-bridge changes with probability \(1/2\), so, if \(F_{\mathrm{cyc}}\) is the set of non-bridges of the support,
\[
  \mathbb{E}\bigl[\Phi(f_{\mathrm{new}})\bigm|f\bigr]\;\le\;\Phi(f)-\tfrac12|F_{\mathrm{cyc}}|\;\le\;\Bigl(1-\frac1{2k_{\mathrm{tab}}^2}\Bigr)\Phi(f).
\]
After \(k_{\mathrm{it}}\) steps the expected potential is at most \(n^{-c-3}\), so the final table is acyclic with probability at least \(1-n^{-c-3}\). The walk is a martingale, so every entry keeps its mean, and conditioning on acyclicity changes the means by at most \(2k_{\mathrm{tab}}n^{-c-3}\).

\emph{Bounding the components.} A long path in a tree is cut by a band of \(k_{\mathrm{tab}}+1\) consecutive levels: an active row whose parent edge stays positive pushes at least one unit more than each active grandchild row below it, and since no entry exceeds \(k_{\mathrm{tab}}\), no chain of positive parent edges can cross a whole band.

\emph{The shift rule.} Apply to an acyclic table a band shift with a uniform \(s\in\{0,\dots,k_{\mathrm{sh}}-1\}\). Root every tree of the support at a column and number its levels of rows \(0,1,2,\dots\) by depth. A row of level \(\ell\) is \emph{active} if \((\ell-s)\bmod k_{\mathrm{sh}}\in\{0,\dots,k_{\mathrm{tab}}\}\), so the active rows form bands of \(k_{\mathrm{tab}}+1\) consecutive levels. Inside every band, from the deepest level upward, every active row \(u\) moves an amount \(t_u\) from the edge to its parent column onto the edges to its child columns. The edge from \(u\) to a child column \(\hat u'\) may receive at most \(1+\sum_vt_v\), summed over the active child rows \(v\) of \(\hat u'\), and \(u\) moves as much as these capacities and its parent entry allow, filling child edges in index order; inactive rows have \(t_v=0\). Row sums are preserved, no new edge appears, and a column gains at most one unit, since it gains at most \(1+\sum_vt_v\) on its parent edge and loses \(\sum_vt_v\) on its child edges.

\emph{Diameter and mean change.} If the parent edge of an active row \(u\) stays positive, then all its child edges were filled to capacity, so \(t_u\ge1+t_v\) for every active grandchild row \(v\). Along a descending chain \(u_0,u_1,\dots,u_{k_{\mathrm{tab}}}\) of active rows with positive parent edges, each a grandchild of the previous one, the parent entry of \(u_0\) is at most \(k_{\mathrm{tab}}\) and stays positive, so
\[
  k_{\mathrm{tab}}\;>\;t_{u_0}\;\ge\;1+t_{u_1}\;\ge\;\cdots\;\ge\;k_{\mathrm{tab}}+t_{u_{k_{\mathrm{tab}}}}\;\ge\;k_{\mathrm{tab}},
\]
a contradiction. Hence no descending path crosses a whole band with all its parent edges positive, every component spans fewer than \(k_{\mathrm{sh}}+k_{\mathrm{tab}}+1\) levels of rows, and its diameter is at most \(k_{\mathrm{diam}}\). Rows have at most \(k_{\mathrm{tab}}\) positive entries and columns at most \(k_{\mathrm{tab}}+3\), so every component has at most \(C_{\mathrm{tab}}\) vertices. An entry \(f_e\) changes by at most \(k_{\mathrm{tab}}\), and only if its row is active, which happens for \(k_{\mathrm{tab}}+1\) of the \(k_{\mathrm{sh}}\) shifts. Positive entries are at least one, so the entry \(f^{(s)}_e\) after the shift \(s\) satisfies
\[
  \frac1{k_{\mathrm{sh}}}\sum_{s<k_{\mathrm{sh}}}\bigl|f^{(s)}_e-f_e\bigr|\;\le\;\frac{k_{\mathrm{tab}}(k_{\mathrm{tab}}+1)}{k_{\mathrm{sh}}}\,f_e\;\le\;\eps_{\mathrm{sh}}f_e ,
\]
and zero entries stay zero.

\emph{Scaling and sampling.} Scale every row \(v\) by \(\lambda_v\). Positive entries become at least \(1/k_{\mathrm{tab}}\), row sums become \(x_v\), and, by the choice of \(k_{\mathrm{tab}}\) and \(x_{\hat u}\le1\),
\[
  \sum_{e\ni\hat u}y_e\;\le\;\frac{k_{\mathrm{tab}}x_{\hat u}+3}{k_{\mathrm{tab}}-4/\dcut}\;\le\;x_{\hat u}+\frac{\dcut}{128}.
\]
Each of the \(g\) tables is produced independently: choose \(j\) uniformly, run the walk on \(f_j\), apply a uniform shift, and scale. The scaled entry at \(e\) lies in \([0,1]\), and its mean is within a factor \(1\pm\eps_{\mathrm{rel}}/4\) of \(x_e\): the rounding error \(1/k_{\mathrm{rd}}\) is at most \(\eps_{\mathrm{rel}}x_e/16\) because \(x_e\ge1/(2C_{\mathrm{mult}}\log n)\), the walk adds a negligible error, and the shift a factor \(1\pm\eps_{\mathrm{sh}}\). Take \(g\) to be the least power of two that is at least \(10^5C_{\mathrm{mult}}\log^2n/\eps_{\mathrm{rel}}^2\). Since \(gx_e\ge5\cdot10^4\log n/\eps_{\mathrm{rel}}^2\), the Chernoff bound \eqref{eq:chernoff} bounds the probability that the empirical mean at \(e\) deviates from its expectation by more than \((\eps_{\mathrm{rel}}/4)x_e\) by a polynomially small quantity, and a union bound over the edges finishes the proof.

\emph{Depth.} A walk step takes a spanning forest in \(O(\log^2n)\) depth (Section~\ref{sec:model}), the parities of the tree edges as subtree sums, and the trails by pairing and ranking; so the walk takes \(O(\log^3n)\) depth. The coloring takes \(O(\log k_{\mathrm{rd}}\log n)\) depth and a band shift \(O(k_{\mathrm{tab}}\log n)\). All \(g\) tables are built in parallel.
\end{proof}

\begin{lemma}[Pre-clearing]\label{lem:preclear}
\emph{Pre-clear} every pair of contracted vertices \(\hat u,\hat u'\) joined by an edge of \(\Gq\) that lie in a common component of the support graph of some table, or satisfy \(\mult_{\Gq}(\hat u,\hat u')\ge\Delta/(2C_{\mathrm{mult}}\log n)\): add \(2\dstop2\) parallel \emph{dummy} copies of the edge \(\hat u\hat u'\), and delete \(2\dstop2\) deficit spokes at each of \(\hat u\) and \(\hat u'\). Then the following hold.
\begin{enumerate}[label=\textup{(\alph*)},leftmargin=2em,itemsep=1pt,topsep=3pt]
\item Every contracted vertex loses at most \(\eps_{\mathrm{dum}}\Delta\) deficit spokes; all degrees stay \(\Delta\); and \(\Hun\), \(M_0\), \(M\) and \(\Mres\) are unchanged.
\item In the joined and separated representations built after pre-clearing, every odd \(X\) with \(|X|\ge3\) satisfies
\begin{align*}
  \operatorname{cap}_{\mathrm{join}}(X),\ \operatorname{cap}_{\mathrm{sep}}(X)&\;\ge\;\bigl(1+\tfrac1{16}\dcut\bigr)\Delta &&\text{if } h<C_{\mathrm{un}},\\
  \operatorname{cap}_{\mathrm{join}}(X)\;\ge\;(1-2\dcut)\Delta,\quad\operatorname{cap}_{\mathrm{sep}}(X)&\;\ge\;\bigl(1+\tfrac12\eta\bigr)\Delta &&\text{if } h\ge C_{\mathrm{un}}.
\end{align*}
\item If, at the end of extraction, at most \(2\dstop2\) of the parallel copies of a pre-cleared pair are uncolored, then permuting the identities of these copies makes every uncolored copy a dummy copy, keeps every color class a matching of \(\Gq\), and does not change the set of colors at any vertex.
\end{enumerate}
\end{lemma}

\begin{proof}
(a) In every table, a contracted vertex lies in one component, which has at most \(C_{\mathrm{tab}}\) vertices; and it has at most \(2C_{\mathrm{mult}}\log n\) neighbors of multiplicity at least \(\Delta/(2C_{\mathrm{mult}}\log n)\), since its degree is less than \(\Delta\). So it lies in at most \(g(C_{\mathrm{tab}}-1)+2C_{\mathrm{mult}}\log n\) pre-cleared pairs, and loses at most
\[
  2\dstop2\bigl(g(C_{\mathrm{tab}}-1)+2C_{\mathrm{mult}}\log n\bigr)\;=\;O(\log^6n)\;\le\;\eps_{\mathrm{dum}}\Delta
\]
deficit spokes, since \(\Delta>\Ccut\log^9n\) with \(\Ccut\) sufficiently large. Each dummy copy replaces one spoke at each of its endpoints, so all degrees stay \(\Delta\). Pre-clearing touches only contracted vertices and their spokes.

(b) An internal dummy copy of \(X\) replaces two spokes counted in the boundary of \(X\) by an internal edge, and a crossing dummy copy replaces a crossing spoke by a crossing edge. So each capacity drops by at most \(\sum_{\hat u\in X}\eps_{\mathrm{dum}}\Delta=k\,\eps_{\mathrm{dum}}\Delta\). If \(k\ge4/\dcut\), the remaining deficit spokes at the contracted vertices of \(X\) give capacity at least \(k(\dcut-\eps_{\mathrm{dum}})\Delta\ge3\Delta\). Otherwise the drop is at most \(4\eps_{\mathrm{dum}}\Delta/\dcut\le\min\{\dcut/64,\ \eta/8\}\Delta\), and \cref{lem:two-caps} gives the claim.

(c) The parallel copies of a pair join the same two vertices of \(\Gq\), so permuting their identities moves colors only among edges with the same endpoints. Every color class stays a matching, the colors at every vertex are unchanged, and since there are \(2\dstop2\) dummy copies, all uncolored copies can be made dummies. The recorded endpoints in \(\Greg\) of the real copies are carried along with their new colors.
\end{proof}

Pre-clearing changes \(\Gq\) only between contracted vertices, so \cref{lem:walks,lem:comparison} still apply, and \cref{lem:hub-paths} applies because every contracted vertex keeps at least \((\dcut-\eps_{\mathrm{dum}})\Delta\) deficit spokes. We summarize what Section~\ref{sec:tunnels} uses.

\begin{definition}[The initial block]\label{def:initial-block}
The \emph{initial block} \(\mathcal{B}_0\) is the degree-\(\Delta\) block of \(\Gq\) after pre-clearing, with the edges of \(\Mres\) replaced by reserve spokes and the edges of \(\Mdef\) held in both representations. Its \emph{objects} are its edges, its spokes, and its deferred edges. For a neighborhood \(N_{\Hun}(v)\), the \emph{distinguished incidences} are the two incidences of every deferred edge that meets \(N_{\Hun}(v)\).
\end{definition}

\begin{lemma}[Properties of the initial block]\label{lem:initial-block}
With high probability, the initial block has the following properties.
\begin{enumerate}[label=\textup{(\alph*)},leftmargin=2em,itemsep=1pt,topsep=3pt]
\item Every nonhub vertex has degree \(\Delta\) in both representations, and every contracted vertex has at least \((\dcut-\eps_{\mathrm{dum}})\Delta\) deficit spokes.
\item Every nonsingleton odd set satisfies the capacity bounds of \cref{lem:preclear}(b).
\item Every nonhub vertex has effective resistance at most \(C_{\mathrm{res}}/\Delta\) to the hub in \(\Hfix\) and in \(\Hfix^{\mathrm{dbl}}\), and \(\Lfix\preceq\Ljoin\preceq(1+C_{\mathrm{cmp}}/\Delta)\Lfix\).
\item Every neighborhood \(N_{\Hun}(v)\) contains at most \(2p\Delta\) endpoints of \(\Mres\) and at most \(2\Delta\) distinguished incidences.
\end{enumerate}
\end{lemma}

\begin{proof}
Parts (a)--(c) restate \cref{lem:preclear,lem:hub-paths,lem:comparison}, and (d) restates \cref{lem:reserve} together with the fact that a neighborhood has at most \(\Delta\) vertices, each in at most one deferred edge.
\end{proof}

All of Section~\ref{sec:quotient} takes \(O(\log^3n)\) depth: \(O(\log^2n)\) for the contraction and the matchings, and \(O(\log^3n)\) for the tables.

\section{Extracting color classes as global matchings}\label{sec:tunnels}

This section reduces the degree of the initial block \(\mathcal{B}_0\) of \cref{def:initial-block} from \(\Delta\) to \(\dres=\Theta(\log^4n)\) by extracting complete classes, each of which becomes a color class. Every extracted class must come from a block that admits uniform marginals, and we certify this for all queried blocks simultaneously by tracking three grounded Laplacians, each within a small relative error of its initial value scaled by the degree. Two tools reduce the degree, and each works only at one end of the range. Spectral splitting (\cref{sec:split}) divides a block into two blocks of prescribed degrees with a single call to \(\PM\), but the error of one split grows as the degree shrinks. Multiplicative weights (\cref{sec:ensembles}) turns maximum-weight complete classes, each found by one call to \(\WPM\), into a list of complete classes with nearly uniform marginals, but needs a number of calls proportional to the degree. \Cref{sec:batches} lets them meet at degree \(\Theta(\log^2n)\) and proves the guarantees on which Section~\ref{sec:debts} relies (\cref{thm:extraction}). The random choices of this section are derandomized in Section~\ref{sec:derandomize}.

\paragraph{Blocks during extraction.} Every block considered below lives on the vertex set of \(\Gq\) after pre-clearing. Its objects are surviving objects of \(\mathcal{B}_0\), together with spokes created when a deferred edge is withheld; a deferred edge that is still present remains a single object. The \emph{fixed} objects are those of \(\mathcal{B}_0\) other than the deferred edges, including the dummy copies, the reserve spokes and the deficit spokes. For a block \(\mathcal{B}\) we track four grounded Laplacians:
\begin{itemize}[leftmargin=1.5em,itemsep=1pt,topsep=3pt]
\item \(\Lfix(\mathcal{B})\), of the fixed objects present in \(\mathcal{B}\), and \(L_{\mathrm{dbl}}(\mathcal{B})\), of their common-hub double cover; thus \(\Lfix(\mathcal{B}_0)=\Lfix\) and \(L_{\mathrm{dbl}}(\mathcal{B}_0)=L_{\mathrm{dbl}}\);
\item \(\Lsep(\mathcal{B})\), of all objects with every deferred edge \(vw\) replaced by one spoke at \(v\) and one at \(w\);
\item \(\Ljoin(\mathcal{B})\), of all objects with the deferred edges joined.
\end{itemize}
The capacities of \(X\subseteq V(\Gq)\) in the two representations are \(\operatorname{cap}_{\mathrm{join}}(\mathcal{B},X)=\mathbf 1_X^{\top}\Ljoin(\mathcal{B})\mathbf 1_X\) and \(\operatorname{cap}_{\mathrm{sep}}(\mathcal{B},X)=\mathbf 1_X^{\top}\Lsep(\mathcal{B})\mathbf 1_X\). Both representations contain the fixed objects, so \(\Ljoin(\mathcal{B})\succeq\Lfix(\mathcal{B})\) and \(\Lsep(\mathcal{B})\succeq\Lfix(\mathcal{B})\). We also track three kinds of \emph{counts}: the multiplicity \(\mult_{\mathcal{B}}(x,y)\) of every pair with a contracted vertex, the number \(a_{\hat u}(\mathcal{B})\) of deficit spokes of \(\mathcal{B}_0\) at a contracted vertex \(\hat u\) that are still present, and, for every neighborhood \(U=N_{\Hun}(v)\), the number \(a_U(\mathcal{B})\) of distinguished incidences of \(U\) still present, whether they belong to a deferred edge or to a spoke left by one.

\paragraph{Expanded blocks.} Write \(\asep=1/k_{\mathrm{sep}}\) with \(k_{\mathrm{sep}}=2^{26}\). The \emph{expansion} of a degree-\(d\) block \(\mathcal{B}\) replaces every object other than a deferred edge by \(k_{\mathrm{sep}}\) parallel copies, and every deferred edge \(vw\) by \(k_{\mathrm{sep}}-1\) copies of \(vw\) and two \emph{separated spokes}, one at \(v\) and one at \(w\). It is a block of degree \(k_{\mathrm{sep}}d\). A deferred edge with both endpoints in \(X\) contributes two separated spokes to the boundary of \(X\), and one with a single endpoint in \(X\) contributes \(k_{\mathrm{sep}}\) incidences, so the capacity of \(X\) in the expansion is exactly \(k_{\mathrm{sep}}\operatorname{cap}_{\mathrm{mix}}(\mathcal{B},X)\), where
\[
  \operatorname{cap}_{\mathrm{mix}}(\mathcal{B},X)\;=\;(1-\asep)\operatorname{cap}_{\mathrm{join}}(\mathcal{B},X)+\asep\operatorname{cap}_{\mathrm{sep}}(\mathcal{B},X).
\]
A complete class of the expansion \emph{projects} to \(\mathcal{B}\) as follows. A copy of an object selects that object; in particular a copy of a deferred edge colors it. A separated spoke at \(v\) of a deferred edge \(vw\) \emph{withholds} \(vw\): the edge leaves the block for the repair of Section~\ref{sec:repair}, the class uses a spoke at \(v\), and \(w\) receives an ordinary spoke, which the class also uses if it contains the separated spoke at \(w\). Deleting the selected objects removes exactly one object at every nonhub vertex, so the projection leaves a block of degree \(d-1\). If a random class of the expansion contains every object with probability in \([(1-\eps)/(k_{\mathrm{sep}}d),(1+\eps)/(k_{\mathrm{sep}}d)]\), then every summand of \(\Lfix(\mathcal{B})\), \(L_{\mathrm{dbl}}(\mathcal{B})\) and \(\Lsep(\mathcal{B})\), and every incidence counted above, is deleted with probability in \([(1-\eps)/d,(1+\eps)/d]\): an ordinary object has \(k_{\mathrm{sep}}\) copies, and the incidence of a deferred edge at \(v\) disappears exactly when one of its \(k_{\mathrm{sep}}-1\) copies or its separated spoke at \(v\) is chosen.

\paragraph{Initial odd-cut bounds.} Every odd \(X\subseteq V(\Gq)\) with \(|X|\ge3\) has \(\operatorname{cap}_{\mathrm{mix}}(\mathcal{B}_0,X)\ge(1+\dcut/16)\Delta\). Indeed, by \cref{lem:initial-block}(b), if \(X\) has fewer than \(C_{\mathrm{un}}\) uncontracted vertices, both capacities are at least \((1+\dcut/16)\Delta\); otherwise, since \(2\dcut<\asep\eta/2\),
\begin{equation}\label{eq:mix-cap}
  \operatorname{cap}_{\mathrm{mix}}(\mathcal{B}_0,X)\;\ge\;(1-\asep)(1-2\dcut)\Delta+\asep\bigl(1+\tfrac12\eta\bigr)\Delta\;\ge\;\bigl(1+\tfrac12\asep\eta-2\dcut\bigr)\Delta\;\ge\;\bigl(1+\tfrac1{16}\dcut\bigr)\Delta .
\end{equation}

\begin{definition}[Well-conditioned blocks]\label{def:wellcond}
A block \(\mathcal{B}\) of degree \(d\) is \emph{well-conditioned} if every \(L\in\{\Lsep,\Lfix,L_{\mathrm{dbl}}\}\) satisfies
\[
  \Bigl(1-\frac{\dcut}{64}\Bigr)\frac{d}{\Delta}\,L(\mathcal{B}_0)\;\preceq\;L(\mathcal{B})\;\preceq\;\Bigl(1+\frac{\dcut}{64}\Bigr)\frac{d}{\Delta}\,L(\mathcal{B}_0),
\]
and \(a_U(\mathcal{B})\le3d\) for every neighborhood \(U=N_{\Hun}(v)\).
\end{definition}

\begin{lemma}[Well-conditioned blocks]\label{lem:wellcond}
Let \(\mathcal{B}\) be a well-conditioned block of degree \(d\).
\begin{enumerate}[label=\textup{(\alph*)},leftmargin=2em,itemsep=1pt,topsep=3pt]
\item In \(\Lfix(\mathcal{B})\), \(L_{\mathrm{dbl}}(\mathcal{B})\), \(\Lsep(\mathcal{B})\) and \(\Ljoin(\mathcal{B})\), every nonhub vertex has effective resistance at most \(2C_{\mathrm{res}}/d\) to the hub.
\item Every odd \(X\) with \(|X|\ge3\) satisfies \(\operatorname{cap}_{\mathrm{mix}}(\mathcal{B},X)\ge(1+\dcut/64)d\). In particular, the expansion of \(\mathcal{B}\) admits a distribution on complete classes with uniform marginals \(1/(k_{\mathrm{sep}}d)\).
\end{enumerate}
\end{lemma}

\begin{proof}
(a) The effective resistance between a vertex and the grounded hub is the corresponding diagonal entry of the inverse grounded Laplacian, and \(L\succeq c\,L'\succ0\) implies \(L^{-1}\preceq c^{-1}L'^{-1}\). Since \(\mathcal{B}\) is well-conditioned, \(\Lfix(\mathcal{B})\succeq\frac{d}{2\Delta}\Lfix\) and \(L_{\mathrm{dbl}}(\mathcal{B})\succeq\frac{d}{2\Delta}L_{\mathrm{dbl}}\), so \cref{lem:initial-block}(c) gives the bound \(2C_{\mathrm{res}}/d\) for the first two. The last two contain the fixed objects, and adding objects can only lower effective resistances.

(b) Since \(\mathcal{B}\) is well-conditioned, \cref{lem:comparison} and the definitions give
\begin{align*}
  \operatorname{cap}_{\mathrm{join}}(\mathcal{B},X)&\;\ge\;\mathbf 1_X^{\top}\Lfix(\mathcal{B})\mathbf 1_X\;\ge\;\Bigl(1-\frac{\dcut}{64}\Bigr)\frac{d}{\Delta}\,\mathbf 1_X^{\top}\Lfix\mathbf 1_X\\
  &\;\ge\;\Bigl(1-\frac{\dcut}{64}\Bigr)\Bigl(1+\frac{C_{\mathrm{cmp}}}{\Delta}\Bigr)^{-1}\frac{d}{\Delta}\operatorname{cap}_{\mathrm{join}}(\mathcal{B}_0,X),\\
  \operatorname{cap}_{\mathrm{sep}}(\mathcal{B},X)&\;\ge\;\Bigl(1-\frac{\dcut}{64}\Bigr)\frac{d}{\Delta}\operatorname{cap}_{\mathrm{sep}}(\mathcal{B}_0,X).
\end{align*}
Mixing the two bounds and applying \eqref{eq:mix-cap} gives, for large \(\Delta\),
\[
  \operatorname{cap}_{\mathrm{mix}}(\mathcal{B},X)\;\ge\;\Bigl(1-\frac{\dcut}{64}\Bigr)\Bigl(1+\frac{\dcut}{16}\Bigr)\Bigl(1+\frac{C_{\mathrm{cmp}}}{\Delta}\Bigr)^{-1}d\;\ge\;\Bigl(1+\frac{\dcut}{64}\Bigr)d .
\] A singleton has capacity exactly \(d\) in both representations, hence exactly \(k_{\mathrm{sep}}d\) in the expansion, and \cref{lem:edmonds} gives the distribution.
\end{proof}

\subsection{Exact-degree spectral splitting}\label{sec:split}

A \emph{split} of a block of degree \(d\) into prescribed degrees \(d'\) and \(d-d'\) partitions its objects into two blocks of these degrees, keeping every deferred edge whole. We want every monitored Laplacian and every neighborhood count of the first child to be close to the fraction \(\alpha=d'/d\) of the parent. A random set of objects at rate \(\alpha\) has nearly the right Laplacians by matrix concentration, but its degrees miss \(\alpha d\) by about \(\sqrt{d\log n}\), and a block needs them exactly. We therefore sample in three classes. A \emph{required} set \(F_{\mathrm{req}}\) is sampled at rate about \(\alpha\); a disjoint \emph{free} set \(F_{\mathrm{free}}\) is sampled at a small rate \(\eps_{\mathrm{spl}}\); every other object is \emph{forbidden} and goes to the second child. The first child consists of \(F_{\mathrm{req}}\) and a subset of \(F_{\mathrm{free}}\) that corrects every degree to exactly \(d'\). Whatever correction is chosen, the free objects carry only an \(O(\eps_{\mathrm{spl}})\) fraction of every Laplacian, so the estimates survive; it remains to show that a correction exists, which is an exact-factor problem on \(F_{\mathrm{free}}\). Tutte's criterion asks every cut of a bipartite double cover to be balanced, and there are exponentially many cuts. We control them all through one voltage per vertex: an electrical flow whose divergence is the degree error of the required set has small currents on every edge once its vertex voltages are small, and a cut can then carry only a small part of the error.

The hub has no prescribed degree, while a factor prescribes every degree. We attach to the hub a triangle whose two new vertices demand a fixed fraction of their degrees; the triangle can then absorb any even amount of the hub's degree, so that only the parity of the hub's demand matters, and its lifts give the two copies of the hub a short connection in the double cover.

\begin{lemma}[Exact-degree split]\label{lem:split}
Let \(\mathcal{B}\) be a well-conditioned block of degree \(d\), let \(d'\) be an integer with \(\alpha=d'/d\in[\frac13,\frac23]\), and let \(\eps_{\mathrm{spl}}\le1/64\) be a power of two with \(\eps_{\mathrm{spl}}^2d\ge C_{\mathrm{spl}}\log n\), where \(C_{\mathrm{spl}}\) is a sufficiently large constant. A randomized CREW PRAM computes in \(O(\log^2n)\) depth a split of \(\mathcal{B}\) into blocks \(\mathcal{B}'\) and \(\mathcal{B}''\) of degrees \(d'\) and \(d-d'\) such that, with high probability, every \(L\in\{\Lsep,\Lfix,L_{\mathrm{dbl}}\}\) and every neighborhood \(U\) satisfy
\begin{align*}
  (\alpha-12\eps_{\mathrm{spl}})L(\mathcal{B})&\;\preceq\;L(\mathcal{B}')\;\preceq\;(\alpha+12\eps_{\mathrm{spl}})L(\mathcal{B}),\\
  \bigl|a_U(\mathcal{B}')-\alpha\,a_U(\mathcal{B})\bigr|&\;\le\;12\eps_{\mathrm{spl}}d,
\end{align*}
and the same with \(\mathcal{B}''\) and \(1-\alpha\) in place of \(\mathcal{B}'\) and \(\alpha\). The computation makes one call to \(\PM\), which \cref{lem:mvv} performs.
\end{lemma}

\begin{proof}
\emph{The triangle and the demands.} Let \(H_{\mathrm{tri}}\) be the multigraph of the joined block of \(\mathcal{B}\), with its hub \(z\), together with two new vertices \(z_1,z_2\) and \(d\) parallel copies of each of \(zz_1\), \(z_1z_2\) and \(z_2z\). Define demands \(f(v)=d'\) at every nonhub vertex \(v\) of \(\mathcal{B}\), \(f(z_1)=f(z_2)=2d'\), and let \(f(z)\) be an integer within one of \(\alpha\,d_{H_{\mathrm{tri}}}(z)\) for which \(f(V(H_{\mathrm{tri}}))\) is even. Thus \(|f-\alpha\,d_{H_{\mathrm{tri}}}|\le1\) at \(z\) and \(f=\alpha\,d_{H_{\mathrm{tri}}}\) elsewhere. Let \(H_{\mathrm{tri}}^{\pm}\) be the standard double cover: every vertex \(y\) has copies \(y^+,y^-\), and every edge \(uv\) has the two lifts \(u^+v^-\) and \(u^-v^+\).

\emph{Resistances.} Put \(C_{\mathrm{lev}}=8(C_{\mathrm{res}}+1)\). By \cref{lem:wellcond}(a), every vertex of \(H_{\mathrm{tri}}\) has effective resistance at most \(2C_{\mathrm{res}}/d+1/d\) to \(z\), the new vertices through their \(d\) parallel edges. In \(H_{\mathrm{tri}}^{\pm}\), the lifted triangle is a cycle \(z^+z_1^-z_2^+z^-z_1^+z_2^-\) with \(d\) parallel edges per step, so \(z^+\) and \(z^-\) are at resistance at most \(3/(2d)\). Take the unit electrical flow from \(v^+\) to the hub in the common-hub double cover of the fixed objects. Its currents into the hub are nonnegative by the maximum principle, so in \(H_{\mathrm{tri}}^{\pm}\) it delivers some amount to \(z^+\) and the rest to \(z^-\), and routing the rest along the lifted triangle costs energy at most \(3/(2d)\). Hence every vertex of \(H_{\mathrm{tri}}^{\pm}\) has resistance at most \(C_{\mathrm{lev}}/(4d)\) to \(z^+\).

\emph{Leverage and minimum cut.} Effective resistance is a metric, so every edge of \(H_{\mathrm{tri}}\) and every lifted edge has leverage at most \(C_{\mathrm{lev}}/(2d)\) in its graph, and by the same argument every summand of \(\Lsep(\mathcal{B})\), \(\Lfix(\mathcal{B})\) and \(L_{\mathrm{dbl}}(\mathcal{B})\) contributed by one object has leverage at most \(C_{\mathrm{lev}}/d\). Consequently every proper nonempty vertex set of \(H_{\mathrm{tri}}\) or \(H_{\mathrm{tri}}^{\pm}\) has at least \(d/C_{\mathrm{lev}}\) boundary edges: a unit flow between the ends of a crossing edge sends a net unit across the boundary, so by the Cauchy--Schwarz inequality its energy is at least the reciprocal of the boundary size, while the electrical flow has energy at most \(C_{\mathrm{lev}}/d\).

\emph{Free and required objects.} Let \(\alpha'\) be a dyadic rational with \(|\alpha'-\alpha|\le\eps_{\mathrm{spl}}/128\). Put every edge of \(H_{\mathrm{tri}}\) into \(F_{\mathrm{free}}\) independently with probability \(\eps_{\mathrm{spl}}\), and every other edge into \(F_{\mathrm{req}}\) independently with probability \(\alpha'\). For a monitored Laplacian \(L\) of \(\mathcal{B}\), decompose \(L\) as \(\sum_oL_o\) over the objects \(o\), normalize the summands by \(L^{-1/2}\), and scale them by \(d/C_{\mathrm{lev}}\), so that each has largest eigenvalue at most one. By the matrix Chernoff bound of \cref{lem:matrix-chernoff}, with high probability
\begin{equation}\label{eq:free-req}
\begin{aligned}
  \tfrac12\eps_{\mathrm{spl}}L&\;\preceq\;L(F_{\mathrm{free}})\;\preceq\;\tfrac32\eps_{\mathrm{spl}}L,\\
  (\alpha'-3\eps_{\mathrm{spl}})L&\;\preceq\;L(F_{\mathrm{req}})\;\preceq\;(\alpha'+\eps_{\mathrm{spl}})L;
\end{aligned}
\end{equation}
the first because the mean is \(\eps_{\mathrm{spl}}L\), the second, conditionally on \(F_{\mathrm{free}}\), because the mean \(\alpha'(L-L(F_{\mathrm{free}}))\) lies between \(\alpha'(1-\frac32\eps_{\mathrm{spl}})L\) and \(\alpha'L\) and the relative error is \(\eps_{\mathrm{spl}}\). The exponents are \(\Omega(\eps_{\mathrm{spl}}^2d)\), and the matrices have order \(O(n)\). We apply the same bounds to the grounded Laplacians of \(H_{\mathrm{tri}}\) and of \(H_{\mathrm{tri}}^{\pm}\), with \(z^+\) grounded. For a neighborhood count, every object contributes at most two and the parent count is at most \(3d\), so the bounds \eqref{eq:chernoff} and \eqref{eq:hoeffding} give \(a_U(F_{\mathrm{free}})\le6\eps_{\mathrm{spl}}d\) and \(|a_U(F_{\mathrm{req}})-\alpha'(a_U-a_U(F_{\mathrm{free}}))|\le\eps_{\mathrm{spl}}d\). Hence every set \(F\) with \(F_{\mathrm{req}}\subseteq F\subseteq F_{\mathrm{req}}\cup F_{\mathrm{free}}\) satisfies
\begin{equation}\label{eq:between}
  (\alpha-4\eps_{\mathrm{spl}})L\;\preceq\;L(F)\;\preceq\;(\alpha+4\eps_{\mathrm{spl}})L\quad\text{and}\quad\bigl|a_U(F)-\alpha\,a_U\bigr|\;\le\;12\eps_{\mathrm{spl}}d,
\end{equation}
and its complement satisfies the same with \(1-\alpha\).

\emph{Voltages.} Let \(L^{\pm}\) be the grounded Laplacian of \(H_{\mathrm{tri}}^{\pm}\) with \(z^+\) grounded. For an edge \(e=uv\) of \(H_{\mathrm{tri}}\), let \(\mathbf b_e=\mathbf 1_{u^+}+\mathbf 1_{v^+}-\mathbf 1_{u^-}-\mathbf 1_{v^-}\), the sum of the incidence vectors of its two lifts oriented from plus to minus, with the coordinate of \(z^+\) deleted. Consider the voltages
\[
  \phi\;=\;(L^{\pm})^{-1}\sum_{e\notin F_{\mathrm{free}}}\bigl(\alpha'-\mathbf 1[e\in F_{\mathrm{req}}]\bigr)\,\mathbf b_e ,
\]
with \(\phi(z^+)=0\). Conditionally on \(F_{\mathrm{free}}\), each coordinate \(\phi(y)\) is a sum of independent centered terms whose ranges have squared lengths summing to at most
\[
  \sum_e\bigl(\mathbf 1_y^{\top}(L^{\pm})^{-1}\mathbf b_e\bigr)^2\;\le\;2\,\mathbf 1_y^{\top}(L^{\pm})^{-1}\mathbf 1_y\;\le\;\frac{C_{\mathrm{lev}}}{2d},
\]
because the outer products of all lift vectors sum to \(L^{\pm}\), \((s_1+s_2)^2\le2s_1^2+2s_2^2\), and the diagonal entry is the resistance from \(y\) to \(z^+\). By \eqref{eq:hoeffding}, with high probability \(|\phi(y)|\le\eps_{\mathrm{spl}}/256\) for every \(y\). The current \(\phi(a)-\phi(b)\) on every lifted edge \(ab\) then has magnitude at most \(\eps_{\mathrm{spl}}/128\), and the net current leaving \(y^+\) is \(\alpha'd_{H_{\mathrm{tri}}-F_{\mathrm{free}}}(y)-d_{F_{\mathrm{req}}}(y)\), its negative leaving \(y^-\).

\emph{Tutte's inequalities.} Let \(f'=f-d_{F_{\mathrm{req}}}\) be the residual demand and \(f_{\mathrm{dev}}=f'-\frac12d_{F_{\mathrm{free}}}\). For disjoint \(S,T\subseteq V(H_{\mathrm{tri}})\), let \(\operatorname{cut}_{\mathrm{free}}(S,T)\) and \(\operatorname{cut}_{\mathrm{all}}(S,T)\) be the numbers of lifts of free edges and of all edges leaving \(S^+\cup T^-\) in \(H_{\mathrm{tri}}^{\pm}\). A free edge contributes to \(\operatorname{cut}_{\mathrm{free}}\) once for every endpoint in \(S\cup T\) and loses two if it joins \(S\) to \(T\), so \(\operatorname{cut}_{\mathrm{free}}=d_{F_{\mathrm{free}}}(S)+d_{F_{\mathrm{free}}}(T)-2|E_{F_{\mathrm{free}}}(S,T)|\), and counting edges gives
\begin{align*}
  f'(S)-f'(T)+\sum_{v\in T}d_{F_{\mathrm{free}}-S}(v)&\;=\;\tfrac12\operatorname{cut}_{\mathrm{free}}(S,T)+f_{\mathrm{dev}}(S)-f_{\mathrm{dev}}(T),\\
  f_{\mathrm{dev}}&\;=\;\bigl(\alpha-\tfrac12\bigr)d_{F_{\mathrm{free}}}+(\alpha-\alpha')\,d_{H_{\mathrm{tri}}-F_{\mathrm{free}}}\\
  &\qquad+\bigl(\alpha'd_{H_{\mathrm{tri}}-F_{\mathrm{free}}}-d_{F_{\mathrm{req}}}\bigr)+\bigl(f-\alpha\,d_{H_{\mathrm{tri}}}\bigr).
\end{align*}
We bound the four parts of \(f_{\mathrm{dev}}(S)-f_{\mathrm{dev}}(T)\). In the first two, the incidences of edges between \(S\) and \(T\) cancel, so the first is at most \(\frac16\operatorname{cut}_{\mathrm{free}}(S,T)\) in magnitude, since \(|\alpha-\frac12|\le\frac16\), and the second at most \(\frac{\eps_{\mathrm{spl}}}{128}\operatorname{cut}_{\mathrm{all}}(S,T)\). The third is the net current leaving \(S^+\cup T^-\), at most \(\frac{\eps_{\mathrm{spl}}}{128}\operatorname{cut}_{\mathrm{all}}(S,T)\), and the fourth is at most one. Applying \eqref{eq:free-req} to \(H_{\mathrm{tri}}^{\pm}\) at the indicator of \(S^+\cup T^-\) or of its complement gives \(\operatorname{cut}_{\mathrm{free}}\ge\frac12\eps_{\mathrm{spl}}\operatorname{cut}_{\mathrm{all}}\). Therefore
\begin{equation}\label{eq:tutte-excess}
  f'(S)-f'(T)+\sum_{v\in T}d_{F_{\mathrm{free}}-S}(v)\;\ge\;\Bigl(\frac12-\frac16-\frac1{32}\Bigr)\operatorname{cut}_{\mathrm{free}}(S,T)-1\;\ge\;\frac14\operatorname{cut}_{\mathrm{free}}(S,T)-1 .
\end{equation}

\emph{Few odd components.} By \eqref{eq:free-req} for \(H_{\mathrm{tri}}\) and the cut bound above, every proper nonempty vertex set of \(H_{\mathrm{tri}}\) has at least \(\eps_{\mathrm{spl}}d/(2C_{\mathrm{lev}})\) free boundary edges; in particular \(F_{\mathrm{free}}\) is connected. If \(S\cup T\neq\emptyset\), every component of \(F_{\mathrm{free}}-(S\cup T)\) sends at least \(\eps_{\mathrm{spl}}d/(2C_{\mathrm{lev}})\) free edges into \(S\cup T\), and each of them has a lift leaving \(S^+\cup T^-\); the same bound holds for \(\operatorname{cut}_{\mathrm{free}}(S,T)\) itself, since \(S^+\cup T^-\) is a proper nonempty set of \(H_{\mathrm{tri}}^{\pm}\). So the number of components is at most \(2C_{\mathrm{lev}}\operatorname{cut}_{\mathrm{free}}/(\eps_{\mathrm{spl}}d)\le\frac14\operatorname{cut}_{\mathrm{free}}-1\), since \(\eps_{\mathrm{spl}}d\) is large, and \eqref{eq:tutte-excess} dominates the number of odd components in \cref{lem:tutte}. If \(S=T=\emptyset\), the free graph is connected and \(f'(V(H_{\mathrm{tri}}))=f(V(H_{\mathrm{tri}}))-2|F_{\mathrm{req}}|\) is even, so there is no odd component. Finally, \eqref{eq:tutte-excess} with \((S,T)=(\{v\},\emptyset)\) and with \((S,T)=(\emptyset,\{v\})\) gives \(0<f'(v)<d_{F_{\mathrm{free}}}(v)\) for every vertex \(v\), since \(d_{F_{\mathrm{free}}}(v)\ge\eps_{\mathrm{spl}}d/(2C_{\mathrm{lev}})\). By \cref{lem:tutte}(a), \(F_{\mathrm{free}}\) has an \(f'\)-factor.

\emph{The factor and the children.} One perfect matching of the gadget of \cref{lem:tutte}(b) yields an \(f'\)-factor \(F_{\mathrm{fac}}\subseteq F_{\mathrm{free}}\); \cref{lem:mvv}, repeated \(O(\log n)\) times in parallel, finds it with high probability. Let \(\mathcal{B}'\) consist of the objects in \(F_{\mathrm{req}}\cup F_{\mathrm{fac}}\), dropping the triangle, and \(\mathcal{B}''\) of the other objects. Every nonhub vertex \(v\) of \(\mathcal{B}\) has \(d_{F_{\mathrm{req}}}(v)+f'(v)=d'\) objects in \(\mathcal{B}'\), so the children have degrees \(d'\) and \(d-d'\), and \eqref{eq:between} gives the estimates. Sampling, building the gadget and projecting take \(O(\log n)\) depth, and the perfect matching \(O(\log^2n)\).
\end{proof}

\subsection{Near-uniform matching ensembles via multiplicative weights}\label{sec:ensembles}

Inside a low-degree block, the uniform point of the polytope of complete classes is known, since every object should have marginal \(1/d\), but no distribution realizing it is. We find an approximate realization by playing a zero-sum game. The first player chooses an object \(o\) and a sign, the second player chooses a complete class \(K\), and the second player pays \(\pm(x_o(K)-1/d)\), where \(x_o(K)\) indicates \(o\in K\). A distribution with uniform marginals pays exactly zero against every choice of the first player, and a mixed strategy that pays at most \(\eps/d\) against each of them is precisely a distribution whose marginals lie in \([(1-\eps)/d,(1+\eps)/d]\). Multiplicative weights finds one as the empirical distribution of the second player's responses to the first player's multiplicative-weights strategy~\cite{ahk12}, as in the packing and covering solvers of Plotkin, Shmoys, and Tardos~\cite{pst95}. A response must keep the expected payment small, which is a linear objective over complete classes with weights of both signs. A reward for omitting \(o\) is a reward for the other objects at a fixed nonhub endpoint of \(o\), because a class covers that endpoint exactly once, so all weights become nonnegative, and a complete class of maximum weight is a best response. By \cref{lem:cc-rnc}, such a class costs one call to \(\WPM\) on a proxy-clique graph, or \(O(\log^2n)\) randomized depth through \cref{lem:mvv}.

\begin{lemma}[Ensembles by multiplicative weights]\label{lem:mwu}
Let \(\mathcal{B}\) be a degree-\(d\) block with \(m\ge1\) objects that admits a distribution on complete classes with uniform marginals \(1/d\), and let \(0<\eps_{\mathrm{ens}}\le\frac12\). Let \(\eps_{\mathrm{mw}}\) be the power of two in \((\eps_{\mathrm{ens}}/16,\eps_{\mathrm{ens}}/8]\) and \(k_{\mathrm{mw}}=\lceil d/\eps_{\mathrm{mw}}^2\rceil\lceil\log(2m)\rceil\). A deterministic procedure asks for \(k_{\mathrm{mw}}\) successive maximum-weight complete classes of \(\mathcal{B}\) (\cref{lem:cc-rnc}), each for nonnegative integer weights at most \(k_{\mathrm{sc}}=\lceil2m/\eps_{\mathrm{mw}}\rceil\), spends \(O(\log n)\) depth between consecutive requests, and returns complete classes \(K_1,\dots,K_{k_{\mathrm{mw}}}\) in which every object \(o\) has frequency
\[
  \frac{1-\eps_{\mathrm{ens}}}{d}\;\le\;\frac{|\{j:\ o\in K_j\}|}{k_{\mathrm{mw}}}\;\le\;\frac{1+\eps_{\mathrm{ens}}}{d}.
\]
\end{lemma}

\begin{proof}
\emph{Weights and scores.} Every object \(o\) carries two weights, \(w_o^+\) for overuse and \(w_o^-\) for underuse, both initially one. Let \(w_{\mathrm{tot}}\) be the sum of all \(2m\) weights and \(\bar w_o^{\pm}=w_o^{\pm}/w_{\mathrm{tot}}\). The \emph{score} of a class \(K\) is
\[
  \operatorname{sc}(K)\;=\;\sum_o\Bigl(\bar w_o^-\,x_o(K)+\bar w_o^+\bigl(1-x_o(K)\bigr)\Bigr),
\]
and its mean under the uniform-marginal distribution is \(\operatorname{sc}^*=\sum_o(\bar w_o^-/d+\bar w_o^+(1-1/d))\le1\). Fix for every object \(o\) a nonhub endpoint \(v_o\). Since \(K\) covers \(v_o\) exactly once, \(1-x_o(K)\) is the sum of \(x_{o'}(K)\) over the other objects \(o'\) at \(v_o\), so \(\operatorname{sc}(K)=\sum_ob_ox_o(K)\) with coefficients \(b_o=\bar w_o^-+\sum\bar w_{o'}^+\), the sum over the objects \(o'\neq o\) with \(v_{o'}\in o\). Thus \(0\le b_o\le1\) and \(\sum_ob_o=d\operatorname{sc}^*\).

\emph{One response.} Let \(K\) be a maximum-weight complete class for the weights \(\lfloor k_{\mathrm{sc}}b_o\rfloor\). A class drawn from the uniform-marginal distribution has expected weight \(\frac1d\sum_o\lfloor k_{\mathrm{sc}}b_o\rfloor\), so
\[
  k_{\mathrm{sc}}\operatorname{sc}(K)\;\ge\;\sum_o\lfloor k_{\mathrm{sc}}b_o\rfloor x_o(K)\;\ge\;\frac1d\sum_o\lfloor k_{\mathrm{sc}}b_o\rfloor\;\ge\;k_{\mathrm{sc}}\operatorname{sc}^*-\frac md,
\]
and \(\operatorname{sc}(K)\ge\operatorname{sc}^*-\eps_{\mathrm{mw}}/d\), using \(m/k_{\mathrm{sc}}\le\eps_{\mathrm{mw}}/2\). Multiply every \(w_o^{\pm}\) by \(1\pm\eps_{\mathrm{mw}}(x_o(K)-1/d)\) and repeat.

\emph{The potential.} A direct expansion shows that one update multiplies \(w_{\mathrm{tot}}\) by exactly \(1+\eps_{\mathrm{mw}}(\operatorname{sc}^*-\operatorname{sc}(K))\le1+\eps_{\mathrm{mw}}^2/d\). Let \(w_{\mathrm{tot}}^{\mathrm{fin}}\) be the final total and \(\bar x_o\) the frequency of \(o\). If \(\bar x_o\ge1/d\), consider \(w_o^+\), and otherwise \(w_o^-\); with \(\ln(1+y)\ge y-y^2\) for \(|y|\le\frac12\), and since the mean of \((x_o(K_j)-1/d)^2\) over \(j\) is at most \(\bar x_o+1/d^2\le|\bar x_o-1/d|+2/d\),
\begin{align*}
  \ln(2m)+\frac{k_{\mathrm{mw}}\eps_{\mathrm{mw}}^2}{d}
  &\;\ge\;\ln w_{\mathrm{tot}}^{\mathrm{fin}}\;\ge\;\ln w_o^{\pm}
  \;\ge\;\eps_{\mathrm{mw}}k_{\mathrm{mw}}\Bigl|\bar x_o-\frac1d\Bigr|-\eps_{\mathrm{mw}}^2k_{\mathrm{mw}}\Bigl(\Bigl|\bar x_o-\frac1d\Bigr|+\frac2d\Bigr).
\end{align*}
As \(k_{\mathrm{mw}}\eps_{\mathrm{mw}}^2\ge d\log(2m)\ge d\ln(2m)\), dividing by \(\eps_{\mathrm{mw}}k_{\mathrm{mw}}\) gives
\[
  (1-\eps_{\mathrm{mw}})\Bigl|\bar x_o-\frac1d\Bigr|\;\le\;\frac{\ln(2m)}{\eps_{\mathrm{mw}}k_{\mathrm{mw}}}+\frac{3\eps_{\mathrm{mw}}}{d}\;\le\;\frac{4\eps_{\mathrm{mw}}}{d},
\]
and \(4\eps_{\mathrm{mw}}/(1-\eps_{\mathrm{mw}})\le\eps_{\mathrm{ens}}\).

\emph{Arithmetic.} Each update factor equals \((d\pm\eps_{\mathrm{mw}}(dx_o-1))/d\) with \(\eps_{\mathrm{mw}}\) dyadic, so after \(j\) rounds all weights are rationals with the common denominator \(d^j\) times a power of two and numerators of \(O(j\log(d/\eps_{\mathrm{mw}}))\) bits. The coefficients \(b_o\) are sums of these, and \(\lfloor k_{\mathrm{sc}}b_o\rfloor\) is the largest \(i\le k_{\mathrm{sc}}\) for which \(i\,w_{\mathrm{tot}}\le k_{\mathrm{sc}}w_{\mathrm{tot}}b_o\), found by comparing all \(i\) in parallel. With polylogarithmic degrees and accuracies, all numbers have polylogarithmic length, and one round takes \(O(\log n)\) depth.
\end{proof}

We find maximum-weight complete classes by maximum-weight perfect matchings. A complete class is a matching of the block together with one spoke at each unmatched vertex. We give every spoke its own \emph{proxy} vertex and let the proxies form a clique of weight zero; a perfect matching then matches every vertex either along an edge or to a proxy of one of its spokes, and the unused proxies match among themselves. This gives a deterministic reduction to \(\WPM\), and with \cref{lem:mvv} an algorithm in randomized \(\NC\).

\begin{lemma}[Complete classes by weighted perfect matching]\label{lem:cc-rnc}
Let \(H^+\) be a block of polynomial size with nonnegative integer weights on its objects bounded by a polynomial in \(n\).
\begin{enumerate}[label=\textup{(\alph*)},leftmargin=2em,itemsep=1pt,topsep=3pt]
\item A deterministic CREW PRAM builds in \(O(\log n)\) depth a simple graph \(G_{\mathrm{prx}}\) of polynomial size, with nonnegative integer edge weights bounded by the same polynomial, such that \(G_{\mathrm{prx}}\) has a perfect matching if and only if \(H^+\) has a complete class, and every maximum-weight perfect matching of \(G_{\mathrm{prx}}\) projects in constant depth to a complete class of maximum weight. Hence a maximum-weight complete class costs one call to \(\WPM\).
\item A randomized CREW PRAM returns in \(O(\log^2n)\) depth and with high probability a complete class of maximum weight, or reports that none exists.
\end{enumerate}
\end{lemma}

\begin{proof}
\emph{The proxy-clique graph.} Let \(H^+\) be the block, with hub \(z\). The simple graph \(G_{\mathrm{prx}}\) has the nonhub vertices of \(H^+\), one proxy vertex \(p_o\) for every spoke \(o\), and one extra vertex if their total number is odd. For every pair \(u,v\) of nonhub vertices joined in \(H^+\) it has one edge \(uv\), with the largest weight among the parallel copies, whose identity we record. For every spoke \(o\) at \(v\) it has the edge \(vp_o\) of weight \(w(o)\). Every two proxies are adjacent, the extra vertex is adjacent to every proxy, and all these edges have weight zero.

\emph{Correspondence.} A perfect matching of \(G_{\mathrm{prx}}\) matches every nonhub vertex along an edge of the block or to the proxy of one of its spokes, so the selected edges and spokes form a complete class of the same weight. Conversely, let \(K\) be a complete class with \(m_K\) edges and \(k_K\) spokes, and replace each of its edges by the heaviest parallel copy. The unused proxies, together with the extra vertex if present, number \(k_{\mathrm{prx}}-k_K+k_{\mathrm{ext}}\), where \(k_{\mathrm{prx}}\) counts the proxies and \(k_{\mathrm{ext}}\in\{0,1\}\) the extra vertex. Since \(2m_K+k_K=|V(H^+)|-1\) and the number \(|V(H^+)|-1+k_{\mathrm{prx}}+k_{\mathrm{ext}}\) of vertices of \(G_{\mathrm{prx}}\) is even, this number is even. The unused vertices induce a complete graph, because the extra vertex is adjacent to every proxy, so they have a perfect matching, and \(K\) extends to a perfect matching of weight at least \(w(K)\). Hence \(G_{\mathrm{prx}}\) has a perfect matching exactly when \(H^+\) has a complete class, and maximum-weight perfect matchings project to maximum-weight complete classes; the projection reads the partner of every nonhub vertex.

\emph{Algorithms.} \(G_{\mathrm{prx}}\) has polynomial size and is built in \(O(\log n)\) deterministic depth: the heaviest copy of every parallel class is a parallel maximum, and the proxies are indexed by prefix sums over the spokes. This proves~(a). For~(b), run \cref{lem:mvv} on \(G_{\mathrm{prx}}\) \(O(\log n)\) times in parallel, keep the heaviest returned perfect matching, and project it; if no run returns a matching, report that no class exists. Every run returns a perfect matching or fails, and if a perfect matching exists each run returns one of maximum weight with probability at least \(1/2\).
\end{proof}

\subsection{Batched extraction down to polylogarithmic degree}\label{sec:batches}

\begin{figure}[t]
\centering
\begin{tikzpicture}[
  font=\small,
  box/.style={draw, inner sep=3pt, minimum height=8mm, align=center},
  flow/.style={-{Stealth[length=2mm]}, semithick},
  lab/.style={font=\footnotesize, inner sep=2pt, align=center},
]
\node[box, fill=ecB!12, text width=25mm] (root) at (0,0) {root of a round\\ degree \(d_{\mathrm{rd}}\)};
\node[box, fill=ecB!12, text width=33mm] (leaves) at (8.0,0) {leaves of degrees\\ in \([\dstop{j},2\dstop{j}]\)};
\draw[flow] (root) -- node[lab, above] {spectral splits, \S\ref{sec:split}} node[lab, below] {\(O(\log n)\) levels} (leaves);
\node[box, fill=ecC!12, text width=25mm] (cur) at (2.9,-2.5) {leaf of degree \(d\)};
\node[box, fill=ecC!12, text width=33mm] (lowdeg) at (9.3,-2.5) {\(k\) low-degree blocks,\\ degrees in \([\dmin,6\dmin]\)};
\node[box, fill=ecA!12, text width=33mm] (classes) at (9.3,-4.8) {one class per block,\\ each a new color};
\node[box, fill=ecC!12, text width=25mm] (pool) at (2.9,-4.8) {pooled leaf\\ of degree \(d-k\)};
\draw[flow] (cur) -- node[lab, above] {splits, \S\ref{sec:split}} node[lab, below] {\(O(\log\log n)\) levels} (lowdeg);
\draw[flow] (lowdeg) -- node[lab, left] {ensembles by\\ multiplicative weights\\ and \(\WPM\), \S\ref{sec:ensembles}} (classes);
\draw[flow] (classes) -- node[lab, above] {pool the survivors} (pool);
\draw[flow] (pool) -- node[lab, right] {next batch} (cur);
\node[draw, dashed, inner sep=7pt, fit=(cur)(lowdeg)(classes)(pool)] (loop) {};
\node[lab, anchor=north east, yshift=-4pt] at (loop.south east) {inside every leaf: \(2\dmin\) batches};
\draw[flow] (leaves.south) -- (leaves.south |- loop.north);
\draw[flow] (loop.west) -| node[lab, pos=.72, left] {merge the residual\\ leaves; degree\\ about \(d_{\mathrm{rd}}/2\)} (root.south);
\end{tikzpicture}
\caption{One round of extraction in stage \(j\in\{1,2\}\) (\(\dstop1=\Theta(\log^5n)\), \(\dstop2=\Theta(\log^4n)\)).}
\label{fig:loop}
\end{figure}
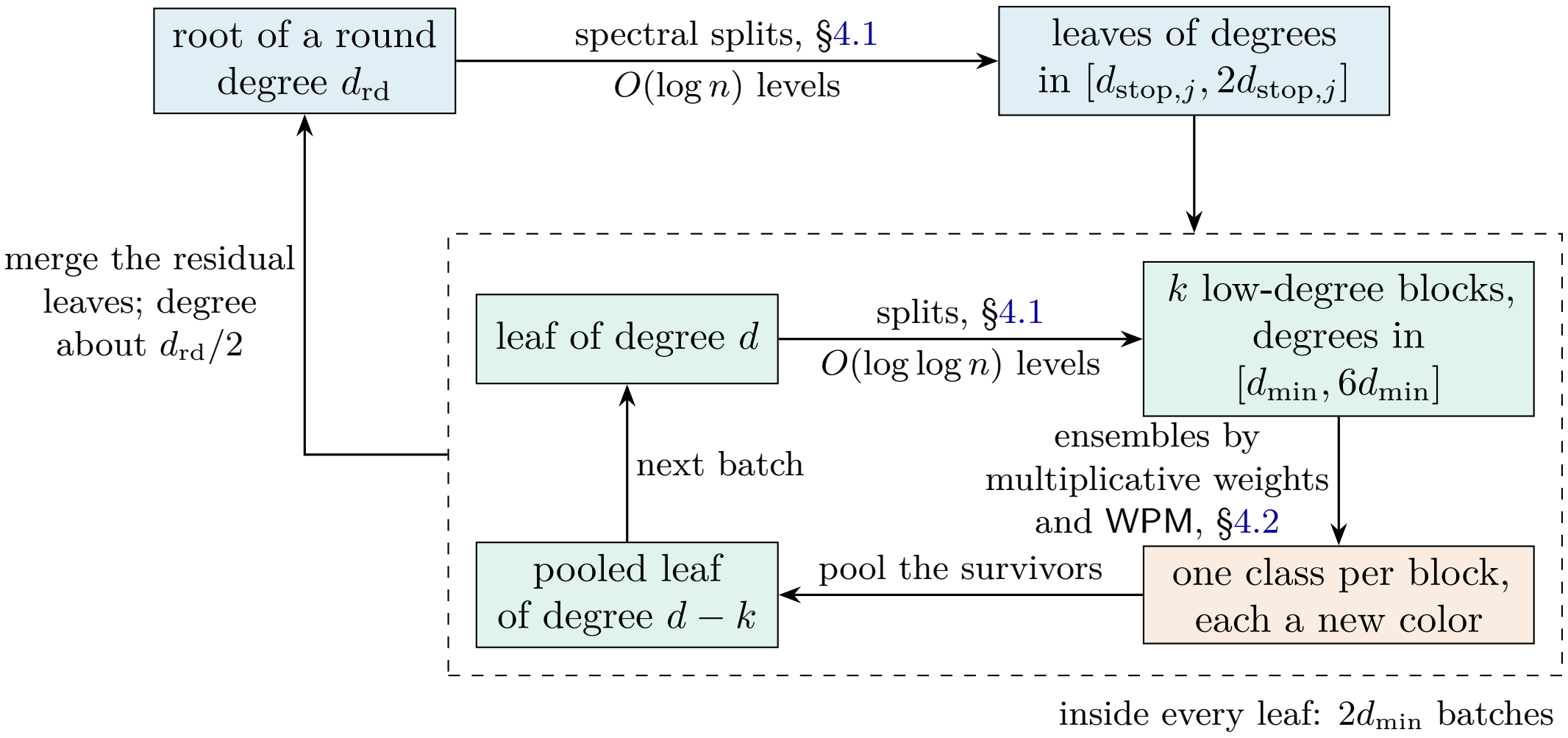

Extraction works at two scales (\cref{fig:loop}). An outer round splits its root block into leaves of degree \(\Theta(\log^5n)\) or \(\Theta(\log^4n)\), and every leaf supplies half of its colors in batches. A batch splits the leaf into low-degree blocks of degree \(\Theta(\log^2n)\), computes an ensemble in each of them, and takes one class from every low-degree block. The low-degree blocks partition the objects of the leaf, so these classes are disjoint and may be used simultaneously, even at shared vertices; afterwards the survivors are pooled back into the leaf, which is partitioned afresh for the next batch. When all leaves are done, their residual blocks are merged into the root of the next round.

The errors behave differently at the two scales. A split partitions its parent exactly, so its error never accumulates beyond the end of the round: at a merge, the Laplacian of the new root is the sum of the residual Laplacians of the leaves, and only the errors of extraction inside the leaves and the rounding of their degrees enter. The split errors matter only within a round, where they must keep uniform marginals in every queried block and the resistance bounds of every split. Extraction inside a leaf is a sum of many small deletions with nearly the right means, whose deviation matrix Freedman controls with an error that improves as the leaf degree grows. The required leaf degree depends on the tolerance, and the tolerance on the number of rounds that remain: once the degree falls to \(O(\log^5n)\), only \(O(\log\log n)\) rounds remain, so larger tolerances and leaves of smaller degree suffice.

\paragraph{Parameters.} Both stages use low-degree blocks of degrees between \(\dmin\) and \(6\dmin\), where \(\dmin=\lceil C_{\mathrm{min}}\log^2n\rceil\), and split a block of degree \(d\) with the tolerance \(\eps_{\mathrm{spl}}(d)\), the largest power of two at most \(c_{\mathrm{spl}}\max\{1/\log n,(\dmin/d)^{1/2}\}\). Stage \(j\) has leaf degrees in \([\dstop{j},2\dstop{j}]\) and the tolerances below.
\begin{center}
\renewcommand{\arraystretch}{1.25}
\begin{tabular}{@{}lll@{}}
\toprule
 & stage 1 & stage 2\\
\midrule
stopping degree \(\dstop{j}\) & \(\lceil C_{\mathrm{stop}}\log^5n\rceil\) & \(\lceil C_{\mathrm{stop}}\log^4n\rceil\)\\
Laplacian and neighborhood tolerance \(\eps_{\mathrm{lap},j}\) & \(c_{\mathrm{lap}}/\log n\) & \(c_{\mathrm{lap}}/\log\log n\)\\
pair and deficit tolerance \(\eps_{\mathrm{pair},j}\) & \(c_{\mathrm{lap}}/\log^2n\) & \(c_{\mathrm{lap}}/(\log n\log\log n)\)\\
ensemble accuracy \(\eps_{\mathrm{ens},j}\) & \(\eps_{\mathrm{pair},1}/32\) & \(\eps_{\mathrm{pair},2}/32\)\\
number of rounds & at most \(2\log n\) & at most \(2\log\log n\)\\
\bottomrule
\end{tabular}
\end{center}
The constants are \(c_{\mathrm{lap}}=\min\{\dcut/2^{10},\ \eps_{\mathrm{mult}}/(5C_{\mathrm{mult}})\}\), \(c_{\mathrm{spl}}=\dcut/2^{18}\), \(C_{\mathrm{min}}\ge2^6/c_{\mathrm{lap}}\), so that \(1/\dmin\le\eps_{\mathrm{ens},1}\le\eps_{\mathrm{ens},2}\), and large enough for the deterministic splits of Section~\ref{sec:derandomize}, and \(C_{\mathrm{stop}}\) sufficiently large in terms of \(c_{\mathrm{lap}}\), \(C_{\mathrm{min}}\), \(\asep\), the constants of \cref{sec:preclear} and the failure exponent \(c\). Then \(\eps_{\mathrm{spl}}(d)^2d\ge\frac14c_{\mathrm{spl}}^2\dmin\ge C_{\mathrm{spl}}\log n\) whenever \(d\ge\dmin\), and in both stages
\begin{equation}\label{eq:leaf-degree}
  \dstop{j}\;\ge\;C_{\mathrm{ext}}\max\Bigl\{\frac{\dmin\log n}{\eps_{\mathrm{lap},j}^2},\ \frac{\log n}{\eps_{\mathrm{pair},j}^2},\ \frac{\dmin\log n}{\asep}\Bigr\}
\end{equation}
for \(n\) large, with a constant \(C_{\mathrm{ext}}\) as large as the proofs below require.

\paragraph{The procedure.} Start with the root \(\mathcal{B}_{\mathrm{rd}}=\mathcal{B}_0\), of degree \(d_{\mathrm{rd}}=\Delta\), in stage \(j=1\). While \(d_{\mathrm{rd}}>2\dstop2\), perform a round.
\begin{enumerate}[label=\arabic*.,leftmargin=2em,itemsep=2pt,topsep=3pt]
\item If \(j=1\) and \(d_{\mathrm{rd}}\le2\dstop1\), switch to \(j=2\).
\item \emph{Outer split.} Let \(\ell_{\mathrm{lf}}=\lfloor d_{\mathrm{rd}}/\dstop{j}\rfloor\), and prescribe \(\ell_{\mathrm{lf}}\) leaf degrees in \(\{\lfloor d_{\mathrm{rd}}/\ell_{\mathrm{lf}}\rfloor,\lceil d_{\mathrm{rd}}/\ell_{\mathrm{lf}}\rceil\}\) with sum \(d_{\mathrm{rd}}\); they lie in \([\dstop{j},2\dstop{j}]\). Split recursively by \cref{lem:split}: a node carrying \(q\ge2\) prescribed degrees sends the \(\lfloor q/2\rfloor\) largest to one child and the others to the other.
\item \emph{Batches.} In every leaf \(\mathcal{B}_{\mathrm{lf}}\), of degree \(d_{\mathrm{lf}}\), in parallel: divide its \(\lfloor d_{\mathrm{lf}}/2\rfloor\) classes among \(2\dmin\) batches whose sizes differ by at most one. A batch of \(k\) classes at the current degree \(d\) splits the leaf, as in step~2, into \(k\) low-degree blocks of degrees in \(\{\lfloor d/k\rfloor,\lceil d/k\rceil\}\). In every low-degree block in parallel, it builds an ensemble of the expansion by \cref{lem:mwu} with accuracy \(\eps_{\mathrm{ens},j}\), chooses a uniformly random member independently of the other blocks, projects it, and gives it a new color. The union of the residual low-degree blocks is the leaf at degree \(d-k\).
\item \emph{Merge.} The union of the residual leaves becomes the root of the next round.
\end{enumerate}
When the loop stops, put \(\dres=d_{\mathrm{rd}}\). Let \(\Mwit\) consist of \(\Mres\), the deferred edges withheld during extraction, and the deferred edges that remain. At every pre-cleared pair apply \cref{lem:preclear}(c), then delete the dummy copies, and let \(\Hres\) be the multigraph of the remaining edges of \(\Gq\) outside \(\Mwit\).

\paragraph{Shapes.} A leaf of degree \(d_{\mathrm{lf}}\ge\dstop2\) has batches of \(k\) classes with \(d_{\mathrm{lf}}/(5\dmin)\le k\le d_{\mathrm{lf}}/(3\dmin)\), and its degree during extraction stays between \(\lceil d_{\mathrm{lf}}/2\rceil\) and \(d_{\mathrm{lf}}\), so the degrees of all low-degree blocks lie in \([\dmin,6\dmin]\) and \(k/d\le1/\dmin\le\eps_{\mathrm{ens},j}\). Prescribed degrees differ by at most one and are at least three, so a node carrying \(q\ge2\) of them gives its first child a fraction between \(\lfloor q/2\rfloor/q\ge\frac13\) and \(\frac12(1+1/3)=\frac23\) of its degree, as \cref{lem:split} requires. An outer split tree has \(O(\log n)\) levels, and a batch split tree \(O(\log\log n)\), since \(k=O(\log^3n)\). A round maps \(d_{\mathrm{rd}}\) to \(d_{\mathrm{rd}}'=\sum_i\lceil d_{\mathrm{lf},i}/2\rceil\in[\frac12d_{\mathrm{rd}},\frac12(1+1/\dstop{j})d_{\mathrm{rd}}]\), which gives the round counts in the table, \(\dstop2<\dres\le2\dstop2\), and \(\sum d_{\mathrm{rd}}\le2.1\Delta\) over all rounds.

\paragraph{Splits along a branch.} Along a root-to-leaf path of a split tree, the tolerances sum to at most \(8c_{\mathrm{spl}}\): the terms \(c_{\mathrm{spl}}/\log n\) contribute \(2c_{\mathrm{spl}}\) over at most \(2\log n\) levels, and the terms \(c_{\mathrm{spl}}(\dmin/d)^{1/2}\), read from the bottom, form a geometric series of ratio at most \((2/3)^{1/2}\), since a child has at most two thirds of the degree of its parent. A split multiplies each monitored Laplacian by a factor \(\alpha(1\pm36\eps_{\mathrm{spl}})\) and changes every normalized neighborhood count \(a_U/d\) by at most \(36\eps_{\mathrm{spl}}\). Hence, if every split on the path satisfies the conclusions of \cref{lem:split}, a node \(\mathcal{B}'\) of degree \(d'\) below a node \(\mathcal{B}\) of degree \(d\) satisfies
\begin{equation}\label{eq:branch}
\begin{gathered}
  \bigl(1-2^{10}c_{\mathrm{spl}}\bigr)\frac{d'}{d}L(\mathcal{B})\;\preceq\;L(\mathcal{B}')\;\preceq\;\bigl(1+2^{10}c_{\mathrm{spl}}\bigr)\frac{d'}{d}L(\mathcal{B}),\\
  \Bigl|\frac{a_U(\mathcal{B}')}{d'}-\frac{a_U(\mathcal{B})}{d}\Bigr|\;\le\;2^9c_{\mathrm{spl}} .
\end{gathered}
\end{equation}

\begin{lemma}[One leaf]\label{lem:leaf}
Let \(\mathcal{B}_{\mathrm{lf}}\) be a leaf of degree \(d_{\mathrm{lf}}\) in stage \(j\). With high probability, the following hold at every batch boundary of \(\mathcal{B}_{\mathrm{lf}}\) before which all split nodes and low-degree blocks of this leaf were well-conditioned and all its splits satisfied the conclusions of \cref{lem:split}. Let \(\mathcal{B}\) be the leaf at that boundary, of degree \(d\).
\begin{enumerate}[label=\textup{(\alph*)},leftmargin=2em,itemsep=1pt,topsep=3pt]
\item \((1-\eps_{\mathrm{lap},j})\frac{d}{d_{\mathrm{lf}}}L(\mathcal{B}_{\mathrm{lf}})\preceq L(\mathcal{B})\preceq(1+\eps_{\mathrm{lap},j})\frac{d}{d_{\mathrm{lf}}}L(\mathcal{B}_{\mathrm{lf}})\) for \(L\in\{\Lsep,\Lfix,L_{\mathrm{dbl}}\}\).
\item \(|a(\mathcal{B})/d-a(\mathcal{B}_{\mathrm{lf}})/d_{\mathrm{lf}}|\le\eps_{\mathrm{pair},j}\) for every pair multiplicity and deficit count \(a\), and \(\le\eps_{\mathrm{lap},j}\) for every neighborhood count.
\item Every neighborhood \(N_{\Hun}(v)\) contains at most \(4\asep d_{\mathrm{lf}}\) endpoints of deferred edges withheld so far in \(\mathcal{B}_{\mathrm{lf}}\).
\end{enumerate}
\end{lemma}

\begin{proof}
\emph{Increments.} Number the low-degree blocks of all batches consecutively. Block \(i\) belongs to a batch that starts at degree \(d\) with \(k\) blocks; it has degree \(t_i\), monitored Laplacian \(L_i\), and its class deletes \(L_i^{\mathrm{del}}\), with \(0\preceq L_i^{\mathrm{del}}\preceq L_i\). For a symmetric matrix \(S\) write \(\widetilde{S}=L(\mathcal{B}_{\mathrm{lf}})^{-1/2}\,S\,L(\mathcal{B}_{\mathrm{lf}})^{-1/2}\), which is well-defined since the leaf is well-conditioned and hence \(L(\mathcal{B}_{\mathrm{lf}})\) is positive definite, and track \(Y_d=\frac{d_{\mathrm{lf}}}{d}\widetilde{L(\mathcal{B})}\), which starts at the identity. Block \(i\) contributes
\[
  Z_i\;=\;\frac{d_{\mathrm{lf}}}{d-k}\,\widetilde{\Bigl(\frac kdL_i-L_i^{\mathrm{del}}\Bigr)} .
\]
Since the \(L_i\) of a batch sum to \(L(\mathcal{B})\) and the deletions to \(L(\mathcal{B})-L(\mathcal{B}^{\mathrm{next}})\), the contributions of a batch sum exactly to \(Y_{d-k}-Y_d\). If at some batch boundary (a) fails, or a block of the coming batch is not well-conditioned, or one of its splits violates the conclusions of \cref{lem:split}, we stop: all later \(Z_i\) are set to zero, and it suffices to bound this stopped sequence.

\emph{Conditional bounds.} Fix \(i\) and condition on everything before the class of block \(i\) is drawn; this fixes the batch, its blocks and their ensembles, and the class is uniform over its ensemble. By \cref{lem:wellcond,lem:mwu} and the remark on expansions, \((1-\eps)L_i/t_i\preceq\mathbb{E}L_i^{\mathrm{del}}\preceq(1+\eps)L_i/t_i\) with \(\eps=\eps_{\mathrm{ens},j}\). Since block \(i\) and \(\mathcal{B}\) are well-conditioned, \(L_i\preceq2\frac{t_i}{d}L(\mathcal{B})\), and (a) at the batch start gives \(Y_d\preceq2I\); hence \(\widetilde{L_i}\preceq4\frac{t_i}{d_{\mathrm{lf}}}I\). Moreover \(d-k\ge\frac12d_{\mathrm{lf}}\), \(|kt_i-d|\le k\), and \(k/d\le\eps\). For symmetric matrices \((S_1-S_2)^2\preceq2S_1^2+2S_2^2\), and \(S^2\preceq\|S\|\,S\) for \(S\succeq0\). Together these give
\begin{equation}\label{eq:increments}
\begin{aligned}
  \bigl\|\mathbb{E}Z_i\bigr\|&\;\le\;\frac{16\eps}{d_{\mathrm{lf}}},\\
  \|Z_i\|&\;\le\;\frac{48\dmin}{d_{\mathrm{lf}}},\\
  \mathbb{E}Z_i^2&\;\preceq\;\frac{2^{10}\dmin}{d_{\mathrm{lf}}^2}\,I .
\end{aligned}
\end{equation}

\emph{Matrix concentration.} There are at most \(d_{\mathrm{lf}}/2\) blocks. The drift \(\sum_i\|\mathbb{E}Z_i\|\) is at most \(8\eps\le\eps_{\mathrm{lap},j}/4\). The centered increments \(Z_i-\mathbb{E}Z_i\) form a martingale difference sequence of norm at most \(96\dmin/d_{\mathrm{lf}}\) whose predictable quadratic variation has norm at most \(2^9\dmin/d_{\mathrm{lf}}\). Applying \cref{lem:freedman} to both signs, after scaling by \(d_{\mathrm{lf}}/(96\dmin)\),
\begin{align*}
  \Pr\Bigl[\exists\,i:\ \Bigl\|\sum_{i'\le i}\bigl(Z_{i'}-\mathbb{E}Z_{i'}\bigr)\Bigr\|\ge\frac{\eps_{\mathrm{lap},j}}2\Bigr]
  &\;\le\;16n\exp\Bigl(-\frac{\eps_{\mathrm{lap},j}^2/8}{2^9\dmin/d_{\mathrm{lf}}+16\,\eps_{\mathrm{lap},j}\dmin/d_{\mathrm{lf}}}\Bigr)\\
  &\;\le\;16n\exp\Bigl(-\frac{\eps_{\mathrm{lap},j}^2d_{\mathrm{lf}}}{2^{13}\dmin}\Bigr),
\end{align*}
which is polynomially small by \eqref{eq:leaf-degree}. Hence \(\|Y_d-I\|\le\frac34\eps_{\mathrm{lap},j}\) at every boundary, proving (a).

\emph{Counts.} For a count \(a\), track \(a(\mathcal{B})/d\), whose increment from block \(i\) is \(((k/d)a_i-a_i^{\mathrm{del}})/(d-k)\), where \(a_i\) is the portion of block \(i\) and \(a_i^{\mathrm{del}}\) its deletion, with mean in \([(1-\eps)a_i/t_i,(1+\eps)a_i/t_i]\). A class covers every nonhub vertex once, so a pair multiplicity or deficit count has \(a_i\le t_i\) and \(a_i^{\mathrm{del}}\in\{0,1\}\); the increments then have mean at most \(4\eps/d_{\mathrm{lf}}\), absolute value at most \(4/d_{\mathrm{lf}}\) and second moment at most \(64/d_{\mathrm{lf}}^2\), and \cref{lem:freedman} for scalars bounds the deviation by \(\eps_{\mathrm{pair},j}/2\) except with probability \(2\exp(-\eps_{\mathrm{pair},j}^2d_{\mathrm{lf}}/2^9)\). A neighborhood count has \(a_i\le3t_i\) because block \(i\) is well-conditioned, and \(a_i^{\mathrm{del}}\le a_i\le18\dmin\); the same computation with these bounds gives deviation at most \(\eps_{\mathrm{lap},j}/2\) except with probability \(2\exp(-\eps_{\mathrm{lap},j}^2d_{\mathrm{lf}}/(2^{13}\dmin))\). The drifts are at most \(6\eps\), well within the tolerances, and \eqref{eq:leaf-degree} makes all failure probabilities polynomially small, proving (b).

\emph{Withheld endpoints.} Fix \(U=N_{\Hun}(v)\) and let \(y_i\) count the endpoints in \(U\) of deferred edges withheld by the class of block \(i\). Block \(i\) contains at most \(a_U(\mathcal{B}_i)/2\le\frac32t_i\) deferred edges meeting \(U\); each is withheld only if one of its two separated spokes is chosen, each with probability at most \((1+\eps)\asep/t_i\), and has at most two endpoints in \(U\). So \(\mathbb{E}y_i\le6(1+\eps)\asep\le7\asep\), \(0\le y_i\le3t_i\le18\dmin\) and \(\mathbb{E}y_i^2\le126\asep\dmin\). The mean total over the leaf is at most \(\frac72\asep d_{\mathrm{lf}}\), and by \cref{lem:freedman} the deviation exceeds \(\frac12\asep d_{\mathrm{lf}}\) with probability at most
\[
  \exp\Bigl(-\frac{\asep^2d_{\mathrm{lf}}^2/8}{63\asep\dmin d_{\mathrm{lf}}+3\asep\dmin d_{\mathrm{lf}}}\Bigr)\;=\;\exp\Bigl(-\frac{\asep d_{\mathrm{lf}}}{528\,\dmin}\Bigr),
\]
which is polynomially small by \eqref{eq:leaf-degree}. This proves (c), and a union bound over the polynomially many matrices, counts and neighborhoods completes the proof.
\end{proof}

\begin{lemma}[Merging]\label{lem:merge}
Consider a round of stage \(j\) with root \(\mathcal{B}_{\mathrm{rd}}\) of degree \(d_{\mathrm{rd}}\) whose leaves all satisfy \cref{lem:leaf} at their last boundary, and let \(\mathcal{B}_{\mathrm{rd}}'\), of degree \(d_{\mathrm{rd}}'\), be the union of the residual leaves. With \(\eps_{\mathrm{rd}}=\eps_{\mathrm{lap},j}+2/\dstop{j}\),
\[
  (1-\eps_{\mathrm{rd}})\frac{d_{\mathrm{rd}}'}{d_{\mathrm{rd}}}L(\mathcal{B}_{\mathrm{rd}})\;\preceq\;L(\mathcal{B}_{\mathrm{rd}}')\;\preceq\;(1+\eps_{\mathrm{rd}})\frac{d_{\mathrm{rd}}'}{d_{\mathrm{rd}}}L(\mathcal{B}_{\mathrm{rd}})
\]
for \(L\in\{\Lsep,\Lfix,L_{\mathrm{dbl}}\}\), and every count \(a\) with leaf tolerance \(\eps_a\in\{\eps_{\mathrm{pair},j},\eps_{\mathrm{lap},j}\}\) satisfies
\[
  \Bigl|\frac{a(\mathcal{B}_{\mathrm{rd}}')}{d_{\mathrm{rd}}'}-\frac{a(\mathcal{B}_{\mathrm{rd}})}{d_{\mathrm{rd}}}\Bigr|\;\le\;\eps_a+\frac{a(\mathcal{B}_{\mathrm{rd}})}{d_{\mathrm{rd}}\,\dstop{j}} .
\]
\end{lemma}

\begin{proof}
Leaf \(i\) has degree \(d_{\mathrm{lf},i}\), residual degree \(d_i'=\lceil d_{\mathrm{lf},i}/2\rceil\) and ratio \(r_i=d_i'/d_{\mathrm{lf},i}\in[\frac12,\frac12+\frac1{2\dstop{j}}]\). The ratio \(d_{\mathrm{rd}}'/d_{\mathrm{rd}}\) is a weighted mean of the \(r_i\), so \(r_i/(d_{\mathrm{rd}}'/d_{\mathrm{rd}})\in[1-1/\dstop{j},1+1/\dstop{j}]\). The leaves partition the objects of the root, so \(\sum_iL(\mathcal{B}_{\mathrm{lf},i})=L(\mathcal{B}_{\mathrm{rd}})\), and the residual leaves partition those of \(\mathcal{B}_{\mathrm{rd}}'\). By \cref{lem:leaf}(a), \(L(\mathcal{B}_{\mathrm{rd}}')\) lies between \((1\mp\eps_{\mathrm{lap},j})\sum_ir_iL(\mathcal{B}_{\mathrm{lf},i})\), which gives the first claim. For a count, \cref{lem:leaf}(b) gives \(|a(\mathcal{B}_{\mathrm{lf},i}')-r_ia(\mathcal{B}_{\mathrm{lf},i})|\le\eps_ad_i'\), and
\[
  \Bigl|\sum_ir_ia(\mathcal{B}_{\mathrm{lf},i})-\frac{d_{\mathrm{rd}}'}{d_{\mathrm{rd}}}a(\mathcal{B}_{\mathrm{rd}})\Bigr|\;\le\;\sum_ia(\mathcal{B}_{\mathrm{lf},i})\Bigl|r_i-\frac{d_{\mathrm{rd}}'}{d_{\mathrm{rd}}}\Bigr|\;\le\;\frac{a(\mathcal{B}_{\mathrm{rd}})}{2\dstop{j}} .
\]
Dividing by \(d_{\mathrm{rd}}'\ge d_{\mathrm{rd}}/2\) gives the second claim.
\end{proof}

\begin{theorem}[Extraction]\label{thm:extraction}
With high probability, the procedure assigns \(\Delta-\dres\) colors, where \(\dstop2<\dres\le2\dstop2\), and the following hold.
\begin{enumerate}[label=\textup{(\alph*)},leftmargin=2em,itemsep=1pt,topsep=3pt]
\item Every color class is a matching of \(\Gq\). An uncontracted vertex misses at most one extracted color, and only if it is an endpoint of \(\Mwit\).
\item \(\Hres\) has maximum degree at most \(\dres\), and every contracted vertex has degree at most \((1-\dcut/2)\dres\) in \(\Hres\).
\item No pre-cleared pair has an edge in \(\Hres\), and every other pair of contracted vertices has multiplicity less than \(\dres/(C_{\mathrm{mult}}\log n)\) in \(\Hres\).
\item Every uncontracted vertex \(v\) and contracted vertex \(\hat u\) satisfy
\[
  \Bigl|\frac{\mult_{\Hres}(v,\hat u)}{\dres}-\frac{\mult_{\Gq}(v,\hat u)}{\Delta}\Bigr|\;\le\;\frac{\eps_{\mathrm{mult}}}{C_{\mathrm{mult}}\log n}.
\]
\item Every neighborhood \(N_{\Hun}(v)\) contains at most \(11\asep\Delta\) endpoints of the matching \(\Mwit\subseteq M\).
\end{enumerate}
The procedure runs in \(O(\log^{12}n)\) randomized depth. Its \(\WPM\) calls form \(O(\log^{10}n)\) successive parallel rounds, and its \(\PM\) calls \(O(\log^3n\log\log n)\) parallel rounds.
\end{theorem}

\begin{proof}
\emph{All blocks are well-conditioned.} Let \(\mathcal{E}\) be the event that every split applied to a well-conditioned block satisfies the conclusions of \cref{lem:split} and every leaf satisfies \cref{lem:leaf}; it has high probability, since there are polynomially many splits and leaves. On \(\mathcal{E}\), we show by induction along the computation that every block built is well-conditioned. By \cref{lem:merge}, the Laplacians of a round root deviate from \(\frac{d_{\mathrm{rd}}}{\Delta}L(\mathcal{B}_0)\) by a relative error of at most the sum of \(\eps_{\mathrm{rd}}\) over the rounds, which is at most
\[
  2\log n\Bigl(\frac{c_{\mathrm{lap}}}{\log n}+\frac2{\dstop1}\Bigr)+2\log\log n\Bigl(\frac{c_{\mathrm{lap}}}{\log\log n}+\frac2{\dstop2}\Bigr)\;\le\;5c_{\mathrm{lap}},
\]
up to second-order terms. The outer split tree adds at most \(2^{10}c_{\mathrm{spl}}\) by \eqref{eq:branch}, extraction in a leaf at most \(c_{\mathrm{lap}}\) by \cref{lem:leaf}(a), and the batch split tree at most \(2^{10}c_{\mathrm{spl}}\). The total \(6c_{\mathrm{lap}}+2^{11}c_{\mathrm{spl}}\), with its second-order terms, is below \(\dcut/64\). The normalized neighborhood counts start at most \(2\) by \cref{lem:initial-block}(d) and grow by at most \(6c_{\mathrm{lap}}+2^{10}c_{\mathrm{spl}}<1\) in the same way. So every block is well-conditioned. By \cref{lem:wellcond}, every split is applied to a well-conditioned block, and the expansion of every low-degree block admits uniform marginals, so \cref{lem:mwu,lem:cc-rnc} provide the ensembles. Thus the stopping condition of \cref{lem:leaf} is never triggered, and its conclusions hold throughout.

\emph{Colors and degrees.} Every class is a complete class of a low-degree block, so its edges form a matching, and the classes of a batch use disjoint objects; this gives the first part of (a). An uncontracted vertex has at most one spoke during extraction, coming from its edge in \(M\) when that edge is reserved or withheld, so it misses at most one extracted color, and then its edge in \(M\) lies in \(\Mwit\). At the end every nonhub vertex has exactly \(\dres\) objects, so \(\Hres\) has maximum degree at most \(\dres\). A contracted vertex starts with \(a_{\hat u}(\mathcal{B}_0)\ge(\dcut-\eps_{\mathrm{dum}})\Delta\ge\frac34\dcut\Delta\) deficit spokes by \cref{lem:preclear}(a), and the normalized deficit count changes in total by at most the sum, over the rounds, of \(\eps_{\mathrm{pair},j}+1/\dstop{j}\) for the stage \(j\) of the round. By \cref{lem:merge}, this sum is at most
\begin{equation}\label{eq:pair-total}
  2\log n\Bigl(\frac{c_{\mathrm{lap}}}{\log^2n}+\frac1{\dstop1}\Bigr)+2\log\log n\Bigl(\frac{c_{\mathrm{lap}}}{\log n\log\log n}+\frac1{\dstop2}\Bigr)\;\le\;\frac{5c_{\mathrm{lap}}}{\log n} .
\end{equation}
So at least \(\frac12\dcut\dres\) of its \(\dres\) objects are spokes, proving (b).

\emph{Pairs.} A pre-cleared pair has at most \(\dres\le2\dstop2\) uncolored parallel copies at the end, so \cref{lem:preclear}(c) makes them all dummy copies, which are deleted. Every other pair of contracted vertices has \(\mult_{\Gq}(\hat u,\hat u')<\Delta/(2C_{\mathrm{mult}}\log n)\), and \eqref{eq:pair-total} with \(c_{\mathrm{lap}}\le\eps_{\mathrm{mult}}/(5C_{\mathrm{mult}})\) keeps its normalized multiplicity below \(1/(C_{\mathrm{mult}}\log n)\); this proves (c). The same bound gives (d), since a pair of an uncontracted and a contracted vertex has no dummy copy and no edge of \(M\).

\emph{Withheld endpoints.} Every neighborhood contains at most \(2p\Delta=2\asep\Delta\) endpoints of \(\Mres\) by \cref{lem:initial-block}(d), at most \(\sum_i4\asep d_{\mathrm{lf},i}=4\asep d_{\mathrm{rd}}\) endpoints of deferred edges withheld in a round by \cref{lem:leaf}(c), hence at most \(8.4\asep\Delta\) over all rounds, and at most \(a_U\le3\dres\) endpoints of the remaining deferred edges. Since \(3\dres\le\frac12\asep\Delta\), this establishes (e).

\emph{Depth.} Stage 1 has at most \(2\log n\) rounds of \(2\dmin=O(\log^2n)\) batches each, so \(O(\log^3n)\) batches lie on any chain of dependent steps. In a batch, every low-degree block has an expansion of degree at most \(6k_{\mathrm{sep}}\dmin=O(\log^2n)\) with polynomially many objects, and \(\eps_{\mathrm{ens},1}=\Theta(1/\log^2n)\), so \cref{lem:mwu} asks for \(k_{\mathrm{mw}}=O(\log^2n\cdot\log^4n\cdot\log n)=O(\log^7n)\) successive maximum-weight complete classes, each found in \(O(\log^2n)\) depth by \cref{lem:cc-rnc}(b), with \(O(\log n)\) depth of arithmetic in between. This gives \(O(\log^9n)\) depth per batch and \(O(\log^{12}n)\) for stage 1, with \(O(\log^{10}n)\) parallel rounds of these \(\WPM\) calls. Stage 2 has \(O(\log^2n\log\log n)\) batches of \(O(\log^5n\log^2\log n)\) queries each, which is less. Every split takes \(O(\log^2n)\) depth with one call to \(\PM\); there are \(O(\log n)\) levels per outer split tree and \(O(\log\log n)\) per batch split tree, so the \(\PM\) calls form \(O(\log^2n+\log^3n\log\log n)\) parallel rounds and take \(O(\log^5n\log\log n)\) depth in total. Choosing list members, projecting and pooling take \(O(\log n)\) depth per batch.
\end{proof}

\section{Completing the coloring}\label{sec:debts}

After extraction (\cref{thm:extraction}), the palette \(\Gamma\) of \(\Delta+1\) colors consists of the \(\Delta-\dres\) extracted colors and a set \(\Gamma_{\mathrm{res}}\) of \(\dres+1\) residual colors, and two parts of \(\Gq\) are still uncolored: the residual multigraph \(\Hres\), of maximum degree at most \(\dres\), and the withheld matching \(\Mwit\). \Cref{sec:residual} colors \(\Hres\) with \(\Gamma_{\mathrm{res}}\), using the tables of \cref{sec:preclear} to tame its parallel edges. \Cref{sec:repair} colors \(\Mwit\) with extracted colors, after Kempe exchanges that align missing colors bit by bit. \Cref{sec:assembly} completes the contracted interiors and assembles the randomized algorithm for \(\Delta>\Delta_0\) (\cref{thm:intermediate}). Every random choice in this section is tested by counters or by bounded-arity predicates; Section~\ref{sec:derandomize} replaces them by explicit lists.

\subsection{Coloring the residual multigraph}\label{sec:residual}

Vizing's bound for simple graphs does not apply to \(\Hres\), because contraction created parallel edges. Two features make it colorable with only \(\dres+1\) colors. First, an uncontracted vertex without a heavy contracted neighbor can serve as a center for the star rotations of \cref{lem:multi} (proved in Appendix~\ref{app:local}): every edge at such a vertex can be colored last, with one extra color. Second, the remaining subgraph is organized by the tables of \cref{lem:tables}. Each table governs one group of colors, the copies of each heavy pair are distributed among the groups in proportion to the table entries, and inside a group the heavy pairs then lie within the support components of the table, which have bounded size and, after pre-clearing, contain no edge between two contracted vertices. Random signs on these components turn every group into a family of bipartite graphs, which \cref{lem:bipartite-coloring} colors exactly.

\begin{theorem}[Residual coloring]\label{thm:residual}
Assume the conclusions of \cref{thm:extraction}. With high probability, a randomized CREW PRAM properly colors \(\Hres\) with colors from \(\Gamma_{\mathrm{res}}\) in \(O(\log^{10}n\log^2\log n)\) depth.
\end{theorem}

\paragraph{Roadmap.} \Cref{lem:centers} identifies the centers and the selected subgraph \(H_{\mathrm{sel}}\) that must be colored first. \Cref{lem:light} bounds the light pairs and rescales the tables to the residual multiplicities. \Cref{lem:groups} distributes the edges of \(H_{\mathrm{sel}}\) among \(g\) groups of colors, and \cref{lem:one-group} colors one group exactly. The proof of \cref{thm:residual} at the end of this subsection combines them with \cref{lem:multi}.

Let \(V_{\mathrm{con}}\) be the set of contracted vertices, let \(V_{\mathrm{row}}\) be the set of rows of \cref{sec:preclear}, the uncontracted vertices with a contracted neighbor of multiplicity at least \(\dcut\Delta/4\) in \(\Gq\), and put
\[
  H_{\mathrm{sel}}\;=\;\Hres[V_{\mathrm{row}}\cup V_{\mathrm{con}}]\quad\text{and}\quad S_{\mathrm{ctr}}\;=\;V_{\mathrm{un}}\setminus V_{\mathrm{row}} .
\]

\begin{lemma}[Centers]\label{lem:centers}
Every edge of \(\Hres\) outside \(H_{\mathrm{sel}}\) has an endpoint in \(S_{\mathrm{ctr}}\), and every \(s\in S_{\mathrm{ctr}}\) and every neighbor \(v\) of \(s\) satisfy \(d_{\Hres}(v)+\mult_{\Hres}(s,v)\le\dres+1\).
\end{lemma}

\begin{proof}
An edge outside \(H_{\mathrm{sel}}\) has an endpoint outside \(V_{\mathrm{row}}\cup V_{\mathrm{con}}\), which lies in \(S_{\mathrm{ctr}}\). Let \(s\in S_{\mathrm{ctr}}\). An uncontracted neighbor \(v\) has \(\mult_{\Hres}(s,v)=1\) and \(d_{\Hres}(v)\le\dres\). For a contracted neighbor \(\hat u\), the vertex \(s\) is not a row, so \(\mult_{\Gq}(s,\hat u)<\dcut\Delta/4\), and \cref{thm:extraction}(b),(d) give
\[
  d_{\Hres}(\hat u)+\mult_{\Hres}(s,\hat u)\;\le\;\Bigl(1-\frac{\dcut}2\Bigr)\dres+\Bigl(\frac{\dcut}4+\frac{\eps_{\mathrm{mult}}}{C_{\mathrm{mult}}\log n}\Bigr)\dres\;\le\;\dres .
\qedhere
\]
\end{proof}

A pair of vertices of \(H_{\mathrm{sel}}\) is \emph{heavy} if it is an edge of the heavy-pair graph \(H_{\mathrm{hvy}}\) of \cref{sec:preclear}, and \emph{light} otherwise. For a heavy pair \(e\) put \(x_e'=\mult_{\Hres}(e)/\dres\), and \(x'_v=\sum_{e\ni v}x'_e\). Let \(y^{(1)},\dots,y^{(g)}\) be the tables of \cref{lem:tables}, and let \(\tilde y^{(i)}\) multiply the row of every \(v\in V_{\mathrm{row}}\) in \(y^{(i)}\) by \(x'_v/x_v\). The \emph{normalized light degree} of a vertex \(v\) of \(H_{\mathrm{sel}}\) is \(x^{\mathrm{lt}}_v=d_{H_{\mathrm{sel}}}(v)/\dres-x'_v\).

\begin{lemma}[Light pairs and rescaled tables]\label{lem:light}
The light pairs and the rescaled tables satisfy the following.
\begin{enumerate}[label=\textup{(\alph*)},leftmargin=2em,itemsep=1pt,topsep=3pt]
\item Every light pair has multiplicity at most \(\dres/(C_{\mathrm{mult}}\log n)\) in \(\Hres\).
\item Every \(\tilde y^{(i)}\) has the support of \(y^{(i)}\), row sums \(x'_v\), positive entries at least \(1/(2k_{\mathrm{tab}})\), and column sums at most \(x'_{\hat u}+\dcut/64\), and \(\frac1g\sum_i\tilde y^{(i)}_e\) lies between \((1-\eps_{\mathrm{rel}})x'_e\) and \((1+\eps_{\mathrm{rel}})x'_e\) for every heavy pair \(e\).
\item Every row \(v\) has \(x'_v\ge\dcut/8\), and every contracted vertex \(\hat u\) has \(x'_{\hat u}+x^{\mathrm{lt}}_{\hat u}\le1-\dcut/2\).
\end{enumerate}
\end{lemma}

\begin{proof}
(a) Two rows are joined by at most one edge. A row and a contracted vertex that do not form a heavy pair have multiplicity less than \(\Delta/(2C_{\mathrm{mult}}\log n)\) in \(\Gq\), so their normalized residual multiplicity is at most \(1/(2C_{\mathrm{mult}}\log n)+\eps_{\mathrm{mult}}/(C_{\mathrm{mult}}\log n)\) by \cref{thm:extraction}(d). Two contracted vertices are covered by \cref{thm:extraction}(c).

(b) A heavy pair has \(x_e\ge1/(2C_{\mathrm{mult}}\log n)\), so \cref{thm:extraction}(d) and \(\eps_{\mathrm{mult}}\le\eps_{\mathrm{rel}}/200\) give \(|x'_e-x_e|\le2\eps_{\mathrm{mult}}x_e\le\frac{\eps_{\mathrm{rel}}}{100}x_e\); hence every row factor \(x'_v/x_v\) lies within \(1\pm\eps_{\mathrm{rel}}/100\). The claims follow from \cref{lem:tables}: rescaling preserves supports and changes positive entries, means and column sums by at most these factors, and \(x_{\hat u}\le1\).

(c) Rows have \(x_v\ge\dcut/4\), and a contracted vertex has \(d_{H_{\mathrm{sel}}}(\hat u)\le d_{\Hres}(\hat u)\le(1-\dcut/2)\dres\) by \cref{thm:extraction}(b).
\end{proof}

Fix a color \(\gamma_0\in\Gamma_{\mathrm{res}}\), and split the other \(\dres\) residual colors into \(g\) \emph{groups} \(\Gamma_1,\dots,\Gamma_g\) of sizes \(d_i\in\{\lfloor\bar d\rfloor,\lceil\bar d\rceil\}\), where \(\bar d=\dres/g\). Since \(g=\Theta(\log^2n)\) and \(\dres>\dstop2\), choosing \(C_{\mathrm{stop}}\) large in terms of the constants of \cref{sec:preclear} makes \(\bar d/\log^2n\) as large a constant as the proofs below require. For group \(i\), let \(\mathcal{P}_i\) partition \(V_{\mathrm{row}}\cup V_{\mathrm{con}}\) into the support components of \(\tilde y^{(i)}\) and singletons; its classes are the \emph{parts} of group \(i\).

\begin{lemma}[Groups]\label{lem:groups}
With high probability, a randomized CREW PRAM assigns every edge of \(H_{\mathrm{sel}}\) to one group in \(O(\log^2n)\) depth so that the subgraph \(H_i\) of the edges of group \(i\) satisfies the following.
\begin{enumerate}[label=\textup{(G\arabic*)},leftmargin=2.6em,itemsep=1pt,topsep=3pt]
\item Every vertex has degree at most \(d_i\) in \(H_i\), and every contracted vertex has degree at most \((1-\eps_{\mathrm{dsg}})d_i\).
\item Every row \(v\) has a \emph{designated} contracted vertex \(\hat u_v\) in its part with at least \(\eps_{\mathrm{dsg}}d_i\) copies of \(v\hat u_v\) in \(H_i\), and every contracted vertex is designated by at most \(k_{\mathrm{dsg}}\) rows.
\item Apart from at most \(3\eps_{\mathrm{rsv}}\bar d\) \emph{exceptional} edges at every vertex, the edges of \(H_i\) between different parts are light, and every vertex has at most \(3C_{\mathrm{tab}}d_i/(C_{\mathrm{mult}}\log n)\) of them into any one part.
\item No edge of \(H_i\) joins two contracted vertices of one part, and the edges of \(H_i\) joining two rows of one part form a simple graph \(F_{\mathrm{int},i}\) of maximum degree less than \(C_{\mathrm{tab}}\).
\end{enumerate}
\end{lemma}

\begin{proof}
\emph{Heavy copies.} Every heavy pair \(e\) reserves \(r_e=\lceil\eps_{\mathrm{rsv}}\mult_{\Hres}(e)\rceil\) of its copies. Its other copies are divided among the groups in proportion to \(\tilde y^{(i)}_e\), rounded to integers with the exact total. By \cref{lem:light}(b), group \(i\) receives
\[
  n_{e,i}\;=\;(1-\eps_{\mathrm{rsv}})\,\bar d\,\tilde y^{(i)}_e\,(1\pm2\eps_{\mathrm{rel}})\pm2
\]
copies, and none if \(\tilde y^{(i)}_e=0\).

\emph{Light edges.} Every light edge joins a uniformly random group, independently. By \eqref{eq:chernoff}, after adding constant summands that raise the mean to \(\bar d\), with high probability every vertex \(v\) has between \(\bar d(x^{\mathrm{lt}}_v-\eps_{\mathrm{rel}})\) and \(\bar d(x^{\mathrm{lt}}_v+\eps_{\mathrm{rel}})\) light edges in every group, since the failure probability is at most \(2e^{-\eps_{\mathrm{rel}}^2\bar d/3}\). Every light pair has at most \(2\bar d/(C_{\mathrm{mult}}\log n)\) copies in every group: by \cref{lem:light}(a) its mean is at most \(\bar d/(C_{\mathrm{mult}}\log n)\), so the failure probability is at most \(e^{-\bar d/(3C_{\mathrm{mult}}\log n)}\).

\emph{Exceptional copies: the deficits.} At every row \(v\), round \(d_i\,d_{H_{\mathrm{sel}}}(v)/\dres\) to integer targets \(t_{v,i}\le d_i\) with sum \(d_{H_{\mathrm{sel}}}(v)\). The row of \(\tilde y^{(i)}\) at \(v\) sums to \(x'_v\) and has at most \(2k_{\mathrm{tab}}\) positive entries, so the deficit \(k_{v,i}\) of \(v\) in group \(i\), the target minus the light and heavy copies assigned so far, satisfies
\[
  k_{v,i}\;=\;\eps_{\mathrm{rsv}}\,\bar d\,x'_v\;\pm\;\bigl(3\eps_{\mathrm{rel}}\bar d+4k_{\mathrm{tab}}+2\bigr),
\]
and the deficits of \(v\) sum to its reserved copies \(r_v=\sum_{e\ni v}r_e\ge\eps_{\mathrm{rsv}}\dres x'_v\). As \(x'_v\ge\dcut/8\) and \(\eps_{\mathrm{rel}}=\eps_{\mathrm{rsv}}\dcut/4000\), every deficit lies between \(\frac12\eps_{\mathrm{rsv}}\bar dx'_v\) and \(2\eps_{\mathrm{rsv}}\bar dx'_v\).

\emph{Exceptional copies: rounding by the incidence gadget.} We give group \(i\) about \(r_ek_{v,i}/r_v\le2r_e/g\) reserved copies of each heavy pair \(e\) at \(v\). The floors of these numbers leave fractional remainders with integral row sums \(r'_e\) and column sums \(k'_{v,i}\), and they induce a fractional perfect matching of the incidence gadget of \cref{lem:tutte}(b) for these degrees on the bipartite graph of positive remainders. That gadget is bipartite, and a fractional perfect matching of a bipartite graph satisfies Hall's condition, so by \cref{lem:hall} the gadget has a perfect matching, which \cref{lem:mvv} finds. Rounding up the cells it selects meets every deficit exactly, with at most \(2r_e/g+1\) reserved copies of \(e\) in every group. These are the exceptional copies.

\emph{Verification.} Every row \(v\) has degree exactly \(t_{v,i}\le d_i\) in \(H_i\) and at most \(2\eps_{\mathrm{rsv}}\bar d\) exceptional edges. A contracted vertex \(\hat u\) has at most \(2C_{\mathrm{mult}}\log n\) heavy pairs, hence at most \(2\eps_{\mathrm{rsv}}\bar d+O(\log n)\le3\eps_{\mathrm{rsv}}\bar d\) exceptional edges, and by \cref{lem:light}(b),(c) its degree in \(H_i\) is at most
\[
  \bar d\Bigl[x^{\mathrm{lt}}_{\hat u}+\eps_{\mathrm{rel}}+(1-\eps_{\mathrm{rsv}})(1+2\eps_{\mathrm{rel}})\Bigl(x'_{\hat u}+\frac{\dcut}{64}\Bigr)+3\eps_{\mathrm{rsv}}\Bigr]+O(\log n)\;\le\;\Bigl(1-\frac{\dcut}4\Bigr)\bar d\;\le\;(1-\eps_{\mathrm{dsg}})d_i ,
\]
establishing (G1). A row \(v\) has a positive entry \(\tilde y^{(i)}_{v\hat u}\ge1/(2k_{\mathrm{tab}})\), which carries \(n_{v\hat u,i}\ge\bar d/(3k_{\mathrm{tab}})\ge\eps_{\mathrm{dsg}}d_i\) copies; designate the first such \(\hat u\). A contracted vertex of degree at most \(d_i\) can be designated by at most \(1/\eps_{\mathrm{dsg}}\le k_{\mathrm{dsg}}\) rows, establishing (G2). Nonexceptional heavy copies lie on positive entries, hence inside parts. A part has at most \(C_{\mathrm{tab}}\) vertices, and every light pair has at most \(2\bar d/(C_{\mathrm{mult}}\log n)\) copies in the group, which gives (G3). Pre-clearing (\cref{lem:preclear}) removed every pair of contracted vertices in a common support component, and rescaling preserves supports, which gives (G4). The light assignment takes \(O(\log n)\) depth and the gadget matchings \(O(\log^2n)\).
\end{proof}

\begin{lemma}[One group]\label{lem:one-group}
Let a group \(i\) satisfy (G1)--(G4). With high probability, a randomized CREW PRAM properly colors \(H_i\) with the \(d_i\) colors of \(\Gamma_i\) in \(O(\log^2n\log\log n)\) depth.
\end{lemma}

\begin{proof}
We split \(\Gamma_i\) further into \(k_{\mathrm{sub}}\) subpalettes. Random signs of the parts define one bipartition per subpalette, crossed by every edge inside a part; the edges between parts go to subpalettes whose bipartition they cross; and the simple graph \(F_{\mathrm{int},i}\), the only obstruction to bipartiteness, contributes one matching per subpalette, absorbed by one color class.

\emph{Subpalettes and signs.} Let \(k_{\mathrm{sub}}=\lceil(1200/\eps_{\mathrm{tab}}^2+C_{\mathrm{tab}}^2+32C_{\mathrm{tab}}/\eps_{\mathrm{tab}})\log n\rceil\), split \(\Gamma_i\) into subpalettes \(\Gamma_{i,j}\) of sizes \(d'_j\in\{\lfloor\bar d'\rfloor,\lceil\bar d'\rceil\}\) with \(\bar d'=d_i/k_{\mathrm{sub}}\), and put \(\alpha_j=d'_j/d_i\). Set aside \(F_{\mathrm{int},i}\) and, for every row \(v\), the \(k^{\mathrm{dsg}}_v\ge\eps_{\mathrm{dsg}}d_i\) nonexceptional copies of \(v\hat u_v\); let \(d_0\) denote the remaining degrees. By (G4), every remaining edge inside a part joins a row to a contracted vertex. For every subpalette \(j\) independently, give every part \(P\) a fair sign \(b_{j,P}\in\{\pm1\}\), place its contracted vertices on side \(b_{j,P}\) and its rows on side \(-b_{j,P}\). Every remaining edge inside a part crosses these sides. We require:
\begin{enumerate}[label=\textup{(S\arabic*)},leftmargin=2.6em,itemsep=1pt,topsep=3pt]
\item for every two parts joined by a remaining edge, and every pair of vertex types of such an edge, its endpoints lie on opposite sides in \((1\pm\eps_{\mathrm{tab}})k_{\mathrm{sub}}/2\) subpalettes;
\item for every vertex \(v\) and subpalette \(j\), the number \(\mathrm{cr}_j(v)\) of remaining edges at \(v\) between parts that cross the sides of \(j\) satisfies \(|2\,\mathrm{cr}_j(v)-d_0^{\mathrm{ext}}(v)|\le2\eps_{\mathrm{tab}}d_i\), where \(d_0^{\mathrm{ext}}(v)\) counts all remaining edges at \(v\) between parts.
\end{enumerate}
For (S1), the number of such subpalettes is binomial with mean \(k_{\mathrm{sub}}/2\), so \eqref{eq:chernoff} bounds the failure probability by \(2e^{-\eps_{\mathrm{tab}}^2k_{\mathrm{sub}}/6}\le2n^{-200}\). For (S2), condition on the sign of the part of \(v\). Then \(2\,\mathrm{cr}_j(v)-d_0^{\mathrm{ext}}(v)\) is, up to the at most \(3\eps_{\mathrm{rsv}}\bar d\le\eps_{\mathrm{tab}}d_i\) exceptional edges, a sum \(\sum_Pb_{j,P}c_P\) over the other parts with \(|c_P|\le3C_{\mathrm{tab}}d_i/(C_{\mathrm{mult}}\log n)\) and \(\sum_P|c_P|\le d_i\), by (G3). So \(\sum_Pc_P^2\le3C_{\mathrm{tab}}d_i^2/(C_{\mathrm{mult}}\log n)\), and since \(C_{\mathrm{mult}}\ge1200C_{\mathrm{tab}}/\eps_{\mathrm{tab}}^2\), \eqref{eq:hoeffding} gives
\[
  \Pr\Bigl[\Bigl|\sum_Pb_{j,P}c_P\Bigr|>\eps_{\mathrm{tab}}d_i\Bigr]\;\le\;2\exp\Bigl(-\frac{\eps_{\mathrm{tab}}^2C_{\mathrm{mult}}\log n}{6C_{\mathrm{tab}}}\Bigr)\;\le\;2n^{-200}.
\]

\emph{Assignment.} Assign every remaining edge inside a part to a uniform subpalette, and every remaining edge between parts to a uniform subpalette among those in which it crosses, of which there are \((1\pm\eps_{\mathrm{tab}})k_{\mathrm{sub}}/2\) by (S1). Let \(G_j^0\) be the edges assigned to \(j\); it is bipartite with respect to the sides of \(j\). By (S2), the expected degree of \(v\) in \(G_j^0\) is
\[
  \frac{d_0(v)-d_0^{\mathrm{ext}}(v)}{k_{\mathrm{sub}}}+\mathrm{cr}_j(v)\,\frac{2(1\pm2\eps_{\mathrm{tab}})}{k_{\mathrm{sub}}}\;=\;\alpha_jd_0(v)\pm\bigl(5\eps_{\mathrm{tab}}\bar d'+1\bigr),
\]
so \eqref{eq:chernoff} gives \(d_{G_j^0}(v)=\alpha_jd_0(v)\pm(6\eps_{\mathrm{tab}}\bar d'+1)\) for all \(v\) and \(j\) with high probability, since \(\bar d'\) is a large multiple of \(\log n/\eps_{\mathrm{tab}}^2\).

\emph{Matchings.} In every part \(P\), give the at most \(C_{\mathrm{tab}}^2<k_{\mathrm{sub}}\) edges of \(F_{\mathrm{int},i}\) distinct residues modulo \(k_{\mathrm{sub}}\) and add a uniform offset \(o_P\). The edges with residue \(j\) form a matching \(M_j\), with at most one edge per part. We require:
\begin{enumerate}[label=\textup{(S\arabic*)},leftmargin=2.6em,itemsep=1pt,topsep=3pt,start=3]
\item every row \(v\) has at most \(\eps_{\mathrm{tab}}\bar d'\) row neighbors in \(G_j^0\) that are covered by \(M_j\).
\end{enumerate}
These neighbors lie in other parts; each is covered with probability at most \(C_{\mathrm{tab}}/k_{\mathrm{sub}}\), every part contributes at most two, independently, and the mean is at most \(2\bar d'C_{\mathrm{tab}}/k_{\mathrm{sub}}\le\eps_{\mathrm{tab}}\bar d'/16\); \eqref{eq:chernoff} gives (S3) with high probability.

\emph{Designated copies.} For every row \(v\), round \(\alpha_jd_{H_i}(v)\) to integer targets \(t'_{v,j}\le d'_j\) with sum \(d_{H_i}(v)\), and give subpalette \(j\) exactly \(t'_{v,j}-d_{G_j^0}(v)-\mathbf 1[v\in V(M_j)]\) of the set-aside copies of \(v\hat u_v\). Since \(d_{H_i}(v)=d_0(v)+d_{F_{\mathrm{int},i}}(v)+k^{\mathrm{dsg}}_v\) and \(\alpha_jd_{F_{\mathrm{int},i}}(v)\le1\), this number is
\begin{equation}\label{eq:designated-copies}
  \alpha_jk^{\mathrm{dsg}}_v\pm\bigl(6\eps_{\mathrm{tab}}\bar d'+3\bigr)\;\ge\;\tfrac12\eps_{\mathrm{dsg}}d'_j\;\ge\;1 ,
\end{equation}
using \(\eps_{\mathrm{tab}}=\eps_{\mathrm{dsg}}/(2000(k_{\mathrm{dsg}}+1))\); these numbers sum to \(k^{\mathrm{dsg}}_v\), so every set-aside copy is assigned. Let \(G_j\) be \(G_j^0\) with these copies; it is bipartite, and every row \(v\) has \(d_{G_j}(v)+\mathbf 1[v\in V(M_j)]=t'_{v,j}\le d'_j\). By (G1) and (G2), a contracted vertex receives at most \(k_{\mathrm{dsg}}\) designations, so its degree in \(G_j\) is at most
\[
  \alpha_jd_{H_i}(\hat u)+(k_{\mathrm{dsg}}+1)\bigl(6\eps_{\mathrm{tab}}\bar d'+3\bigr)\;\le\;\Bigl(1-\frac{\eps_{\mathrm{dsg}}}2\Bigr)d'_j .
\]

\emph{One class and the rest.} Delete \(V(M_j)\) from \(G_j\). By (S3) a surviving row loses at most \(\eps_{\mathrm{tab}}\bar d'\) edges; restore its degree with as many temporary copies of its designated pair. A contracted vertex gains at most \(k_{\mathrm{dsg}}\eps_{\mathrm{tab}}\bar d'\) temporary edges and keeps degree below \(d'_j\). Color the resulting bipartite multigraph with \(d'_j\) colors by \cref{lem:bipartite-coloring} and take any one color class; it covers every vertex of degree \(d'_j\). Replace each temporary edge in it by a copy of the same pair assigned to \(j\), which exists by \eqref{eq:designated-copies} and is not in the class, and add \(M_j\). The result is a matching covering every vertex of degree \(d'_j\) in \(G_j\cup M_j\): a row with \(t'_{v,j}=d'_j\) is covered by \(M_j\) or has degree \(d'_j\) after restoration, and contracted vertices have smaller degree. Remove this matching. All remaining edges cross the bipartition and the maximum degree is at most \(d'_j-1\), so a second application of \cref{lem:bipartite-coloring} colors them with the other \(d'_j-1\) colors of \(\Gamma_{i,j}\).

\emph{Depth.} Signs, assignments, offsets and targets take \(O(\log n)\) depth, and the two bipartite colorings of degree \(O(\bar d')\) take \(O(\log^2n\log\log n)\) depth by \cref{lem:bipartite-coloring}; all subpalettes run in parallel.
\end{proof}

\begin{proof}[Proof of \cref{thm:residual}]
By \cref{lem:groups,lem:one-group}, run in parallel for all groups, \(H_{\mathrm{sel}}\) receives a proper coloring with the \(\dres\) colors of \(\Gamma_{\mathrm{res}}\setminus\{\gamma_0\}\). The other edges of \(\Hres\) are blank, and by \cref{lem:centers} every blank edge meets \(S_{\mathrm{ctr}}\), whose vertices satisfy the hypothesis of \cref{lem:multi} with \(q=\dres+1\) and the palette \(\Gamma_{\mathrm{res}}\). The number of edges from a vertex to the centers is at most its degree, so \(d_{\mathrm{ctr}}\le\dres\). As \(\dres=O(\log^4n)\), \cref{lem:multi} completes the coloring in randomized depth
\[
  O\bigl(q\log^2q\,(d_{\mathrm{ctr}}+\log q)\log^2n\bigr)\;=\;O\bigl(\log^4n\cdot\log^2\log n\cdot\log^4n\cdot\log^2n\bigr)\;=\;O\bigl(\log^{10}n\log^2\log n\bigr),
\]
which dominates the \(O(\log^2n\log\log n)\) depth of the groups.
\end{proof}

\subsection{Coloring the withheld matching}\label{sec:repair}

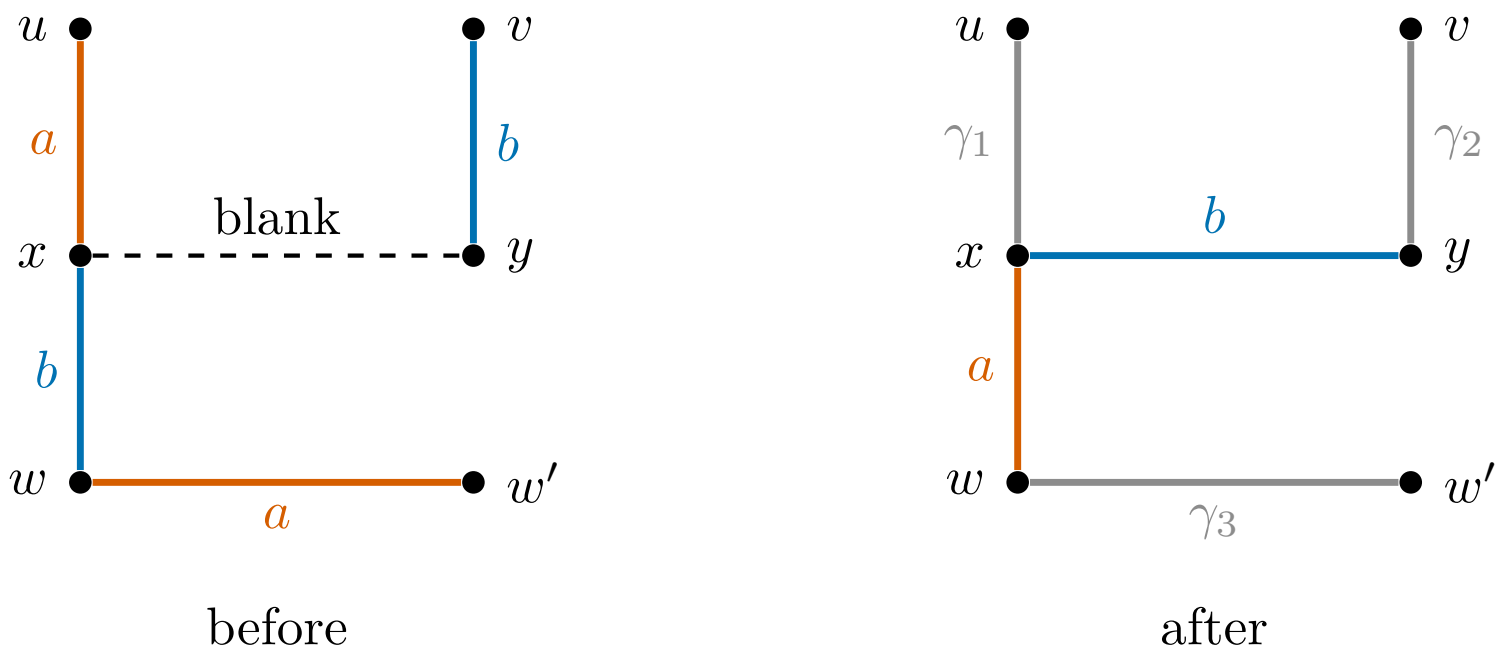
\begin{figure}[t]
\centering
\begin{tikzpicture}[
  vtx/.style={circle, fill=black, inner sep=1.5pt},
  lab/.style={font=\small},
  ea/.style={line width=1.3pt, ecA},
  eb/.style={line width=1.3pt, ecB},
  ec/.style={line width=1.3pt, black!45},
]
\begin{scope}
\node[vtx, label={[lab]left:\(x\)}] (x) at (0,0) {};
\node[vtx, label={[lab]right:\(y\)}] (y) at (2.6,0) {};
\node[vtx, label={[lab]left:\(u\)}] (u) at (0,1.5) {};
\node[vtx, label={[lab]right:\(v\)}] (v) at (2.6,1.5) {};
\node[vtx, label={[lab]left:\(w\)}] (w) at (0,-1.5) {};
\node[vtx, label={[lab]right:\(w'\)}] (wp) at (2.6,-1.5) {};
\draw[dashed, thick] (x) -- node[lab, above] {blank} (y);
\draw[ea] (x) -- node[lab, left] {\(a\)} (u);
\draw[eb] (y) -- node[lab, right] {\(b\)} (v);
\draw[eb] (x) -- node[lab, left] {\(b\)} (w);
\draw[ea] (w) -- node[lab, below] {\(a\)} (wp);
\node[lab] at (1.3,-2.45) {before};
\end{scope}
\begin{scope}[xshift=6.2cm]
\node[vtx, label={[lab]left:\(x\)}] (x) at (0,0) {};
\node[vtx, label={[lab]right:\(y\)}] (y) at (2.6,0) {};
\node[vtx, label={[lab]left:\(u\)}] (u) at (0,1.5) {};
\node[vtx, label={[lab]right:\(v\)}] (v) at (2.6,1.5) {};
\node[vtx, label={[lab]left:\(w\)}] (w) at (0,-1.5) {};
\node[vtx, label={[lab]right:\(w'\)}] (wp) at (2.6,-1.5) {};
\draw[eb] (x) -- node[lab, above] {\(b\)} (y);
\draw[ec] (x) -- node[lab, left] {\(\gamma_1\)} (u);
\draw[ec] (y) -- node[lab, right] {\(\gamma_2\)} (v);
\draw[ea] (x) -- node[lab, left] {\(a\)} (w);
\draw[ec] (w) -- node[lab, below] {\(\gamma_3\)} (wp);
\node[lab] at (1.3,-2.45) {after};
\end{scope}
\end{tikzpicture}
\caption{Recoloring gadget for a blank edge \(xy\): outside colors \(a,b\), shared missing active colors \(\gamma_1,\gamma_2,\gamma_3\).}
\label{fig:gadget}
\end{figure}

Every edge \(xy\) of \(\Mwit\) is blank, and \(x\) and \(y\) may miss no common color. We color \(xy\) with an extracted color \(b\) after moving \(b\) away from both endpoints by a recoloring \emph{gadget} with four auxiliary vertices (\cref{fig:gadget}). The gadget works if three pairs of its vertices miss a common color from a small \emph{active} palette. We arrange these coincidences one bit at a time by Kempe exchanges, and select vertex-disjoint gadgets for all blank edges in parallel.

\paragraph{Palettes and nominations.} Let \(k_{\mathrm{act}}\) be the least power of two at least \(\dres+1\), and let the \emph{active palette} \(\Gamma_{\mathrm{act}}\) consist of \(\Gamma_{\mathrm{res}}\) and \(k_{\mathrm{act}}-\dres-1\) extracted colors; the other \(k_{\mathrm{out}}=\Delta+1-k_{\mathrm{act}}\) colors form the \emph{outside palette} \(\Gamma_{\mathrm{out}}\). After \cref{thm:residual}, every uncontracted vertex has at most \(\dres\) edges with residual colors, so it misses a color of \(\Gamma_{\mathrm{res}}\); it \emph{nominates} one such color. By \cref{thm:extraction}(a), every uncontracted vertex misses at most one extracted color. For an outside color \(a\), let \(\nu_a(v)\) be the other endpoint of the edge of color \(a\) at \(v\), if any. Orient every edge of \(\Mwit\) as \(xy\). We use \(k_{\mathrm{out}}\ge\Delta/2\) and, by \cref{thm:extraction}(e),
\begin{equation}\label{eq:wit-density}
  \bigl|N_{\Hun}(v)\cap V(\Mwit)\bigr|\;\le\;11\asep\Delta\;\le\;\eps_{\mathrm{wit}}k_{\mathrm{out}}\qquad\text{for every } v\in V_{\mathrm{un}} .
\end{equation}

A \emph{candidate} for the oriented blank edge \(xy\) is a pair \((a,b)\) of distinct outside colors such that the vertices
\[
  u=\nu_a(x),\qquad w=\nu_b(x),\qquad v=\nu_b(y),\qquad w'=\nu_a(w)
\]
exist, the six vertices \(x,y,u,v,w,w'\) are distinct and uncontracted, and \(u,v,w,w'\notin V(\Mwit)\). Thus \(\varphi(xu)=\varphi(ww')=a\) and \(\varphi(yv)=\varphi(xw)=b\) for the current coloring \(\varphi\). The candidate is \emph{ready} if \(x,u\) nominate a common color \(\gamma_1\), \(y,v\) a common color \(\gamma_2\), and \(w,w'\) a common color \(\gamma_3\). A ready gadget recolors \(xu,yv,ww'\) with \(\gamma_1,\gamma_2,\gamma_3\), then \(xw\) with \(a\), and colors \(xy\) with \(b\) (\cref{fig:gadget}); every new color is missing at both ends when it is placed, so the coloring stays proper.

\begin{lemma}[Initial candidates]\label{lem:initial-cand}
Every oriented blank edge has between \(k_{\mathrm{out}}^2/2\) and \(k_{\mathrm{out}}^2\) candidates. Every vertex is the vertex \(u\) of at most \(\eps_{\mathrm{wit}}k_{\mathrm{out}}^2\) candidates and the vertex \(w'\) of at most \(2\eps_{\mathrm{wit}}k_{\mathrm{out}}^2\) candidates, over all blank edges.
\end{lemma}

\begin{proof}
The endpoints of \(\Mwit\) lie in \(V_1\), so \(x\) and \(y\) have at least \((1-\eps_{\mathrm{deg}})\Delta\) neighbors in \(V_0\). A color \(b\) fails only if \(x\) or \(y\) misses it, if \(w\notin V_0\) or \(v\) is contracted, or if \(v\) or \(w\) lies in \(V(\Mwit)\); by \eqref{eq:wit-density} this excludes at most \(2+2\eps_{\mathrm{deg}}\Delta+2\eps_{\mathrm{wit}}k_{\mathrm{out}}\) colors, and \(v\ne w\) because the color class \(b\) is a matching. For a good \(b\), a color \(a\ne b\) fails only if \(x\) or \(w\) misses it, if \(u\) or \(w'\) is contracted or lies in \(V(\Mwit)\), or if \(u=v\), \(w'=y\) or \(w'=v\); simplicity between uncontracted vertices lets each of the last three exclude at most one color, while \(u\ne w\), \(w'\ne u\) and \(w'\ne x\) hold automatically. So at least \((k_{\mathrm{out}}-6-2\eps_{\mathrm{deg}}\Delta-2\eps_{\mathrm{wit}}k_{\mathrm{out}})^2\ge k_{\mathrm{out}}^2/2\) pairs are candidates. A vertex \(u\) has at most \(\eps_{\mathrm{wit}}k_{\mathrm{out}}\) neighbors that are first endpoints, each of which determines \(xy\) and \(a\), leaving at most \(k_{\mathrm{out}}\) choices of \(b\). A vertex \(w'\) has at most \(\Delta\le2k_{\mathrm{out}}\) neighbors \(w\), each with at most \(\eps_{\mathrm{wit}}k_{\mathrm{out}}\) neighbors that are first endpoints, and \(w',w,x\) determine the candidate.
\end{proof}

\paragraph{Bit rounds.} Index \(\Gamma_{\mathrm{act}}\) by binary strings of length \(\ell_{\mathrm{act}}=\log k_{\mathrm{act}}\). Round \(j\in\{0,\dots,\ell_{\mathrm{act}}-1\}\) pairs every active color with the color that differs from it in bit \(j\). Every component of every two-color subgraph of these pairs, including isolated vertices, receives an independent fair \emph{switch}; a switch interchanges the two colors on its component (\cref{lem:kempe}) and flips bit \(j\) of the nominations at its vertices. A vertex nominating one of the two colors misses it, so it is an endpoint of a path or an isolated vertex, and a switch moves the nominations of at most two vertices. Nominations stay missing, the outside colors never change, and properness is preserved everywhere, including at contracted vertices.

Two vertices \emph{agree} on bit \(j\) if their nominations do. A candidate \emph{survives} round \(j\) if it passes the \emph{distinctness test}, that the switches of \(x,y,u,v,w,w'\) in round \(j\) are distinct except that \(x,y\) and \(v,w\) may share one, and if afterwards \(x,u\), \(y,v\) and \(w,w'\) agree on bit \(j\). The distinctness test depends only on the coloring before the round. When it holds, the three agreements are parity conditions on the switch variables of the pairs \(xu\), \(yv\) and \(ww'\); these pairs form a forest on the switch variables, even when \(x,y\) or \(v,w\) share a switch, so the agreements are independent fair events. A candidate that survives all rounds is ready.

\paragraph{Monitored counts.} We track five kinds of counts.
\begin{enumerate}[label=\textup{(C\arabic*)},leftmargin=2.6em,itemsep=1pt,topsep=3pt]
\item The surviving candidates \(m_j(xy)\) of a blank edge \(xy\).
\item The \emph{row counts} of \cref{tab:fixed}: for a row and a choice of its fixed vertices, the indexing colors whose single agreement on the edge at the injective vertex has held, with distinct switches at its ends, in all rounds so far.
\item For a blank edge \(xy\), the colors \(a\) whose agreement on \(xu\) has held, and the colors \(b\) whose agreement on \(yv\) has held.
\item For a vertex in position \(u\) or \(w'\), the surviving candidates of all blank edges with this vertex in this position.
\item For a vertex in position \(v\) or \(w\): the colors \(b\) for which \(y=\nu_b(v)\), respectively \(x=\nu_b(w)\), is an endpoint of \(\Mwit\) and the agreement on \(yv\) has held; and, for a blank edge \(xy\) and a color \(b\), the colors \(a\) whose agreements on \(xu\) and \(ww'\) have held.
\end{enumerate}
Their survival rates per round are \(\frac18,\frac12,\frac12,\frac18\), and \(\frac12\) and \(\frac14\), respectively.

\begin{table}[t]
\centering
\caption{Injective tracking: the first two columns fix the candidate; the last-column vertex varies injectively.}
\label{tab:fixed}
\renewcommand{\arraystretch}{1.15}
\begin{tabular}{@{}lll@{}}
\toprule
fixed vertices & indexing color & injective vertex\\
\midrule
\(xy\) and \(u\) & \(b\) & \(v\)\\
\(xy\) and \(v\), or \(xy\) and \(w\) & \(a\) & \(u\)\\
\(xy\) and \(w'\) & \(b\) & \(w\)\\
\(u\) and one of \(v,w,w'\) & \(a\) & \(x\)\\
\(w'\) and \(v\) & \(b\) & \(y\)\\
\(w'\) and \(w\) & \(b\) & \(x\)\\
\bottomrule
\end{tabular}
\end{table}

\paragraph{Tolerances.} For a count with \(m_0\) items tested in round \(j\), with \(k=\ell_{\mathrm{act}}-1-j\) rounds after it, and read multiplicity \(r\), we allow the deviation
\begin{equation}\label{eq:tolerance}
  E_{\mathrm{tol}}(m_0,r,k)\;=\;\frac{c_Em_0}{(k+2)^2}+C_E\,r\log n\,(k+2)^{a_E},
\end{equation}
where \(c_E=2^{-6}\), \(a_E\ge2\) is a fixed integer, and \(C_E\) is a sufficiently large constant. The relative part sums to a small constant over the rounds; the additive part is damped by the later rounds. Here \(a_E=2\) suffices; Section~\ref{sec:derandomize} uses a larger \(a_E\).

\begin{lemma}[One bit round]\label{lem:bitround}
Consider a count before round \(j\) whose \(m_0\) tested items each survive with conditional probability exactly \(\alpha\in\{\frac12,\frac14,\frac18\}\), given the history and the switches of at most two fixed vertices. Suppose that every other switch of round \(j\) affects at most \(r\) items, or that the items are arcs between switch variables forming at most four forests, each surviving when a prescribed parity of its two switches holds, in which case put \(r=1\). Then, with probability at least \(1-n^{-c-5}\), the number of survivors differs from \(\alpha m_0\) by at most \(E_{\mathrm{tol}}(m_0,r,k)\).
\end{lemma}

\begin{proof}
By the inequality of arithmetic and geometric means, \(E_{\mathrm{tol}}\ge2\sqrt{c_EC_Em_0r\log n}\). In the first case, the survival indicators are functions of the remaining independent switches, each read by at most \(r\) of them, and \cref{lem:readk} bounds the probability of a larger deviation by \(2\exp(-2E_{\mathrm{tol}}^2/(m_0r))\le2n^{-8c_EC_E}\). In the second case, the parities on the arcs of one forest are independent fair bits, since the map from switches to arc parities is onto on a forest; Hoeffding's inequality \eqref{eq:hoeffding} applied to each forest with deviation \(E_{\mathrm{tol}}/4\) gives a failure probability of at most \(8n^{-c_EC_E/2}\). Both are at most \(n^{-c-5}\) for large \(C_E\).
\end{proof}

\begin{lemma}[Surviving candidates]\label{lem:survival}
Let \(C_{\mathrm{rep}}\) be a sufficiently large constant and suppose that
\begin{equation}\label{eq:repair-threshold}
  |\Gamma_{\mathrm{out}}|\;\ge\;C_{\mathrm{rep}}\,|\Gamma_{\mathrm{act}}|^2\log n .
\end{equation}
With high probability, after the \(\ell_{\mathrm{act}}\) rounds:
\begin{enumerate}[label=\textup{(\alph*)},leftmargin=2em,itemsep=1pt,topsep=3pt]
\item every oriented blank edge has at least \(k_{\mathrm{out}}^2/(4k_{\mathrm{act}}^3)\) ready candidates;
\item every vertex lies, in any one auxiliary position, in at most \(5\eps_{\mathrm{wit}}k_{\mathrm{out}}^2/k_{\mathrm{act}}^3\) ready candidates over all blank edges;
\item for every blank edge, auxiliary position and vertex, at most \(k^{\mathrm{fix}}=2k_{\mathrm{out}}/k_{\mathrm{act}}+2^{a_E}C_{\mathrm{fix}}\log n\) ready candidates of that edge have this vertex in this position, for a constant \(C_{\mathrm{fix}}\).
\end{enumerate}
\end{lemma}

\begin{proof}
Apply \cref{lem:bitround} to every count in every round; the union bound covers the polynomially many counts. Write \(k_j=\ell_{\mathrm{act}}-1-j\), so that \(2^{-j}=2^{k_j+1}/k_{\mathrm{act}}\).

\emph{Row counts and single colors.} Counts (C2) and (C3) start with at most \(k_{\mathrm{out}}\) items and have read multiplicity at most four, after conditioning on the fixed end of the monitored pair: the injective vertices of different items are distinct, a switch moves the nominations of at most two vertices, and only the last row of \cref{tab:fixed} has two varying ends. Each round gives \(m_{j+1}\le(\frac12+c_E(k_j+2)^{-2})m_j+4C_E\log n\,(k_j+2)^{a_E}\). Since \(\prod_j(1+2c_E(k_j+2)^{-2})\le2\) and the additive terms decay geometrically,
\[
  m_j\;\le\;k^{\mathrm{fix}}_j\;=\;2^{1-j}k_{\mathrm{out}}+C_{\mathrm{fix}}\log n\,(k_j+3)^{a_E}
\]
for a constant \(C_{\mathrm{fix}}\). At the end \(k_j=-1\), and the first three rows of \cref{tab:fixed} give (c).

\emph{Read multiplicities and discards.} Condition on the switches of \(x\) and \(y\) for (C1), and on that of the fixed vertex for (C4). Every other switch moves the nominations of at most two vertices, and a vertex in any position, together with \(xy\) or with the fixed vertex, specifies a row of \cref{tab:fixed}; so every switch affects at most \(r_j=12k^{\mathrm{fix}}_j\) items. The distinctness test discards at most \(C_{\mathrm{dsc}}k^{\mathrm{fix}}_j\) candidates of \(xy\): a switch shared with \(x\) or \(y\) involves at most one other vertex, in one of four positions; for \(u\) sharing a switch with \(v,w\) or \(w'\), at most \(k^{\mathrm{fix}}_j\) colors \(a\) survive by (C3), and then \(v,w,w'\) vary injectively with \(b\); for \(w'\) sharing a switch with \(v\) or \(w\), at most \(k^{\mathrm{fix}}_j\) colors \(b\) survive by (C3), and then \(w'\) varies injectively with \(a\).

\emph{Enough candidates.} Every round gives \(m_{j+1}(xy)\ge(\frac18-c_E(k_j+2)^{-2})\,m_j(xy)-\frac18C_{\mathrm{dsc}}k^{\mathrm{fix}}_j-C_Er_j\log n\,(k_j+2)^{a_E}\). The product of the factors is at least \(\frac34\cdot8^{-\ell_{\mathrm{act}}}\), and an additive loss in round \(j\) is multiplied by at most \(8^{-k_j}\) afterwards. With \cref{lem:initial-cand},
\begin{align*}
  m_{\ell_{\mathrm{act}}}(xy)
  &\;\ge\;\frac34\cdot\frac{k_{\mathrm{out}}^2}{2k_{\mathrm{act}}^3}-\sum_{k\ge0}8^{-k}\bigl(C_{\mathrm{dsc}}+12C_E\log n\,(k+2)^{a_E}\bigr)\Bigl(\frac{2^{k+2}k_{\mathrm{out}}}{k_{\mathrm{act}}}+C_{\mathrm{fix}}\log n\,(k+3)^{a_E}\Bigr)\\
  &\;\ge\;\frac{3k_{\mathrm{out}}^2}{8k_{\mathrm{act}}^3}-C_{\mathrm{tot}}\Bigl(\frac{k_{\mathrm{out}}\log n}{k_{\mathrm{act}}}+\log^2n\Bigr)
  \;=\;\frac{k_{\mathrm{out}}^2}{k_{\mathrm{act}}^3}\Bigl(\frac38-C_{\mathrm{tot}}\frac{k_{\mathrm{act}}^2\log n}{k_{\mathrm{out}}}-C_{\mathrm{tot}}\frac{k_{\mathrm{act}}^3\log^2n}{k_{\mathrm{out}}^2}\Bigr)\\
  &\;\ge\;\frac{k_{\mathrm{out}}^2}{k_{\mathrm{act}}^3}\Bigl(\frac38-\frac{C_{\mathrm{tot}}}{C_{\mathrm{rep}}}-\frac{C_{\mathrm{tot}}}{C_{\mathrm{rep}}^2}\Bigr)\;\ge\;\frac{k_{\mathrm{out}}^2}{4k_{\mathrm{act}}^3},
\end{align*}
where the series converge because \(8^{-k}2^k\) and \(8^{-k}(k+3)^{2a_E}\) are summable, \(C_{\mathrm{tot}}\) depends only on the other constants, and the last two steps use \eqref{eq:repair-threshold} with \(C_{\mathrm{rep}}\ge16C_{\mathrm{tot}}\). This proves (a).

\emph{Few candidates per vertex.} For (C4), the same recursion with \(+\) signs and the initial bound \(2\eps_{\mathrm{wit}}k_{\mathrm{out}}^2\) of \cref{lem:initial-cand} gives at most \(4\eps_{\mathrm{wit}}k_{\mathrm{out}}^2/k_{\mathrm{act}}^3+C_{\mathrm{tot}}(k_{\mathrm{out}}\log n/k_{\mathrm{act}}+\log^2n)\le5\eps_{\mathrm{wit}}k_{\mathrm{out}}^2/k_{\mathrm{act}}^3\) for \(C_{\mathrm{rep}}\ge2C_{\mathrm{tot}}/\eps_{\mathrm{wit}}\). In position \(v\) or \(w\), a ready candidate through the fixed vertex is counted by both counts of (C5). The colors \(a\) for fixed \(xy\) and \(b\) start with at most \(k_{\mathrm{out}}\) items, survive at rate \(\frac14\) with read multiplicity four after conditioning on \(x\) and \(w\), and end with at most \(2k_{\mathrm{out}}/k_{\mathrm{act}}^2+C\log n\). The colors \(b\) start with at most \(\eps_{\mathrm{wit}}k_{\mathrm{out}}\) items by \eqref{eq:wit-density}. For a fixed \(v\), condition on its switch; \(y=\nu_b(v)\) varies injectively. For a fixed \(w\), the vertex \(y\) varies injectively with \(b\) but \(v\) may repeat; orienting every item from the switch of \(y\) to that of \(v\) gives a digraph of outdegree at most two without loops, which splits into two functional graphs, and removing one arc from each cycle leaves forests and a matching, at most four forests in total. Either way they end with at most \(2\eps_{\mathrm{wit}}k_{\mathrm{out}}/k_{\mathrm{act}}+C\log n\). Multiplying the two final bounds and using \eqref{eq:repair-threshold} gives (b).
\end{proof}

Inequality \eqref{eq:repair-threshold} is where the degree cutoff \(\Delta_0=\Ccut\log^9n\) comes from. We have \(k_{\mathrm{act}}\le2(\dres+1)\le4\dstop2+2\le5C_{\mathrm{stop}}\log^4n\) and \(k_{\mathrm{out}}=\Delta+1-k_{\mathrm{act}}\ge\Delta/2\). Hence, whenever \(\Delta\ge\Delta_0=\Ccut\log^9n\) with \(\Ccut\ge50\,C_{\mathrm{rep}}C_{\mathrm{stop}}^2\),
\begin{equation}\label{eq:delta-zero}
  C_{\mathrm{rep}}\,|\Gamma_{\mathrm{act}}|^2\log n\;\le\;25\,C_{\mathrm{rep}}C_{\mathrm{stop}}^2\log^9n\;\le\;\frac{\Ccut\log^9n}2\;\le\;\frac{\Delta}2\;\le\;|\Gamma_{\mathrm{out}}| .
\end{equation}

\begin{lemma}[Disjoint gadgets]\label{lem:disjoint}
Assume the conclusions of \cref{lem:survival}, and trim every list of ready candidates to the minimum list size \(k_{\mathrm{lst}}\ge k_{\mathrm{out}}^2/(4k_{\mathrm{act}}^3)\). Every candidate shares an auxiliary vertex with at most \(k_{\mathrm{lst}}/256\) candidates of other blank edges, and with at most \(16k^{\mathrm{fix}}\) candidates of any one other blank edge. With high probability, \cref{lem:mt} selects one candidate per blank edge with pairwise disjoint auxiliary vertices, in \(O(\log^3n)\) depth.
\end{lemma}

\begin{proof}
A candidate has four auxiliary vertices, each of which lies in at most \(5\eps_{\mathrm{wit}}k_{\mathrm{out}}^2/k_{\mathrm{act}}^3\) candidates in each of four positions by \cref{lem:survival}(b). As \(\eps_{\mathrm{wit}}=2^{-17}\),
\[
  16\cdot5\eps_{\mathrm{wit}}\frac{k_{\mathrm{out}}^2}{k_{\mathrm{act}}^3}\;\le\;320\,\eps_{\mathrm{wit}}\,k_{\mathrm{lst}}\;\le\;\frac{k_{\mathrm{lst}}}{256} .
\]
The bound for one other blank edge follows from \cref{lem:survival}(c). Choose one candidate per blank edge uniformly at random. For two conflicting candidates of different blank edges, the event that both are chosen has probability \(k_{\mathrm{lst}}^{-2}\) and shares variables with at most \(2k_{\mathrm{lst}}\cdot k_{\mathrm{lst}}/256\) other such events, so \cref{lem:mt} applies with \(d_{\mathrm{dep}}\le k_{\mathrm{lst}}^2/128\). It needs \(O(\log n)\) rounds, each with a maximal independent set in \(O(\log^2n)\) depth.
\end{proof}

\begin{theorem}[Repair]\label{thm:repair}
Assume the conclusions of \cref{thm:extraction,thm:residual}, and \(\Delta\ge\Delta_0\). With high probability, a randomized CREW PRAM colors every edge of \(\Mwit\) in \(O(\log^3n)\) depth, recoloring only edges between uncontracted vertices apart from Kempe exchanges of active colors.
\end{theorem}

\begin{proof}
By \eqref{eq:delta-zero} and \cref{lem:survival,lem:disjoint}, after the \(\ell_{\mathrm{act}}=O(\log\log n)\) bit rounds the selected gadgets are ready and pairwise disjoint, and they avoid the endpoints of the other blank edges. Each gadget recolors only edges among its six vertices, so all of them run in parallel and color \(\Mwit\). A bit round takes \(O(\log n)\) depth for the two-color components (Section~\ref{sec:model}) and the switches, and the selection \(O(\log^3n)\).
\end{proof}

\subsection{Coloring the contracted sets and the randomized algorithm}\label{sec:assembly}

Extraction, the residual coloring and the repair color the quotient \(\Gq\), and \cref{cor:boundary} then colors the interior of every contracted set. Together they color every graph of maximum degree above \(\Delta_0\); graphs of smaller maximum degree are handled by \cref{lem:low-degree}.

\begin{theorem}[Randomized intermediate-degree coloring]\label{thm:intermediate}
Let \(\Delta>\Delta_0=\Ccut\log^9n\). With high probability, a randomized CREW PRAM, using \cref{lem:mvv} for its matching computations, computes a proper \((\Delta+1)\)-edge coloring of \(G\) in polynomial work and \(O(\log^{12}n)\) depth. Every returned coloring is verified.
\end{theorem}

\begin{proof}
We proceed in seven steps.
\begin{enumerate}[label=\arabic*.,leftmargin=2em,itemsep=2pt,topsep=3pt]
\item Embed \(G\) in the simple \(\Delta\)-regular graph \(\Greg\) on \(4n\) vertices (\cref{lem:regular}).
\item Contract the odd sets of \cref{lem:contraction}, choose the matchings and the reserve of \cref{sec:walks}, build the tables and pre-clear (\cref{lem:tables,lem:preclear}).
\item Extract \(\Delta-\dres\) colors (\cref{thm:extraction}).
\item Color \(\Hres\) with \(\Gamma_{\mathrm{res}}\) (\cref{thm:residual}).
\item Color \(\Mwit\) (\cref{thm:repair}). Now \(\Gq\) is properly colored, and every contracted vertex \(\hat u\) has distinct colors on its \(|\partial U|\) edges, which are the boundary edges of its set \(U\) in \(\Greg\).
\item For every contracted set \(U\) in parallel, let \(\Gamma_v^{\mathrm{forb}}\) be the colors of the boundary edges at \(v\in U\). These sets are pairwise disjoint, \(d_{\Greg[U]}(v)+|\Gamma_v^{\mathrm{forb}}|=\Delta\), \(\sum_v|\Gamma_v^{\mathrm{forb}}|=|\partial U|\le(1-\dcut)\Delta\) and \(|U|\le C_{\mathrm{ord}}\Delta\), so \cref{cor:boundary} (proved in Section~\ref{sec:dense}) with \(\delta=\dcut\) colors \(\Greg[U]\) avoiding them; this requires \(\Delta\ge C_{\mathrm{hub}}\log^2n\), which holds since \(\Delta>\Delta_0\).
\item Restrict the coloring of \(\Greg\) to \(G\) and verify it.
\end{enumerate}
Every step succeeds with high probability, and a union bound over the polynomially many random choices gives success probability at least \(1-n^{-c}\); a failed verification is reported. By \cref{lem:regular,lem:contraction,lem:reserve,lem:tables}, \cref{thm:extraction,thm:residual,thm:repair} and \cref{cor:boundary}, the seven steps take depth
\begin{align*}
  &O(\log n)+O(\log^3n)+O(\log^{12}n)+O(\log^{10}n\log^2\log n)\\
  &\qquad+O(\log^3n)+O(\log^3n\log\Delta)+O(\log n)\;=\;O(\log^{12}n).
\end{align*}
\end{proof}

\section{Batch vertex insertion for contracted interiors}\label{sec:dense}

The interior of a contracted odd set \(U\) is dense: it has \(O(\Delta)\) vertices and maximum degree at most \(\Delta\). Its boundary edges already carry distinct colors, which the coloring of the interior must avoid. We color such an interior by growing a partial coloring, inserting a large batch of new vertices into the colored subgraph in parallel. The edges inside the batch are easy, since the batch is sparse and can use half the palette. The difficulty lies with the edges from the old vertices to a new vertex \(x\): each old endpoint can reserve several of its missing colors, disjointly for its different requests, but all the requests at \(x\) might have reserved essentially the same few colors, in which case they cannot receive distinct ones. To break such correlations we randomize the old coloring by Kempe exchanges, which keep it proper and transport the reservations, and then show that Hall's condition holds at every new vertex. \Cref{lem:mixing,lem:batch} carry out one insertion step, \cref{lem:hub} inserts all vertices of a graph whose exterior is a single hub of bounded degree, and \cref{cor:boundary} derives the completion with prescribed boundary colors that \cref{sec:assembly} uses. Throughout this section we identify the palette with \(\Gamma=\mathbb{Z}_q\), where \(q=\Delta+1\), and the reservation count is
\[
  \Kmix=\lceil C_{\mathrm{mix}}\log n\rceil ,
\]
for a constant \(C_{\mathrm{mix}}\) that depends on the failure exponent.

The randomization uses reflections of the cyclic palette. Round \(i\) pairs every color \(a\) with its mirror image \(\pi_i(a)=2^{i-1}-1-a\pmod q\) and flips a fair coin on every two-color component, so every reserved color moves to its mirror image with probability \(1/2\). Composing the reflections of two consecutive rounds gives the shift \(\pi_i(\pi_{i+1}(a))=a-2^{i-1}\). The rounds therefore apply a random binary expansion of a shift modulo \(q\), which spreads every reserved color almost uniformly over the palette, while each coin touches at most two reservations.

\begin{lemma}[Reflection-pair mixing]\label{lem:mixing}
Let \(H_{\mathrm{ext}}\) be a loopless multigraph with a proper coloring from \(\Gamma=\mathbb{Z}_q\), \(q\ge2\), and let \(k_{\mathrm{ref}}=\lceil\log q\rceil+2\). For \(i=1,\dots,k_{\mathrm{ref}}\) let \(\pi_i(a)=2^{i-1}-1-a\pmod q\). Round \(i\) pairs every color \(a\) with \(\pi_i(a)\) and, for every such pair with \(a\ne\pi_i(a)\) and every component of its two-color subgraph, including isolated vertices, interchanges the two colors on the component with probability \(1/2\), independently. A \emph{slot} is a pair \((v,a)\) with \(a\) missing at \(v\); an interchange on the component of \(v\) moves it to \((v,\pi_i(a))\).
\begin{enumerate}[label=\textup{(\alph*)},leftmargin=2em,itemsep=1pt,topsep=3pt]
\item The final color of a slot that starts at color \(a\) has a distribution \(p_{\mathrm{mix}}(a,\cdot)\) that does not depend on the coloring, and \(p_{\mathrm{mix}}(a,a')\ge1/(2q)\) for all \(a,a'\in\Gamma\).
\item Distinct slots at a vertex stay distinct. Let \((v_1,a_1),\dots,(v_r,a_r)\) be pairwise distinct slots with final colors \(a_1^{\mathrm{fin}},\dots,a_r^{\mathrm{fin}}\), and let \(\Gamma^{\mathrm{tgt}}_1,\dots,\Gamma^{\mathrm{tgt}}_r\subseteq\Gamma\). With \(p_{\mathrm{mix}}(a,\Gamma')=\sum_{a'\in\Gamma'}p_{\mathrm{mix}}(a,a')\),
\[
  \Pr\bigl[\forall\ell\in[r]:\ a_\ell^{\mathrm{fin}}\in\Gamma^{\mathrm{tgt}}_\ell\bigr]\;\le\;\prod_{\ell=1}^r p_{\mathrm{mix}}(a_\ell,\Gamma^{\mathrm{tgt}}_\ell)^{1/2}.
\]
\end{enumerate}
Each round takes \(O(\log n)\) depth.
\end{lemma}

\begin{proof}
A slot whose color \(a\) is not fixed by \(\pi_i\) moves to \(\pi_i(a)\) with probability exactly \(1/2\), whatever the coloring, because its component flips a fair coin; distinct slots at a vertex stay distinct because each round permutes the colors missing at the vertex.

(a) Let \(\mu_i\) be the distribution of the slot's color after round \(i\), so \(\mu_{i}(a')=\frac12(\mu_{i-1}(a')+\mu_{i-1}(\pi_i(a')))\), including at fixed points. The distribution \(\mu_1\) is invariant under \(\pi_1\). If \(\mu_{i}\) is invariant under \(\pi_{i}\), then \(\mu_{i+1}\) is invariant under \(\pi_{i+1}\), and since \(\pi_{i}(\pi_{i+1}(a'))=a'-2^{i-1}\),
\[
  \mu_{i+1}(a')=\tfrac12\bigl(\mu_{i}(a')+\mu_{i}(\pi_{i}(\pi_{i+1}(a')))\bigr)=\tfrac12\bigl(\mu_{i}(a')+\mu_{i}(a'-2^{i-1})\bigr).
\]
Thus \(\mu_{k_{\mathrm{ref}}}\) is \(\mu_1\) convolved with the uniform distribution on \(\{0,1,\dots,2^{k_{\mathrm{ref}}-1}-1\}\) modulo \(q\). Since \(2^{k_{\mathrm{ref}}-1}\ge2q\), every residue occurs at least \(\lfloor2^{k_{\mathrm{ref}}-1}/q\rfloor\ge2^{k_{\mathrm{ref}}-1}/(2q)\) times, so every color has probability at least \(1/(2q)\).

(b) Let \(p^{(i)}_{\mathrm{mix}}(a,\cdot)\) be the distribution of the final color of a slot that has color \(a\) after round \(i\), so \(p^{(0)}_{\mathrm{mix}}=p_{\mathrm{mix}}\) and \(p^{(i-1)}_{\mathrm{mix}}(a,\cdot)=\frac12\bigl(p^{(i)}_{\mathrm{mix}}(a,\cdot)+p^{(i)}_{\mathrm{mix}}(\pi_i(a),\cdot)\bigr)\). Let \(a_\ell^{(i)}\) be the color of slot \(\ell\) after round \(i\), and consider
\[
  \Phi_i=\prod_{\ell=1}^r p^{(i)}_{\mathrm{mix}}\bigl(a_\ell^{(i)},\Gamma^{\mathrm{tgt}}_\ell\bigr)^{1/2}.
\]
Then \(\Phi_0\) is the claimed bound and \(\Phi_{k_{\mathrm{ref}}}\) is the indicator of the event. Condition on the first \(i-1\) rounds. Within a pair \(\{a,\pi_i(a)\}\), a path component carries at most one slot of the pair at each endpoint, an isolated vertex carries at most two, and a cycle carries none; so every coin of round \(i\) affects at most two factors of \(\Phi_i\), and distinct coins are independent. For a coin affecting two factors \(f_1^{1/2}\) and \(f_2^{1/2}\), the Cauchy--Schwarz inequality gives \(\mathbb{E}[f_1^{1/2}f_2^{1/2}]\le(\mathbb{E}f_1)^{1/2}(\mathbb{E}f_2)^{1/2}\), and each \(\mathbb{E}f_j\) is the corresponding factor of \(\Phi_{i-1}\) by the recursion above; a coin affecting one factor is handled by Jensen's inequality. Hence, conditional on the first \(i-1\) rounds, \(\mathbb{E}\Phi_i\le\Phi_{i-1}\), and the claim follows by induction. A round computes the components of all its pairs, which have maximum degree two, in \(O(\log n)\) depth (Section~\ref{sec:model}).
\end{proof}

We now insert one batch. The exterior \(X\) is the vertex set colored so far, and the batch \(S_{\mathrm{new}}\) is a set of new vertices. A \emph{request} is an edge between \(S_{\mathrm{new}}\) and \(X\), counted with multiplicity.

\begin{lemma}[Inserting one batch]\label{lem:batch}
Let \(H\) be a loopless multigraph of maximum degree at most \(\Delta\), and let \(X\) and \(S_{\mathrm{new}}\) be disjoint vertex sets such that \(H[X]\) is properly colored from \(\Gamma\), \(H[S_{\mathrm{new}}]\) is simple with maximum degree at most \(q/32\), and every \(y\in X\) misses at least \(\Kmix\,|E_H(y,S_{\mathrm{new}})|\) colors. Then a randomized CREW PRAM extends the coloring, after Kempe interchanges inside \(H[X]\), to a proper coloring of \(H[X\cup S_{\mathrm{new}}]\) from \(\Gamma\) with high probability, in \(O(\log^2n)\) depth.
\end{lemma}

\begin{proof}
\emph{Internal edges.} We color \(H[S_{\mathrm{new}}]\) with the colors \(\{0,\dots,\lfloor q/2\rfloor-1\}\). In each round, every uncolored internal edge picks a color uniformly from the largest power-of-two prefix of its list of colors in this half that are missing at both its endpoints among the internal edges colored so far, and keeps it unless an adjacent uncolored edge picked the same color. The list has at least \(q/2-1-q/16\ge q/4\) colors, so the prefix has at least \(q/8\), and at most \(q/16\) adjacent edges each pick a given color with probability at most \(8/q\); hence an edge keeps its color with probability at least \(1/2\), conditional on the past. After \(O(\log n)\) rounds, each taking \(O(\log n)\) depth, all internal edges are colored with high probability. Let \(\Gamma_x^{\mathrm{in}}\) be the set of internal colors at \(x\in S_{\mathrm{new}}\). The \(k_x=q-|\Gamma_x^{\mathrm{in}}|\ge q/2\) other colors are \emph{admissible} at \(x\), and \(x\) has at most \(\Delta-|\Gamma_x^{\mathrm{in}}|=k_x-1\) requests.

\emph{Reservations and mixing.} At every \(y\in X\), give each request at \(y\) its own set of \(\Kmix\) colors missing at \(y\), disjoint from those of the other requests at \(y\); these \(\Kmix\) pairs \((y,\cdot)\) are the request's slots. Apply \cref{lem:mixing} to \(H[X]\), transporting all slots. The admissible colors at the new vertices do not change.

\emph{Hall's condition.} Fix \(x\in S_{\mathrm{new}}\), and join each request at \(x\) to the admissible colors at which its slots end. If Hall's condition fails, some set \(F'\) of \(r\ge1\) requests at \(x\) has fewer than \(r\) admissible neighbors, so all \(\Kmix r\) slots of these requests avoid a set \(\Gamma'\) of \(t=k_x-r+1\ge2\) admissible colors; call this event \(\mathsf{Fail}_x(F',\Gamma')\). By \cref{lem:mixing}(a), \(p_{\mathrm{mix}}(a,\Gamma\setminus\Gamma')\le1-t/(2q)\) for every color \(a\), so \cref{lem:mixing}(b) gives
\[
  \Pr\bigl[\mathsf{Fail}_x(F',\Gamma')\bigr]\;\le\;\Bigl(1-\frac{t}{2q}\Bigr)^{\Kmix r/2}\;\le\;\exp\Bigl(-\frac{\Kmix\,r\,t}{4q}\Bigr).
\]
If \(r\le k_x/2\), then \(t\ge q/4\) and there are at most \(q^{2r}\) choices of \((F',\Gamma')\); if \(r>k_x/2\), then \(r\ge q/4\) and there are at most \(q^{2t}\) choices. Hence, as soon as \(q^2e^{-\Kmix/16}\le1/2\),
\[
  \Pr\bigl[\exists F',\Gamma':\ \mathsf{Fail}_x(F',\Gamma')\bigr]\;\le\;\sum_{r\ge1}q^{2r}e^{-\Kmix r/16}+\sum_{t\ge1}q^{2t}e^{-\Kmix t/16}\;\le\;4q^2e^{-\Kmix/16},
\]
which is polynomially small for a sufficiently large constant \(C_{\mathrm{mix}}\). A union bound over \(x\) shows that Hall's condition holds at every new vertex with high probability.

\emph{Assignment.} For every \(x\) in parallel, add \(k_x-r_x\) dummy requests adjacent to all admissible colors, where \(r_x\) is the number of requests at \(x\). By Hall's condition (\cref{lem:hall}) the resulting balanced bipartite graph has a perfect matching, which \cref{lem:mvv} finds with \(O(\log n)\) parallel trials, with high probability. Every request receives its matched color. At \(x\), these colors are distinct and admissible. At an old endpoint \(y\), each is the final color of one of the request's slots, hence missing at \(y\), and the slots of different requests at \(y\) are distinct. So the extension is proper. The depth is \(O(\log^2n)\) for the internal edges, the mixing and the matchings.
\end{proof}

\paragraph{Bounded-boundary completion.} The edges leaving a contracted odd set \(U\) have already received distinct colors, which they must keep. We replace the exterior by a single hub \(z\) with one spoke for each boundary edge, and call the resulting multigraph \(G_U^+\). In \(G_U^+\) the hub is a vertex of degree at most \((1-\delta)\Delta\) whose spokes may be parallel, while the graph away from it is simple, has \(O(\Delta)\) vertices, and has maximum degree at most \(\Delta\). We insert the vertices of \(U\) by \cref{lem:batch} in random batches, each a small fraction of the vertices not yet inserted. An old vertex of nearly full degree then still has many uncolored edges to later batches, and hence many missing colors to reserve. Two points need care. A vertex with many parallel spokes would request too many colors at the hub in one batch, so such \emph{heavy} vertices are colored first, together with the hub. And the last few vertices, too few for concentration, are inserted one at a time by \cref{lem:single} (proved in Appendix~\ref{app:local}), whose hypothesis at the hub follows from the bound on their multiplicity.

\begin{lemma}[Bounded-boundary completion]\label{lem:hub}
Fix \(\delta\in(0,1)\) and \(C_{\mathrm{ord}}\ge1\). Let \(G_U^+\) be a loopless multigraph on \(U\cup\{z\}\) such that \(G_U^+-z\) is simple, \(|U|\le C_{\mathrm{ord}}\Delta\), every vertex has degree at most \(\Delta\), and \(d(z)\le(1-\delta)\Delta\). If \(\Delta\ge C_{\mathrm{hub}}\log^2n\) for a sufficiently large constant \(C_{\mathrm{hub}}\), which may depend on \(\delta\) and \(C_{\mathrm{ord}}\), then a randomized CREW PRAM computes a proper coloring of \(G_U^+\) from \(\Gamma=\mathbb{Z}_{\Delta+1}\) with high probability, in \(O(\log^3n\log\Delta)\) depth.
\end{lemma}

\begin{proof}
Put \(d_{\mathrm{seed}}=\delta\Delta/(C_{\mathrm{seed}}\Kmix\log n)\) for a large absolute constant \(C_{\mathrm{seed}}\), and call \(v\in U\) \emph{heavy} if \(\mult(v,z)>d_{\mathrm{seed}}\) and \emph{light} otherwise. Since \(\sum_v\mult(v,z)=d(z)\le\Delta\), there are at most \(k_{\mathrm{hvy}}\le C_{\mathrm{seed}}\Kmix\log n/\delta=O(\log^2n)\) heavy vertices.

\emph{Seeding.} Give the spokes between \(z\) and the heavy vertices distinct colors, at most \((1-\delta)\Delta\) of them. Index the heavy vertices by \(\mathbb{Z}_{k_{\mathrm{hvy}}}\) and color an edge between heavy vertices \(i\) and \(i'\) with \(i+i'\bmod k_{\mathrm{hvy}}\), taken from a block of \(k_{\mathrm{hvy}}\) further colors; at a heavy vertex, distinct neighbors give distinct sums. This needs at most \((1-\delta)\Delta+k_{\mathrm{hvy}}\le q\) colors once \(C_{\mathrm{hub}}\) is large. The exterior starts as \(X_0=\{z\}\cup\{\text{heavy vertices}\}\).

\emph{Schedule.} Let \(p_{\mathrm{ins}}\in[\delta/(128\Kmix),\delta/(64\Kmix)]\) be dyadic, put \(p_j=(1-p_{\mathrm{ins}})^j\), and let \(j_{\mathrm{stop}}\) be the least \(j\ge0\) with \(p_j\Delta<C_{\mathrm{term}}\Kmix\log n\), for a sufficiently large constant \(C_{\mathrm{term}}\) that may depend on \(\delta\) and \(C_{\mathrm{ord}}\); thus \(j_{\mathrm{stop}}\le\ln\Delta/p_{\mathrm{ins}}+1=O(\log n\log\Delta/\delta)\). Every light vertex independently receives the index \(j<j_{\mathrm{stop}}\) with probability \(p_{\mathrm{ins}}p_j\), and the index \(j_{\mathrm{stop}}\) with probability \(p_{j_{\mathrm{stop}}}\). Let \(S_j\) be the set of light vertices with index \(j\), and \(S_{\ge j}\) the set of those with index at least \(j\); thus each light vertex lies in \(S_{\ge j}\) with probability \(p_j\), independently. With high probability, for every \(j<j_{\mathrm{stop}}\):
\begin{enumerate}[label=\textup{(H\arabic*)},leftmargin=2.6em,itemsep=1pt,topsep=3pt]
\item every \(y\in U\) has \(|N(y)\cap S_j|\le2p_{\mathrm{ins}}p_j\Delta\);
\item every \(y\in U\) with \(d(y)>\Delta-\delta\Delta/2\) has \(|N(y)\cap S_{\ge j}|\ge p_j\delta\Delta/8\);
\item \(\sum_{v\in S_j}\mult(v,z)\le\delta\Delta/\Kmix\);
\end{enumerate}
and \(|S_{\ge j_{\mathrm{stop}}}|=O(\Kmix\log n)\). For (H1), the mean of \(|N(y)\cap S_j|\) is at most \(p_{\mathrm{ins}}p_j\Delta\), and \(p_{\mathrm{ins}}p_j\Delta\ge(\delta C_{\mathrm{term}}/128)\log n\) for \(j<j_{\mathrm{stop}}\), so the Chernoff bound \eqref{eq:chernoff} applies with \(\eps=1\). For (H2), such a \(y\) has \(d(y)-\mult(y,z)\ge\Delta-\delta\Delta/2-(1-\delta)\Delta=\delta\Delta/2\) neighbors in \(U\), of which at least \(\delta\Delta/4\) are light once \(C_{\mathrm{hub}}\) is large, so the mean is at least \(p_j\delta\Delta/4\). For (H3), the summands \(\mult(v,z)\mathbf 1[v\in S_j]\) lie in \([0,d_{\mathrm{seed}}]\), and after division by \(d_{\mathrm{seed}}\) their sum has mean at most \(p_{\mathrm{ins}}\Delta/d_{\mathrm{seed}}\le C_{\mathrm{seed}}\log n/64\), while the threshold is \(C_{\mathrm{seed}}\log n\); the Chernoff bound \eqref{eq:chernoff} applies with \(\eps=63\). The last bound holds because the mean of \(|S_{\ge j_{\mathrm{stop}}}|\) is less than \(|U|\,C_{\mathrm{term}}\Kmix\log n/\Delta\le C_{\mathrm{ord}}C_{\mathrm{term}}\Kmix\log n\).

\emph{Batches.} Insert \(S_0,\dots,S_{j_{\mathrm{stop}}-1}\) in order by \cref{lem:batch}, where batch \(j\) has the exterior \(X=X_0\cup S_0\cup\dots\cup S_{j-1}\) and \(S_{\mathrm{new}}=S_j\). The batch is simple with maximum degree at most \(2p_{\mathrm{ins}}\Delta\le q/32\). The hub misses at least \(q-d(z)\ge\delta\Delta\) colors and receives at most \(\delta\Delta/\Kmix\) requests by (H3). An old vertex \(y\in U\) has at most \(2p_{\mathrm{ins}}p_j\Delta\) requests and \(2\Kmix p_{\mathrm{ins}}\le\delta/32\); it misses at least \(\delta\Delta/2\) colors if \(d(y)\le\Delta-\delta\Delta/2\); otherwise its edges to \(S_{\ge j}\) are still uncolored, so it misses at least \(p_j\delta\Delta/8\) colors by (H2). So all reservations fit.

\emph{Final vertices.} Insert the vertices of \(S_{\ge j_{\mathrm{stop}}}\) one at a time by \cref{lem:single} at the new vertex \(x\), with \(q=\Delta+1\). Its neighbors in \(U\) are simple with degree at most \(\Delta<q\). At the hub, \(\mult(x,z)\le d_{\mathrm{seed}}\le\delta\Delta/4\), so \(d(z)+\mult(x,z)\le(1-3\delta/4)\Delta<q\).

The seeding takes \(O(\log n)\) depth, the \(O(\Kmix\log\Delta/\delta)=O(\log n\log\Delta)\) batches take \(O(\log^2n)\) each, and the \(O(\log^2n)\) final insertions take \(O(\log n\log\Delta)\) each, for a total of \(O(\log^3n\log\Delta)\).
\end{proof}

The interior is then recolored so that the boundary edges keep their colors.

\begin{corollary}[Prescribed boundary colors]\label{cor:boundary}
Let \(U\subseteq V(\Greg)\) satisfy \(|U|\le C_{\mathrm{ord}}\Delta\), and let every \(v\in U\) carry a set \(\Gamma_v^{\mathrm{forb}}\subseteq\Gamma\), pairwise disjoint over \(U\), with \(d_{\Greg[U]}(v)+|\Gamma_v^{\mathrm{forb}}|=\Delta\) and \(\sum_{v\in U}|\Gamma_v^{\mathrm{forb}}|\le(1-\delta)\Delta\). If \(\Delta\ge C_{\mathrm{hub}}\log^2n\), with \(C_{\mathrm{hub}}\) as in \cref{lem:hub} (depending on \(\delta\) and \(C_{\mathrm{ord}}\)), then with high probability a randomized CREW PRAM properly colors \(\Greg[U]\) from \(\Gamma\) in \(O(\log^3n\log\Delta)\) depth, so that no edge at \(v\) receives a color in \(\Gamma_v^{\mathrm{forb}}\).
\end{corollary}

\begin{proof}
Form \(G_U^+\) by adding a hub \(z\) and, for every \(v\in U\) and every \(a\in\Gamma_v^{\mathrm{forb}}\), a spoke \(vz\) labeled \(a\). Then \(G_U^+\) satisfies the hypotheses of \cref{lem:hub}: every vertex of \(U\) has degree \(\Delta\), and \(d(z)\le(1-\delta)\Delta\). Color it by \cref{lem:hub}. The spoke colors are distinct at \(z\), and the labels are distinct because the sets \(\Gamma_v^{\mathrm{forb}}\) are disjoint, so mapping each spoke's color to its label is a bijection between two subsets of \(\Gamma\) of equal size; extend it to a permutation of \(\Gamma\) and apply it to the coloring. At \(v\), the spokes now carry exactly the colors of \(\Gamma_v^{\mathrm{forb}}\), so the edges of \(\Greg[U]\) at \(v\) avoid them. Deleting \(z\) gives the claim.
\end{proof}

\section{Derandomization and the proof of Theorem~\ref*{thm:oracles}}\label{sec:derandomize}

This section proves \cref{thm:oracles} and \cref{cor:classes}. The randomized algorithm of Sections~\ref{sec:quotient}--\ref{sec:dense}, with the star rotations of Appendix~\ref{app:local}, uses randomness in four ways: independent choices tested by counters, sampling tested by matrices, uniform choices from the class ensembles, and Kempe switches tested by bounded-arity predicates. Its matching routines are randomized weighted perfect matchings: unweighted ones for the factors of the splits and for the bipartite matchings of \cref{sec:residual,sec:dense}, and weighted ones on the proxy-clique graphs of \cref{lem:cc-rnc} for the maximum-weight complete classes. We replace every random choice by an explicit construction, using only the tools of Section~\ref{sec:prelim}, and leave the matching routines as \(\WPM\) calls; \cref{tab:derand} lists the steps one by one.

Independent choices tested by counters are made by \cref{lem:fooling}, with the failure probabilities of the randomized proofs as the expected values of the tests; this covers the batch schedules, the internal colorings of a batch, the reserve, the choices of \cref{sec:residual} and the sampling of the tables. The other three kinds of randomness need the following lemmas.

\paragraph{Matrix tests.} Sampling tested by matrices is replaced by a walk on a grid. Every coordinate starts at its target probability and moves by a small step in a direction chosen from an explicit list; a potential built from matrix exponentials, as in the proof of the matrix Chernoff bound, certifies that some direction in the list does not increase it.

\begin{lemma}[Simultaneous rounding]\label{lem:rounding}
Let \(p\in(0,1)\) be dyadic, let \(0<\gamma\le1\), and let \(s\ge C_{\mathrm{rnd}}\log^2n/\gamma^2\) for a sufficiently large constant \(C_{\mathrm{rnd}}\). Suppose that polynomially many tests are given on a common set of \(N_c\) coordinates. A \emph{matrix test} consists of symmetric matrices \(A_i\) of polynomial order with positive semidefinite majorants \(\bar A_i\) such that \(-\bar A_i\preceq A_i\preceq\bar A_i\) and \(A_i^2\preceq s^{-1}\bar A_i\) for every \(i\), and \(\sum_i\bar A_i\preceq I\); a \emph{scalar test} consists of reals \(a_i\) with \(\sum_ia_i^2\le1/s\). Entries are rationals of polynomial bit length, except that a matrix test may be given as \(L^{-1/2}A'_iL^{-1/2}\) with rational \(A'_i\) and a rational positive definite \(L\). Let \(\delta_{\mathrm{st}}\) be the largest power of two that is at most \(\gamma/(4C_\lambda\log n)\) and divides \(p\), for a constant \(C_\lambda\). A deterministic CREW PRAM finds \(x\in\{0,1\}^{N_c}\) with
\[
  \Bigl\|\sum_i(x_i-p)A_i\Bigr\|\;\le\;\gamma\quad\text{and}\quad\Bigl|\sum_i(x_i-p)a_i\Bigr|\;\le\;\gamma
\]
for every test, in \(T_{\mathrm{st}}=\lceil C_{\mathrm{st}}\delta_{\mathrm{st}}^{-2}\log n\rceil\) steps of \(O(\log^2n)\) depth each, after \(O(\log^2n)\) depth of preparation; here \(C_{\mathrm{st}}\) is a constant with \(4C_{\mathrm{st}}C_\lambda\le C_{\mathrm{rnd}}\). If every scalar test has \(\sum_i|a_i|\le1\), every step takes \(O(\log n\log\log n)\) depth.
\end{lemma}

\begin{proof}
\emph{The walk.} Start at \(x_i=p\). In every step, every \emph{active} coordinate, one strictly between \(0\) and \(1\), moves by \(\pm\delta_{\mathrm{st}}\); a coordinate that reaches \(0\) or \(1\) freezes. Since \(\delta_{\mathrm{st}}\) divides \(p\), all coordinates stay on the grid \(\delta_{\mathrm{st}}\mathbb{Z}\).

\emph{Directions.} Index the active coordinates by distinct binary strings, and let \(h_w(i)=(-1)^{\langle w,i\rangle}\) be the Walsh functions. Put \(\lambda=C_\lambda\log n/\gamma\), so that \(\lambda\delta_{\mathrm{st}}\le\frac14\). If some scalar test has \(\sum_i|a_i|>1\), choose signs \(\psi_i\) by \cref{lem:gg} with \(|\sum_i\lambda\delta_{\mathrm{st}} a_ih_w(i)\psi_i|\le1\) for every scalar test and every \(w\); this is possible because these forms have squared norm at most \((\lambda\delta_{\mathrm{st}})^2/s\) and \(s\) is large. Otherwise put \(\psi\equiv1\). The candidate directions are the vectors \(u^{(w,\pm)}\) with coordinates \(u^{(w,\pm)}_i=\pm h_w(i)\psi_i\), for all \(w\). For a uniformly random candidate \(u\), \(\mathbb{E}u_i=0\) and \(\mathbb{E}u_iu_{i'}=\mathbf 1[i=i']\). Hence, for a matrix test, the increment \(Y=\delta_{\mathrm{st}}\sum_iu_iA_i\) over the active coordinates has mean zero and norm at most \(\delta_{\mathrm{st}}\), because \(-\sum_i\bar A_i\preceq\sum_iu_iA_i\preceq\sum_i\bar A_i\), and its second moment satisfies
\[
  \mathbb{E}Y^2\;=\;\delta_{\mathrm{st}}^2\sum_iA_i^2\;\preceq\;\frac{\delta_{\mathrm{st}}^2}{s}\,I .
\] For a scalar test, \(|\lambda Y|\le1\), \(\mathbb{E}Y=0\) and \(\mathbb{E}Y^2\le\delta_{\mathrm{st}}^2/s\).

\emph{The potential.} Let \(v=\lambda^2\delta_{\mathrm{st}}^2/s\), let \(\mathcal{T}\) be the set of tests, and for each test let \(Z_t=\sum_i(x_i-p)A_i\) after \(t\) steps, or the corresponding scalar. Summing over the tests and both signs, let
\[
  \Psi_t\;=\;\sum_{\mathcal{T},\,\pm}e^{-\lambda\gamma+(T_{\mathrm{st}}-t)v}\operatorname{tr}e^{\pm\lambda Z_t}\;+\;\frac2{\delta_{\mathrm{st}}}\,(1-4\delta_{\mathrm{st}}^2)^{T_{\mathrm{st}}-t}\sum_ix_i(1-x_i).
\]
Since \(e^{U}\preceq I+U+U^2\) for \(\|U\|\le1\), we get \(\mathbb{E}e^{\pm\lambda Y}\preceq(1+v)I\preceq e^vI\), and the Golden--Thompson inequality \eqref{eq:golden-thompson} gives
\[
  \mathbb{E}\operatorname{tr}e^{\pm\lambda(Z_t+Y)}\;\le\;\operatorname{tr}\bigl(e^{\pm\lambda Z_t}\,\mathbb{E}e^{\pm\lambda Y}\bigr)\;\le\;e^{v}\operatorname{tr}e^{\pm\lambda Z_t} .
\]
An active coordinate \(x\) with direction \(u\) satisfies \(\mathbb{E}[(x+\delta_{\mathrm{st}} u)(1-x-\delta_{\mathrm{st}} u)]=x(1-x)-\delta_{\mathrm{st}}^2\le(1-4\delta_{\mathrm{st}}^2)x(1-x)\). So a uniformly random candidate does not increase \(\Psi\) in expectation, and we move along a candidate that minimizes \(\Psi_{t+1}\), computed to additive accuracy \(1/(8T_{\mathrm{st}})\).

\emph{Start and end.} Since \(T_{\mathrm{st}}v\le2C_{\mathrm{st}}\lambda^2\log n/s\) and \(s\ge C_{\mathrm{rnd}}\log^2n/\gamma^2\), we have \(T_{\mathrm{st}}v\le\lambda\gamma/2\), so the test terms start below \(n^{O(1)}e^{-\lambda\gamma/2}=n^{O(1)-C_\lambda/2}\le\frac18\), and the last term starts below \((N_c/(2\delta_{\mathrm{st}}))e^{-4C_{\mathrm{st}}\log n}\le\frac18\), for large \(C_\lambda\) and \(C_{\mathrm{st}}\). With the numerical errors, \(\Psi_{T_{\mathrm{st}}}<\frac12\). A violated test would contribute at least one at the end, and an active coordinate at least \(2(1-\delta_{\mathrm{st}})\ge1\), so every coordinate is \(0\) or \(1\) and every test holds.

\emph{Depth.} Compute \(L^{-1}\) once, from a determinant and an adjugate (Section~\ref{sec:model}); \(\operatorname{tr}e^{\pm\lambda L^{-1/2}SL^{-1/2}}=\operatorname{tr}e^{\pm\lambda L^{-1}S}\), since the matrices are similar. While \(\Psi<1\), every \(\|\lambda Z_t\|\) is \(O(\log n)\), so a Taylor polynomial of degree \(O(\log n)\) gives the traces to inverse-polynomial accuracy, and its powers come from \(O(\log\log n)\) rounds of products of polynomial-bit matrices, each in \(O(\log n)\) depth. All candidates are evaluated and compared in parallel. The signs \(\psi\) take \(O(\log^2n)\) depth by \cref{lem:gg}, and are not needed when the scalar tests have bounded absolute sums.
\end{proof}

\paragraph{Class choices.} In \cref{sec:batches}, the class of every low-degree block is a uniform member of its ensemble, and \cref{lem:leaf} controls the outcome by matrix Freedman. The same increment bounds make a potential of matrix exponentials a supermartingale, so choosing the members one block at a time, each minimizing the potential, gives the same conclusions.

\begin{lemma}[Deterministic class choices]\label{lem:det-choices}
In every leaf, process the low-degree blocks of each batch in order, and give each block the member of its ensemble that minimizes the potential \(\Psi_{\mathrm{lf}}\) defined in the proof. If every split of the leaf satisfies \cref{lem:split}, the conclusions of \cref{lem:leaf} hold deterministically.
\end{lemma}

\begin{proof}
Number the \(N_{\mathrm{cls}}=\lfloor d_{\mathrm{lf}}/2\rfloor\) classes of the leaf in processing order, and let \(Y^{(i)}\) be the matrix \(Y_d\) of \cref{lem:leaf} at the start of the current batch plus the increments \(Z_{i'}\) of its blocks processed so far. For every monitored Laplacian and sign, with \(\lambda=C_\lambda\log n/\eps_{\mathrm{lap},j}\) and \(v=16\lambda\eps_{\mathrm{ens},j}/d_{\mathrm{lf}}+2^{10}\lambda^2\dmin/d_{\mathrm{lf}}^2\), the potential \(\Psi_{\mathrm{lf}}\) contains the term
\[
  \exp\Bigl(-\frac{\lambda\eps_{\mathrm{lap},j}}2+(N_{\mathrm{cls}}-i)v\Bigr)\operatorname{tr}\exp\bigl(\pm\lambda(Y^{(i)}-I)\bigr).
\]
Every count of \cref{lem:leaf}(b) contributes the analogous scalar terms, with its tolerance in place of \(\eps_{\mathrm{lap},j}\) and the increment bounds of the proof of \cref{lem:leaf}. For every neighborhood \(U\), with \(y_U^{(i)}\) the number of its endpoints withheld so far, \(\lambda_{\mathrm w}=1/(360\dmin)\) and \(v_{\mathrm w}=7\lambda_{\mathrm w}\asep+126\lambda_{\mathrm w}^2\asep\dmin\), it contributes
\[
  \exp\Bigl(\lambda_{\mathrm w}\bigl(y_U^{(i)}-4\asep d_{\mathrm{lf}}\bigr)+(N_{\mathrm{cls}}-i)v_{\mathrm w}\Bigr);
\]
here \(\lambda_{\mathrm w}y_i\le\frac1{20}\) for every increment, so \(\mathbb{E}e^{\lambda_{\mathrm w}y_i}\le e^{v_{\mathrm w}}\) by the moments in that proof, and the initial value is at most \(\exp(-\frac14\lambda_{\mathrm w}\asep d_{\mathrm{lf}})\), which is polynomially small by \eqref{eq:leaf-degree}. By \eqref{eq:leaf-degree}, \(\lambda\|Z_i\|\le1\), so \eqref{eq:increments} and \(e^U\preceq I+U+U^2\) give \(\mathbb{E}e^{\pm\lambda Z_i}\preceq e^vI\) under a uniform choice from the ensemble. As in the proof of \cref{lem:rounding}, \eqref{eq:golden-thompson} shows that the expected potential does not increase, so a minimizing member does not increase it either. By \eqref{eq:leaf-degree}, \(N_{\mathrm{cls}}v\le\lambda\eps_{\mathrm{lap},j}/4\), so the initial potential is \(n^{O(1)-C_\lambda/4}\le\frac14\); and a deviation \(\|Y^{(i)}-I\|>\eps_{\mathrm{lap},j}/2\) would make the potential at least one. The scalar terms behave in the same way. The conditional bounds used here are those of the proof of \cref{lem:leaf}, which hold as long as the potential stays below one. Each choice evaluates the potentials of all members in parallel in \(O(\log n\log\log n)\) depth, using \(L(\mathcal{B}_{\mathrm{lf}})^{-1}\), computed once per leaf, as in \cref{lem:rounding}.
\end{proof}

\paragraph{Switches.} The Kempe switches of \cref{sec:repair} are tested by counts of predicates on at most six switches each. Such counts are not finite-state, but their moments are fooled by small-bias bits.

\begin{lemma}[Deterministic switches]\label{lem:det-switches}
Let \(a_E\) in \eqref{eq:tolerance} be a sufficiently large constant. In every bit round of \cref{sec:repair}, some member of the list of \cref{lem:small-bias} for the switches of the round, with bias \(\eps_{\mathrm{bias}}=n^{-8}\), keeps every monitored count within the tolerance \eqref{eq:tolerance}, and testing all members in parallel finds one in \(O(\log n)\) depth.
\end{lemma}

\begin{proof}
Fix a count of \(m_0\) tested items with survival rate \(\alpha\), read multiplicity \(r\), and \(k\) later rounds, and put \(S'=S-\alpha m_0\) for its number \(S\) of survivors. Under independent switches, the tail bound in the proof of \cref{lem:bitround} holds conditionally on the fixed switches, so integrating it gives \(\mathbb{E}S'^{t}\le(C_m\sqrt{m_0rt})^t\) for even \(t\) and an absolute constant \(C_m\). Every item is a predicate of at most six switches, so the Fourier coefficients of \(S'\) have absolute sum at most \(9m_0\), and those of \(S'^t\) at most \((9m_0)^t\). By \cref{lem:small-bias}, a uniform member of the list changes \(\mathbb{E}S'^t\) by at most \(\eps_{\mathrm{bias}}(9m_0)^t\). With \(E=E_{\mathrm{tol}}(m_0,r,k)\ge2\sqrt{c_EC_Em_0r\log n}\,(k+2)^{(a_E-2)/2}\) and \(m_0/E\le(k+2)^2/c_E\), Markov's inequality gives
\[
  \Pr\bigl[|S'|>E\bigr]\;\le\;\Bigl(\frac{C_m\sqrt t}{2\sqrt{c_EC_E\log n}\,(k+2)^{(a_E-2)/2}}\Bigr)^t+n^{-8}\Bigl(\frac{9(k+2)^2}{c_E}\Bigr)^t .
\]
Let \(t\) be the smallest even integer that is at least \(\log n/(6\log(9(k+2)^2/c_E))\). Then the second term is at most \(n^{-8+1/6+o(1)}\), and the first is at most \(n^{-5}\) once \(C_E\) and \(a_E\) are large, since \(t\le\log n\) and \(t\log(k+2)\) is at least a fixed fraction of \(\log n\). A round has \(O(n^4)\) counts, so the expected number of violated tolerances under a uniform member is less than one, and some member violates none. Every member is evaluated by sorting and summing the survival indicators, in \(O(\log n)\) depth.
\end{proof}

With \cref{lem:det-switches}, the proof of \cref{lem:survival} applies verbatim with the larger constant \(a_E\): every series in it converges for every fixed \(a_E\).

\paragraph{Batch insertion.} The randomized Hall argument of \cref{lem:batch} takes a union bound over exponentially many potential violators, which no explicit list can match. Instead we certify Hall's condition by the norm of the deviation of a reservation matrix from its mean, together with its row and column sums, and keep these quantities controlled through the reflection rounds by \cref{lem:rounding}.

\begin{lemma}[Spectral Hall certificate]\label{lem:hall-cert}
Let \(N\) be a nonnegative \(r\times s\) matrix with \(r<s\), let \(\bar k>0\), and let \(\mathbf 1\) denote all-ones vectors. Suppose that \(\|N-\bar k\mathbf 1\mathbf 1^{\top}\|\le\bar ks/16\), that every row sum is at least \(\frac34\bar ks\), and, if \(r>s/2\), that every column sum is at least \(\frac34\bar kr\). Then the bipartite graph of the positive entries of \(N\) has a matching that covers all rows.
\end{lemma}

\begin{proof}
Suppose that a set of \(u\) rows has only \(v'<u\) neighbors. Testing \(N\) with the indicator vectors of these rows and of their neighbors gives
\[
  \frac34\bar ksu\;\le\;\bar kuv'+\frac{\bar ks}{16}\sqrt{uv'} ,
\]
and dividing by \(\bar ksu\) gives \(\frac34\le v'/s+\frac1{16}\). So \(v'>s/2\), and therefore \(r\ge u>s/2\). The other \(s-v'\) columns have their positive entries only in the other \(r-u\) rows, and \(r-u<r-s/2<r/2\) and \(r-u<s-v'\). Testing these columns and rows gives
\[
  \frac34\bar kr(s-v')\;\le\;\bar k(r-u)(s-v')+\frac{\bar ks}{16}\sqrt{(r-u)(s-v')} ,
\]
and dividing by \(\bar kr(s-v')\) gives \(\frac34\le(r-u)/r+s/(16r)<\frac12+\frac18\), a contradiction. By \cref{lem:hall}, a matching covering all rows exists.
\end{proof}

\begin{lemma}[Deterministic batch insertion]\label{lem:det-batch}
In the setting of \cref{lem:batch}, replace \(\Kmix\) by a power of two \(K_{\mathrm{det}}\) between \(C_{\mathrm{det}}\log^2n\log^2q\) and \(2C_{\mathrm{det}}\log^2n\log^2q\), for a sufficiently large constant \(C_{\mathrm{det}}\), and use \(k'_{\mathrm{ref}}=\lceil\log(256q)\rceil+1\) reflection rounds. A deterministic CREW PRAM extends the coloring in non-oracle depth \(\Oll(\log^4n\log^3q)\), specifically \(O(\log^4n\log^3q\log\log n)\), and one parallel round of calls to \(\PM\), one call per new vertex.
\end{lemma}

\begin{proof}
\emph{Internal edges.} Each round of the proposal procedure of \cref{lem:batch} is chosen by \cref{lem:fooling}: the test of an edge reads all proposals, remembers its own and fails if an adjacent edge proposes the same color, so it has \(O(q)\) states, and its failure probability is at most \(\frac12\). So every round colors at least a third of the remaining internal edges, and \(O(\log n)\) rounds take \(O(\log^3n)\) depth.

\emph{Reservation matrices.} With \(k'_{\mathrm{ref}}\) rounds, \(2^{k'_{\mathrm{ref}}-1}\ge256q\), so the computation in the proof of \cref{lem:mixing}(a) gives \(p_{\mathrm{mix}}(a,a')\in(1\pm\frac1{256})/q\) for all colors \(a,a'\). For a new vertex \(x\) with \(r\) requests, let \(M_x^{(i)}\) be the \(r\times q\) matrix of the conditional expected numbers of slots of each request that end at each color, given the first \(i\) rounds. Its entries start in \((1\pm\frac1{256})K_{\mathrm{det}}/q\), and \(M_x^{(k'_{\mathrm{ref}})}\) is the matrix of final counts. In round \(i\), a component with fair coin \(X\) changes \(M_x\) by \((X-\frac12)B\), where \(B\) is a sum of at most two matrices \(e_\iota u^{\top}\), each with a request index \(\iota\) and the difference \(u\) of two probability vectors, by the recursion in the proof of \cref{lem:mixing}(b).

\emph{One round.} For a term \(e_\iota u^{\top}\), the symmetric dilation of \(B\) is bounded in absolute value by the diagonal matrix with \(\|u\|_1\) at the row \(\iota\) and \(|u_b|\) at every column \(b\), since \(2|y_1y_2|\le y_1^2+y_2^2\). Let \(H\) be the sum of these diagonals over the terms of \(B\); then \(\|H\|\le8\), and the dilation \(\widehat B\) satisfies \(\widehat B^2\preceq8H\), since \(\widehat B=H^{1/2}V'H^{1/2}\) for a matrix \(V'\) of norm at most one. The rows of the sum of all \(H\) are at most \(2K_{\mathrm{det}}\), and its columns are at most twice the current column sums of \(M_x\), hence at most \(4K_{\mathrm{det}}\) while these stay below \(2K_{\mathrm{det}}\). Thus \(A=\widehat B/(4K_{\mathrm{det}})\) with majorant \(\bar A=H/(4K_{\mathrm{det}})\) is a matrix test of \cref{lem:rounding} with \(s=K_{\mathrm{det}}/2\), and the row sums over the admissible colors and the column sums of \(M_x\), divided by \(4K_{\mathrm{det}}\), are scalar tests with absolute coefficient sums at most one. \Cref{lem:rounding} with \(p=\frac12\) and \(\gamma=1/(1024k'_{\mathrm{ref}})\), which applies as \(K_{\mathrm{det}}\ge2C_{\mathrm{rnd}}\log^2n/\gamma^2\), chooses all coins of the round for all new vertices simultaneously, changing every matrix in norm, and every row and column sum, by at most \(4K_{\mathrm{det}}\gamma\).

\emph{Hall's condition.} After all rounds, the final count matrix \(N_x\) of \(x\) satisfies \(\|N_x-M_x^{(0)}\|\le4K_{\mathrm{det}}\gamma k'_{\mathrm{ref}}=K_{\mathrm{det}}/256\), and the same holds for its row and column sums. Let \(\bar k=K_{\mathrm{det}}/q\), and restrict \(N_x\) to the \(s\ge q/2\) admissible colors at \(x\). Since the entries of \(M_x^{(0)}\) are within \(\bar k/256\) of \(\bar k\) and \(r\le q\), the restriction satisfies
\begin{align*}
  \|N_x-\bar k\mathbf 1\mathbf 1^{\top}\|&\;\le\;\frac{K_{\mathrm{det}}}{256}+\|M_x^{(0)}-\bar k\mathbf 1\mathbf 1^{\top}\|\;\le\;\frac{K_{\mathrm{det}}}{128}\;\le\;\frac{\bar ks}{16},\\
  (N_x\mathbf 1)_\iota&\;\ge\;\Bigl(1-\frac1{256}\Bigr)\bar ks-\frac{\bar kq}{256}\;\ge\;\frac34\bar ks,\\
  (\mathbf 1^{\top}N_x)_b&\;\ge\;\Bigl(1-\frac1{256}\Bigr)\bar kr-\frac{\bar kq}{256}\;\ge\;\frac34\bar kr\qquad\text{if } r>s/2,
\end{align*}
for every request \(\iota\) and admissible color \(b\).
Since \(x\) has \(r<s\) requests, \cref{lem:hall-cert} applies. After adding dummy requests as in \cref{lem:batch}, one call to \(\PM\) per new vertex, all in one parallel round, returns a perfect matching that assigns the colors.

\emph{Depth.} By \cref{lem:rounding}, with \(\delta_{\mathrm{st}}^{-1}=O(\log n\log q)\), a round takes \(O(\log^3n\log^2q)\) steps of \(O(\log n\log\log n)\) depth, and there are \(O(\log q)\) rounds. Building the bipartite graphs of the requests and reading the matchings takes \(O(\log n)\) depth.
\end{proof}

\paragraph{Contracted interiors.} For \(\Delta>\Delta_0\), the bounded-boundary completion of \cref{lem:hub} and \cref{cor:boundary} becomes deterministic as follows. Run the proof of \cref{lem:hub} with \(K_{\mathrm{det}}\) in place of \(\Kmix\); its \(O(K_{\mathrm{det}}\log n)\) heavy vertices still number at most \(\delta\Delta/4\). The seeding is explicit; the schedule is chosen by \cref{lem:fooling}, with counters for the bounds (H1)--(H3) and for the number of final vertices; the batches are inserted by \cref{lem:det-batch}; and the final vertices by \cref{lem:single}. There are \(O(K_{\mathrm{det}}\log\Delta)=O(\log^2n\log^3\Delta)\) batches and \(O(K_{\mathrm{det}}\log n)=O(\log^3n\log^2\Delta)\) final vertices, so the non-oracle depth is
\begin{align*}
  &O(\log^2n\log^3\Delta)\cdot O(\log^4n\log^3\Delta\log\log n)+O(\log^3n\log^2\Delta)\cdot O(\log n\log\Delta)\\
  &\qquad=\;O(\log^6n\log^6\Delta\log\log n),
\end{align*}
and the calls to \(\PM\) form one parallel round per batch, \(O(\log^2n\log^3\Delta)\) rounds in all.

\paragraph{The tables.} The integer tables of \cref{lem:tables} come from a deterministic coloring by \cref{lem:bipartite-coloring}, which makes no matching call because \(k_{\mathrm{rd}}\) is a power of two. The cycle elimination keeps a list of polynomially many equally weighted tables. In each step, every table takes an even edge set containing at least a quarter of its non-bridges, found by testing all members of the list of \cref{lem:small-bias} with bias \(\frac12\) for its fundamental-cycle bits, since each non-bridge is included with probability at least \(\frac14\); the signs of all list positions are chosen jointly by \cref{lem:fooling}, with counters for the list means of every entry and of the potential \(\Phi\). After \(O(\log n)\) steps the tables with cycles carry a polynomially small weight and are discarded, every remaining table receives all \(k_{\mathrm{sh}}\) band shifts, and the \(g\) final tables are selected by \cref{lem:fooling} with counters for the empirical means. This takes \(O(\log^3n)\) depth.

\begin{table}[t]
\centering
\caption{Deterministic replacements of the randomized steps, with non-oracle depth along a dependence path.}
\label{tab:derand}
\small
\renewcommand{\arraystretch}{1.18}
\begin{tabular}{@{}>{\raggedright\arraybackslash}p{.27\textwidth}>{\raggedright\arraybackslash}p{.2\textwidth}>{\raggedright\arraybackslash}p{.2\textwidth}>{\raggedright\arraybackslash}p{.25\textwidth}@{}}
\toprule
step & randomized & deterministic & depth along a path\\
\midrule
contraction, matchings (\S\ref{sec:contract}, \S\ref{sec:walks}) & --- & \cite{luby} & \(O(\log^2n)\)\\
reserve (\cref{lem:reserve}) & rate-\(p\) sampling & \cref{lem:fooling} & \(O(\log^2n)\)\\
tables (\cref{lem:tables}) & cycle bits, shifts, samples & \cref{lem:small-bias,lem:fooling} & \(O(\log^3n)\)\\
splits (\cref{lem:split}) & sampling and \cref{lem:mvv} & \cref{lem:rounding} and \(\PM\) & \(O(\log^7n)\) and one \(\PM\) round per split\\
maximum-weight classes (\cref{lem:mwu}) & \cref{lem:cc-rnc}(b) & \(\WPM\) on \(G_{\mathrm{prx}}\) (\cref{lem:cc-rnc}(a)) & \(O(\log n)\) and one \(\WPM\) round per query\\
class choices (\S\ref{sec:batches}) & uniform members & \cref{lem:det-choices} & \(\Oll(\log n)\) per class\\
groups, signs, subpalettes, offsets (\S\ref{sec:residual}) & independent choices & \cref{lem:fooling} & \(O(\log^2n)\)\\
exceptional copies, edge colorings (\S\ref{sec:residual}) & \cref{lem:mvv,lem:bipartite-coloring} & \(\PM\) and \cref{lem:bipartite-coloring} & \(\Oll(\log n)\) and \(O(\log\log n)\) \(\PM\) rounds\\
centers (\cref{lem:multi}) & randomized phases & deterministic phases & \(\Oll(\log^{11}n)\)\\
switches (\S\ref{sec:repair}) & fair bits & \cref{lem:det-switches} & \(O(\log n)\) per bit round\\
gadget selection (\cref{lem:disjoint}) & \cref{lem:mt} & \cref{lem:harris} & \(O(\log^6n)\)\\
schedules, internal colorings (\S\ref{sec:dense}) & independent choices & \cref{lem:fooling} & \(O(\log^3n)\) per batch\\
reflection rounds (\S\ref{sec:dense}) & fair coins & \cref{lem:det-batch} & \(\Oll(\log^4n\log^3\Delta)\) per batch\\
Hall matchings (\S\ref{sec:dense}) & \cref{lem:mvv} & \(\PM\) & one \(\PM\) round per batch\\
interiors (\cref{cor:boundary}) & randomized batches & \cref{lem:det-batch} & \(\Oll(\log^{12}n)\) and \(O(\log^5n)\) \(\PM\) rounds\\
\bottomrule
\end{tabular}
\end{table}

\begin{proof}[Proof of \cref{thm:oracles}]
If \(\Delta\le\Delta_0=\Ccut\log^9n\), the algorithm of \cref{lem:low-degree} colors \(G\) in polynomial work and deterministic depth \(D_{\mathrm{low}}(n,\Delta)\le D_{\mathrm{low}}(n,\Delta_0)=\widetilde O(\Delta_0)=\polylog(n)\), with no calls to \(\WPM\). Otherwise follow the proof of \cref{thm:intermediate} with the replacements of \cref{tab:derand}, which preserve every guarantee used there. In particular, the gadget lists of \cref{lem:disjoint} satisfy the hypotheses of \cref{lem:harris}: their size is \(k_{\mathrm{lst}}\ge k_{\mathrm{out}}^2/(4k_{\mathrm{act}}^3)\), polynomially larger than \(\log n\), and a candidate meets at most \(16k^{\mathrm{fix}}\le k_{\mathrm{lst}}/(C_{\mathrm{IT}}\log n)\) candidates of any other blank edge once \(C_{\mathrm{rep}}\) is large in terms of \(C_{\mathrm{IT}}\), by \eqref{eq:repair-threshold}. Every \(\PM\) call is a \(\WPM\) call with zero weights, and every maximum-weight complete class requested by \cref{lem:mwu} is found by one call to \(\WPM\) on the proxy-clique graph \(G_{\mathrm{prx}}\) of \cref{lem:cc-rnc}(a), which has polynomial size and is built and read in \(O(\log n)\) deterministic depth. We count the non-oracle depth along a dependence path and, separately, the successive parallel rounds of \(\WPM\) calls.

\emph{Splits.} Every split of \cref{lem:split} is made by two applications of \cref{lem:rounding}, for \(F_{\mathrm{free}}\) and for \(F_{\mathrm{req}}\). Its tests are the three monitored Laplacians and the two Laplacians of \(H_{\mathrm{tri}}\) and \(H_{\mathrm{tri}}^{\pm}\), normalized by their grounded inverse square roots, the neighborhood counts, and the voltage tests; all have the required form with \(s=\Theta(d)\) and tolerance \(\gamma=\Theta(\eps_{\mathrm{spl}})\). The condition \(s\ge C_{\mathrm{rnd}}\log^2n/\gamma^2\) holds because \(\eps_{\mathrm{spl}}(d)^2d\ge\frac14c_{\mathrm{spl}}^2\dmin\) and \(C_{\mathrm{min}}\) is large. The probabilities \(\eps_{\mathrm{spl}}\) and \(\alpha'\) have dyadic denominators \(O(\log n)\) and \(\gamma^{-1}=O(\log n)\), so \(\delta_{\mathrm{st}}^{-1}=O(\log^2n)\) and a split takes \(O(\log^5n)\) steps of \(O(\log^2n)\) depth, plus one parallel round of \(\PM\) calls for its factor. Along a path there are \(O(\log n)\) rounds of outer splits with \(O(\log n)\) levels each and \(O(\log^3n)\) batches with \(O(\log\log n)\) levels each.

\emph{Classes.} Along a path there are \(O(\log^3n)\) batches in stage~1, each with \(O(\log^7n)\) successive class requests by \cref{lem:mwu}, and fewer in stage~2; between two requests, \(O(\log n)\) depth of arithmetic updates the weights and builds the next proxy-clique graph. The classes of a leaf in one round number \(O(\dstop1)=O(\log^5n)\), and each choice takes \(O(\log n\log\log n)\) depth by \cref{lem:det-choices}.

\emph{Residual coloring, repair, and interiors.} The residual coloring is dominated by \cref{lem:multi} with \(q=\dres+1=O(\log^4n)\) and \(d_{\mathrm{ctr}}\le\dres\), whose deterministic depth is \(O(q\log^2q\,(d_{\mathrm{ctr}}+\log q)\log^3n)=O(\log^{11}n\log^2\log n)\). Its exceptional copies take one parallel round of \(\PM\) calls, and its bipartite colorings, of degree \(O(\log n)\), take \(O(\log\log n)\) rounds by \cref{lem:bipartite-coloring}. The repair takes \(O(\log\log n)\) bit rounds of \(O(\log n)\) depth by \cref{lem:det-switches}, and \(O(\log^6n)\) depth for \cref{lem:harris}. The interiors take non-oracle depth \(O(\log^6n\log^6\Delta\log\log n)\) and one parallel round of \(\PM\) calls per batch.

\emph{Non-oracle depth.} The seven steps of \cref{thm:intermediate} take, in this order, non-oracle depth
\begin{align*}
  &O(\log n)+O(\log^3n)+O(\log^{11}n)+\Oll(\log^{11}n)\\
  &\qquad+O(\log^6n)+\Oll(\log^{12}n)+O(\log n)\;=\;\Oll(\log^{12}n).
\end{align*}
The third term, for extraction, is the sum of \(O(\log^3n\log\log n)\cdot O(\log^7n)\) for the splits, \(O(\log^{10}n)\cdot O(\log n)\) for the ensembles, and \(O(\log^6n)\cdot O(\log n\log\log n)\) for the class choices.

\emph{\(\WPM\) rounds and graph sizes.} The class requests form \(O(\log^3n)\cdot O(\log^7n)=O(\log^{10}n)\) successive parallel rounds. The \(\PM\) calls form one parallel round per split, \(O(\log^2n+\log^3n\log\log n)\) in total; \(O(\log\log n)\) rounds in the residual coloring; and one round per batch of the interiors, \(O(\log^2n\log^3\Delta)=O(\log^5n)\) in total. Hence there are \(O(\log^{10}n)\) successive parallel rounds of \(\WPM\) calls, each consisting of polynomially many calls. Every queried graph has \(N=O(n^2)\) vertices: in \cref{lem:split}, \(H_{\mathrm{tri}}\) has \(O(n)\) vertices and \(O(n\Delta)\) edges, so the incidence gadget of \cref{lem:tutte}(b) on \(F_{\mathrm{free}}\) has at most \(4|E(F_{\mathrm{free}})|=O(n\Delta)=O(n^2)\) vertices; in \cref{lem:cc-rnc}, the expanded low-degree block has degree \(O(\log^2n)\), so \(G_{\mathrm{prx}}\) has \(O(n\log^2n)\) vertices (with weights bounded by \(k_{\mathrm{sc}}=O(n\log^4n)\)); and the bipartite graphs of \cref{lem:groups,lem:one-group,lem:det-batch} have at most \(O(n)\) vertices each. A round adds depth \(D_{\mathrm{WPM}}(N)\), and every call adds work \(W_{\mathrm{WPM}}(N)\).

\emph{Both regimes.} Altogether, the reduction uses work \(\operatorname{poly}(n)\cdot W_{\mathrm{WPM}}(O(n^2))\) and depth
\begin{align*}
  &O\bigl(D_{\mathrm{low}}(n,\Delta_0)\bigr)+\Oll(\log^{12}n)+O(\log^{10}n)\cdot D_{\mathrm{WPM}}(O(n^2))\\
  &\qquad=\;\polylog(n)+\polylog(n)\cdot D_{\mathrm{WPM}}(O(n^2)),
\end{align*}
with \(O(\log^{10}n)\) successive parallel rounds of \(\WPM\) calls.
\end{proof}

\begin{proof}[Proof of \cref{cor:classes}]
(a) Answer every call to \(\WPM\) in \cref{thm:oracles} by \(O(\log n)\) parallel runs of \cref{lem:mvv}, keeping the heaviest returned matching. With high probability all of the polynomially many calls are answered correctly, each in polynomial work and \(O(\log^2n)\) depth, and the returned coloring is verified. Alternatively, \cref{thm:intermediate} for \(\Delta>\Delta_0\) and \cref{lem:low-degree} for \(\Delta\le\Delta_0\) give the same conclusion without the derandomization of this section. (b) The algorithm of \cref{lem:st} has \(W_{\mathrm{WPM}}(N)=N^{O(\log^2N)}\) and \(D_{\mathrm{WPM}}(N)=O(\log^3N)\), so \cref{thm:oracles} gives work \(n^{O(\log^2n)}\) and depth \(O(D_{\mathrm{low}}(n,\Delta_0))+O(\log^{13}n)=\polylog(n)\).
\end{proof}

\appendix
\section{Proofs of the deterministic selection tools}\label{app:selection}

This appendix proves \cref{lem:fooling,lem:gg,lem:harris}. The proofs use only the primitives of Section~\ref{sec:model}, the pairwise independent pairings of \cref{lem:pairwise} and Hoeffding's inequality \eqref{eq:hoeffding}; weighted discrepancy and independent transversals are derived from the fooling lemma.

\subsection{Fooling finite-state tests}

\begin{proof}[Proof of \cref{lem:fooling}]
Let \(k_{\mathrm{st}}\) bound the number of states of a test and \(k_{\mathrm{sym}}\) the number of symbols, and let \(k_{\mathrm{lst}}\) be a prime between \(k_0\) and \(2k_0\), where \(k_0=\max\{4Nmk_{\mathrm{sym}}/\eps_{\mathrm{fool}},\ (4Nmk_{\mathrm{st}}/\eps_{\mathrm{fool}})^2\}\).

\emph{Lists and their error.} Every node of a balanced binary tree on the positions spans an interval and receives a list of \(k_{\mathrm{lst}}\) partial sequences on it. For a test, a list induces the stochastic matrix whose row for a state is the distribution of the state reached from it by a uniformly random list element; the true distribution induces the exact matrix. The \emph{error} of a list is the sum over the tests of the largest \(\ell_1\)-distance between corresponding rows. For stochastic matrices,
\[
  \Pi_1\Pi_2-\Pi_1'\Pi_2'=(\Pi_1-\Pi_1')\Pi_2+\Pi_1'(\Pi_2-\Pi_2'),
\]
and multiplying a row on the right by a stochastic matrix, or averaging rows, does not increase the largest row \(\ell_1\)-norm. Hence the errors of two sibling lists add when their sequences are concatenated, while the exact matrix of a node is the product of those of its children.

\emph{Leaves.} Round the probabilities of the supported symbols to multiples of \(1/k_{\mathrm{lst}}\), rounding up the largest remainders so that the total is one, and list every symbol with the resulting multiplicity. The error is at most \(mk_{\mathrm{sym}}/k_{\mathrm{lst}}\), and only supported symbols occur.

\emph{Pairing two lists.} Identify both child lists with \(\mathbb{F}_{k_{\mathrm{lst}}}\) and, for a seed \((\lambda_0,\lambda_1)\), pair the left sequence at index \(i\) with the right sequence at index \(\lambda_0i+\lambda_1\). Fix a test and a starting state, and let \(Y_i\) be the indicator vector of the state reached by the \(i\)-th concatenation. For a uniform seed the right indices are uniform and pairwise independent (\cref{lem:pairwise}), so the empirical row \(\frac1{k_{\mathrm{lst}}}\sum_iY_i\) has mean equal to the corresponding row of the product of the child list matrices, and
\[
  \mathbb{E}\Bigl\|\frac1{k_{\mathrm{lst}}}\sum_i\bigl(Y_i-\mathbb{E}Y_i\bigr)\Bigr\|_2^2=\frac1{k_{\mathrm{lst}}^2}\sum_i\mathbb{E}\|Y_i-\mathbb{E}Y_i\|_2^2\le\frac1{k_{\mathrm{lst}}} .
\]
The square of the largest row \(\ell_1\)-deviation is at most \(k_{\mathrm{st}}\) times the sum of the squared row \(\ell_2\)-deviations, so the expected added error, summed over the tests, is at most \(mk_{\mathrm{st}}/\sqrt{k_{\mathrm{lst}}}\). We compute the added error of every seed and keep the first seed attaining this bound.

\emph{The root.} Over the \(N\) leaves and \(N-1\) internal nodes, the root error is at most
\[
  \frac{Nmk_{\mathrm{sym}}}{k_{\mathrm{lst}}}+\frac{Nmk_{\mathrm{st}}}{\sqrt{k_{\mathrm{lst}}}}\;\le\;\frac{\eps_{\mathrm{fool}}}{2}.
\]
Since values lie in \([0,1]\), the mean value of a test under a uniform root sequence differs from its expectation by at most the \(\ell_1\)-error of the row of its initial state. So the average total value over the root list is at most the expectation plus \(\eps_{\mathrm{fool}}/2\), and we output the root sequence of least total value.

\emph{Depth.} At each of the \(O(\log n)\) levels, all seeds, list indices, tests and states are processed in parallel: composing state tables takes concurrent reads, and frequency counts, row distances, sums over the tests and the choice of the first good seed are computed via parallel aggregation over polynomially many items, each taking \(O(\log n)\) depth (Section~\ref{sec:model}).
\end{proof}

\subsection{Weighted discrepancy}

Ghaffari and Grunau achieve the bound of \cref{lem:gg} with near-linear work, in polylogarithmic depth with an unspecified exponent~\cite[Theorem~1.2]{gg}. We need only polynomial work and an explicit depth, which the fooling lemma provides directly.

\begin{proof}[Proof of \cref{lem:gg}]
For every \(j\) with \(x_j\ne0\), let \(\delta_j\) be the power of two with \(\|x_j\|_2/(2N)<\delta_j\le\|x_j\|_2/N\), found by comparing squares, and round every \(x_{j,i}\) to a nearest multiple \(\tilde x_{j,i}\) of \(\delta_j\); this changes every signed sum by at most \(N\delta_j/2\le\|x_j\|_2/2\). Put \(\lambda=2\sqrt{\ln(8m)}\). The test of row \(j\) reads the signs in order, tracks the partial sum of the \(\tilde x_{j,i}\eps_i\) in units of \(\delta_j\), and has value one if the final sum exceeds \((\lambda+\frac12)\|x_j\|_2\) in absolute value. Its partial sums have absolute value at most \(\sum_i|\tilde x_{j,i}|\le(\sqrt N+1)\|x_j\|_2\), so it has \(O(N^{3/2})\) states. Under independent fair signs, Hoeffding's inequality \eqref{eq:hoeffding} bounds its failure probability by
\[
  \Pr\Bigl[\Bigl|\sum_ix_{j,i}\eps_i\Bigr|>\lambda\|x_j\|_2\Bigr]\;\le\;2e^{-\lambda^2/2}\;=\;\frac1{32m^2} .
\]
\Cref{lem:fooling} with \(\eps_{\mathrm{fool}}=\frac12\) finds signs of total value less than one, hence zero, and then every row satisfies the bound with \(C_{\mathrm{disc}}=5\), since \(\lambda+1\le5\sqrt{\log m}\).
\end{proof}

\subsection{Independent transversals with local conflict bounds}

\begin{proof}[Proof of \cref{lem:harris}]
We first thin the parts to a common size \(k_{\mathrm{thin}}=O(\log^2n)\), keeping both conflict bounds, then process the parts in a bounded number of rounds, choosing compatible representatives in each round under a potential that protects the future parts.

\emph{Thinning.} Replace every vertex by one or two copies, so that every part has the least power-of-two size \(b_0\ge k_{\mathrm{part}}\); copies inherit the edges between parts. For an original vertex \(v\), a part \(P\) and the current part size \(b\), let \(\bar n_{v,P}\) be the number of surviving copies in \(P\) of neighbors of \(v\), divided by \(b\), and \(\bar n_v=\sum_P\bar n_{v,P}\). Initially \(\bar n_v\le2/256\) and \(\bar n_{v,P}\le2/(C_{\mathrm{IT}}\log n)\). If \(b_0\) is at most the least power of two \(k_0\ge C_{\mathrm{thin}}\log^2n\), put \(k_{\mathrm{thin}}=b_0\) and do not halve; otherwise halve down to \(k_{\mathrm{thin}}=k_0\). To halve, pair the survivors of every part and keep one entry of every pair \(j\), the first if \(\eps_j=1\). With \(r^\pm_j\in\{0,1\}\) indicating whether the two entries are counted, each count changes by \(\sum_j\eps_j(r^+_j-r^-_j)/b\), a signed sum whose coefficients have squared norm at most \(\bar n/b\) for the current value \(\bar n\) of the count. \Cref{lem:gg}, applied to all counts simultaneously, keeps every change below \(C_1\sqrt{\bar n\log n/b}\), where \(C_1\) depends on \(c_0\). As \(b\) halves, these bounds form a geometric series dominated by its last term, so between \(b_0\) and \(k_{\mathrm{thin}}\)
\[
  \sum_bC_1\sqrt{\frac{\bar n\log n}{b}}\;\le\;4C_1\sqrt{\frac{\bar n\log n}{k_{\mathrm{thin}}}}\;\le\;\begin{cases}1/256&\text{if } \bar n\le1/64,\\[2pt] 1/(C_{\mathrm{IT}}\log n)&\text{if } \bar n\le4/(C_{\mathrm{IT}}\log n),\end{cases}
\]
once \(C_{\mathrm{thin}}\) is large in terms of \(C_1\) and \(C_{\mathrm{IT}}\). By induction the counts stay within these ranges. At size \(k_{\mathrm{thin}}\), every entry therefore has at most \(\frac3{256}k_{\mathrm{thin}}\) neighbors in total and at most \(k_{\mathrm{loc}}=3k_{\mathrm{thin}}/(C_{\mathrm{IT}}\log n)\) in any one part.

\emph{Rounds.} Let \(e_{PP'}\) be the number of conflicts between the thinned parts \(P\ne P'\), so that \(\sum_{P'}e_{PP'}\le k_{\mathrm{edge}}=\frac3{256}k_{\mathrm{thin}}^2\). Color the graph on the parts, in which \(P\sim P'\) when \(e_{PP'}>0\), by removing maximal independent sets (Section~\ref{sec:model}) at most \(k_{\mathrm{edge}}+1\) times, and process the color classes in order. A part picks its representative among its \emph{available} entries, those with no neighbor among the representatives chosen so far. Let \(d_P\) be the number of its entries excluded so far, counted with repetition, let \(\mathcal{U}\) be the set of unprocessed parts, and
\[
  \Phi_P\;=\;\Bigl(1+\frac1{k_{\mathrm{loc}}}\Bigr)^{d_P-k_{\mathrm{thin}}/2}\prod_{P'\in\mathcal{U}}\Bigl(1+\frac{4e_{PP'}}{k_{\mathrm{loc}}k_{\mathrm{thin}}}\Bigr).
\]
Initially, using \(\ln(1+y)\ge y/2\) for \(0<y\le1\),
\[
  \ln\Phi_P\;\le\;-\frac{k_{\mathrm{thin}}}{4k_{\mathrm{loc}}}+\frac{4k_{\mathrm{edge}}}{k_{\mathrm{loc}}k_{\mathrm{thin}}}\;=\;-\Bigl(\frac14-\frac{12}{256}\Bigr)\frac{k_{\mathrm{thin}}}{k_{\mathrm{loc}}}\;\le\;-\frac{C_{\mathrm{IT}}\log n}{15},
\]
so the potentials sum to less than \(\frac14\) once \(C_{\mathrm{IT}}\) is large in terms of \(c_0\). While the sum is below one, \(d_P<k_{\mathrm{thin}}/2\) for every part. For a color class \(J\), let every \(P'\in J\) pick an available entry uniformly at random, and let \(h_{PP'}\) count its neighbors in a part \(P\). Then \(0\le h_{PP'}\le k_{\mathrm{loc}}\) and \(\mathbb{E}h_{PP'}\le2e_{PP'}/k_{\mathrm{thin}}\), and convexity together with \((1+1/k_{\mathrm{loc}})^{k_{\mathrm{loc}}}\le3\) gives
\[
  \mathbb{E}\Bigl(1+\frac1{k_{\mathrm{loc}}}\Bigr)^{h_{PP'}}\;\le\;1+\frac{2\,\mathbb{E}h_{PP'}}{k_{\mathrm{loc}}}\;\le\;1+\frac{4e_{PP'}}{k_{\mathrm{loc}}k_{\mathrm{thin}}} .
\]
The picks are independent and the parts of \(J\) are pairwise nonadjacent, so removing \(J\) from \(\mathcal{U}\) makes the expected new potential of every part at most its old one. To choose the picks, give every part \(P\) a counter that reads the picks of \(J\) and sums the \(h_{PP'}\); its sum is at most \(k_{\mathrm{edge}}\), and its value is \(\min\{1,\Phi_P\}\) after the round. \Cref{lem:fooling} with \(\eps_{\mathrm{fool}}=1/(4k_{\mathrm{edge}}+4)\) keeps the sum of the potentials below \(\frac12\) over all rounds, so every part retains an available entry until its turn. The representatives are independent and project to an independent transversal.

\emph{Depth.} There are \(O(\log n)\) halvings, each an application of \cref{lem:gg}, and \(O(k_{\mathrm{edge}})=O(\log^4n)\) independent-set computations and applications of \cref{lem:fooling}, each in \(O(\log^2n)\) depth.
\end{proof}

\section{Multigraph star rotations}\label{app:local}

This appendix adapts the star-rotation framework of~\cite{ghy} to multigraphs. Star rotations color the uncolored edges meeting a set of centers. They supply \cref{lem:single}, which \cref{sec:dense} uses to insert the last vertices of a contracted interior, and \cref{lem:multi}, which \cref{sec:residual} uses to finish the residual multigraph.

Throughout this appendix, \(H\) is a loopless multigraph, \(\Gamma\) is a palette of \(q\ge2\) colors, and \(\varphi\) is a proper partial coloring of \(H\) with colors from \(\Gamma\). A set \(S\subseteq V(H)\) of \emph{centers} meets every blank edge. The edges at a center \(s\) are its \emph{spokes}, and the \emph{leaf} of a spoke \(sv\) is \(v\). We do not assume that \(S\) is independent; an edge joining two centers is a spoke of both.

Vizing's argument fills a blank edge at \(s\) by rotating a fan of spokes until the blank edge reaches a leaf that misses a color also missing at \(s\), possibly after a two-color exchange. Filling many blank edges in parallel raises two difficulties. Fans at one center compete for the colors missing at \(s\) and at the leaves, and fans at different centers may meet; moreover, every exchange recolors a path that other fans may traverse. We first organize the fans at one center into disjoint \emph{choices} (\cref{sec:fans}), then keep their terminal colors balanced so that most choices survive (\cref{sec:single}), and then select vertex-disjoint choices at many centers and fix their alternating paths only after all rotations (\cref{sec:multi}).

\paragraph{What is adapted and what is new.} The rotations and their choices, the usable-terminal argument for nested fans, the selection of disjoint rotations through a random matching of the palette, the decision tree that reads an alternating path from both ends, and fixed-pair completion are adapted from~\cite{ghy}; we reprove them for multigraphs, where parallel spokes need distinct nominations. Two ingredients are new or sharpened. The stored-pool single-center algorithm (\cref{lem:single}) keeps the nomination loads bounded by a constant from one phase to the next, and so colors a star deterministically in \(O(\log n\log q)\) depth. And the weighted balancing of nominations (\cref{lem:balance}) drops the few centers at which balancing fails instead of paying for them, which removes polylogarithmic factors from the number of phases.

\subsection{Fan rotations and choices at a single center}\label{sec:fans}

A fan is driven by the colors that its leaves can accept, and we record one such color for every spoke.

\begin{definition}[Nominations and pointer digraphs]\label{def:pointer}
A \emph{nomination system} assigns to every spoke \(e=sv\) a color \(\operatorname{nom}(e)\) missing at \(v\), such that parallel spokes joining the same center to the same leaf have distinct nominations. For a center \(s\), the \emph{pointer digraph} \(H^{\mathrm{ptr}}_s\) has a node for every spoke at \(s\) and a \emph{sink} for every color missing at \(s\). Every spoke \(e\) has exactly one out-arc: to the spoke at \(s\) colored \(\operatorname{nom}(e)\), if there is one, and otherwise to the sink of \(\operatorname{nom}(e)\).
\end{definition}

Every node of \(H^{\mathrm{ptr}}_s\) has out-degree at most one, and a blank spoke has in-degree zero because it carries no color. There are no loops: a loop at \(e\) would mean \(\operatorname{nom}(e)=\varphi(e)\), but \(\operatorname{nom}(e)\) is missing at the leaf of \(e\) while \(\varphi(e)\) is present there. Hence every weak component of \(H^{\mathrm{ptr}}_s\) is an in-tree rooted at a sink, or a directed cycle of colored spokes, of length at least two, with in-trees attached.

To \emph{rotate} along a directed path \(e_0\to e_1\to\dots\to e_\ell\) of spokes that starts at a blank spoke \(e_0\), give \(e_i\) the old color of \(e_{i+1}\) for \(0\le i<\ell\) and make \(e_\ell\) blank. If \(e_\ell\) points to the sink of a color \(b\), then \(b\) is missing at \(s\), and filling \(e_\ell\) with \(b\) completes an \emph{exit}.

\begin{lemma}[Rotations]\label{lem:rotations}
Fix a nomination system at a center \(s\), and let a family of pairwise spoke-disjoint directed paths start at blank spokes, some of them being exits into distinct sinks. Performing all their rotations and exit fills simultaneously yields a proper partial coloring. The set of colors present at \(s\) changes only by the addition of the exit colors. At every leaf \(v\), each spoke that receives a color receives its own nomination, the colors that become missing at \(v\) are exactly the old colors of the spokes at \(v\) that changed color or became blank, and no other edge at \(v\) changes.
\end{lemma}

\begin{proof}
By the definition of the arcs, \(e_i\) receives \(\varphi(e_{i+1})=\operatorname{nom}(e_i)\), and an exit spoke receives its nomination as well. At \(s\), the colors of the path spokes other than the first are shifted to their predecessors, so the set of colors at \(s\) is preserved, while the exit colors are distinct and were missing at \(s\). At a leaf \(v\), the spokes that receive colors get their nominations, which were missing at \(v\) and are pairwise distinct; no other edge at \(v\) changes, so the coloring stays proper. A color that leaves \(v\) was present at \(v\), hence differs from every color that arrives, and so it becomes missing.
\end{proof}

The blank edges at \(s\) now start tokens that travel along the arcs. Two tokens about to enter the same spoke stop just before it, and their last spokes then nominate the same color. A single token can also run into a cycle, which gives it two places to stop.

\begin{lemma}[Choices at one center]\label{lem:choices}
Fix a nomination system and let \(k\ge1\) spokes at a center \(s\) be blank. In \(O(\log n)\) depth one can compute at least \(\lceil k/3\rceil\) \emph{choices} at \(s\) with pairwise disjoint sets of spokes. Every choice has a \emph{terminal mark} \(b\) and one or two \emph{terminal spokes}, all nominating \(b\), and is of one of three types.
\begin{enumerate}[label=\textup{(\roman*)},leftmargin=2em,itemsep=1pt,topsep=3pt]
\item An \emph{exit}: a path from a blank spoke into the sink of \(b\); its terminal spoke is its last spoke.
\item A \emph{two-path choice}: two paths from distinct blank spokes whose last spokes \(sy_1\) and \(sy_2\) both point to the same spoke \(sw\). Here \(b=\varphi(sw)\) is present at \(s\), and the terminal spokes are \(sy_1\) and \(sy_2\).
\item A \emph{nested fan}: a path from a blank spoke to a spoke \(sy\) that points to a spoke \(sw\) on a directed cycle \(sw=f_0\to f_1\to\dots\to f_j\to f_0\) with \(j\ge1\). Its \emph{short prefix} is the path ending at \(sy\); its \emph{long prefix} extends it by \(f_0,\dots,f_j\), where \(f_j=sy'\). Here \(b=\varphi(sw)\) is present at \(s\), and the terminal spokes are \(sy\) and \(sy'\).
\end{enumerate}
The spokes of a choice are those of its paths; for a nested fan they are those of its long prefix. Distinct terminal spokes of one choice have distinct leaves, and in a nested fan the leaves \(y\), \(y'\) and \(w\) are distinct.
\end{lemma}

\begin{proof}
Delete the arcs of all cycles of \(H^{\mathrm{ptr}}_s\). Every sink and every cycle spoke becomes a root, and we obtain a forest in which every blank spoke is a leaf. Each blank spoke carries a token, and we move the tokens toward the roots by the following rule. At every node \(x\), the tokens arriving from the children of \(x\) are paired in the order of the children's identifiers; both tokens of a pair stop at the children from which they arrived, and the unpaired token, if any, enters \(x\) and continues to its parent. By induction, a node sends a token to its parent exactly when its subtree contains an odd number of blank spokes, and every node is entered by at most one token. Hence the paths of distinct tokens are spoke-disjoint.

We now read off the choices. A pair formed at a spoke \(x\), whether or not \(x\) lies on a cycle, gives a two-path choice with \(sw=x\). A pair formed at the sink of a color \(b\) gives an exit along its first path, and its second token is dropped; an unpaired token reaching a sink gives an exit. An unpaired token waiting before a cycle spoke \(r\) marks \(r\) as \emph{occupied}. On each cycle, list the occupied spokes \(r_1,\dots,r_m\) in cyclic order, starting from the one with the least identifier. If \(m=1\), the waiting token gives a nested fan with \(sw=r_1\). If \(m\ge2\), pair \(r_1\) with \(r_2\), \(r_3\) with \(r_4\), and so on, discarding the token at \(r_m\) when \(m\) is odd. For a pair \((r_{2i-1},r_{2i})\), the first token continues through \(r_{2i-1}\) along the cycle to the cycle predecessor of \(r_{2i}\), and the second token stays before \(r_{2i}\); this is a two-path choice with \(sw=r_{2i}\). The cycle intervals of distinct pairs are disjoint, so all choices are spoke-disjoint.

Only discarded tokens are lost: at most one on each cycle with an odd number \(m\ge3\) of occupied spokes, hence at most a third of the tokens. Every choice consumes at most two of the other tokens, so there are at least \((k-k/3)/2=k/3\) choices. In every case the terminal spokes point to \(sw\) or to the sink of \(b\), so they nominate \(b\). Two terminal spokes of one choice nominate the same color and therefore are not parallel spokes to the same leaf. In a nested fan the leaf \(w\) has \(b\) present on \(sw\), whereas \(y\) and \(y'\) miss \(b\).

For the implementation, all pointer digraphs are read from a table that lists, for every vertex and color, the edge of that color at the vertex. Pointer jumping finds the cycles and roots, and the Euler tour technique gives the parities of the subtree counts of blank spokes (Section~\ref{sec:model}). Sorting the children of each node by identifier and taking prefix sums over the children that send tokens yields the pairs and the unpaired child at every node. Pointer jumping along the unpaired children identifies the token passing through each node and the node where it stops, and ranking the occupied spokes along each cycle yields the cycle pairs. Every step takes \(O(\log n)\) depth.
\end{proof}

An exit fills its blank edge immediately. The other two types end at a leaf that misses the terminal mark \(b\), which is present at \(s\), and they are completed by a two-color exchange with a color \(a\) missing at \(s\). The exchange fails only if the leaf lies on the alternating path that starts at \(s\). A two-path choice offers two leaves, and that path can end at only one of them. A nested fan offers two prefixes, and the essential observation of~\cite{ghy} is that whichever of them is obstructed, the other is not.

\begin{lemma}[Usable terminals]\label{lem:usable}
Let \(\chi\) be a two-path choice or a nested fan at \(s\) with terminal mark \(b\), and let \(a\ne b\) be a color missing at \(s\). In a proper partial coloring \(\psi\), a terminal leaf \(v\) of \(\chi\) is \emph{usable} if \(v\) misses \(b\) and lies outside the \((a,b)\)-component of \(s\).
\begin{enumerate}[label=\textup{(\alph*)},leftmargin=2em,itemsep=1pt,topsep=3pt]
\item If \(\chi\) is a two-path choice, \(s\) misses \(a\) in \(\psi\), and both terminal leaves miss \(b\) in \(\psi\), then at least one terminal leaf is usable in \(\psi\).
\item Let \(\chi\) be a nested fan, and let \(\psi_0\) be a proper partial coloring in which the spokes of \(\chi\) carry the colors with which \(\chi\) was built, every spoke of \(\chi\) nominates a color missing at its leaf, \(s\) misses \(a\), and \(y\) and \(y'\) miss \(b\). Let \(\psi^{\mathrm{short}}\) and \(\psi^{\mathrm{long}}\) be obtained from \(\psi_0\) by rotating along the short and the long prefix of \(\chi\). If \(y\) lies outside the \((a,b)\)-component of \(s\) in \(\psi_0\), then \(y\) is usable in \(\psi^{\mathrm{short}}\); otherwise \(y'\) is usable in \(\psi^{\mathrm{long}}\).
\end{enumerate}
\end{lemma}

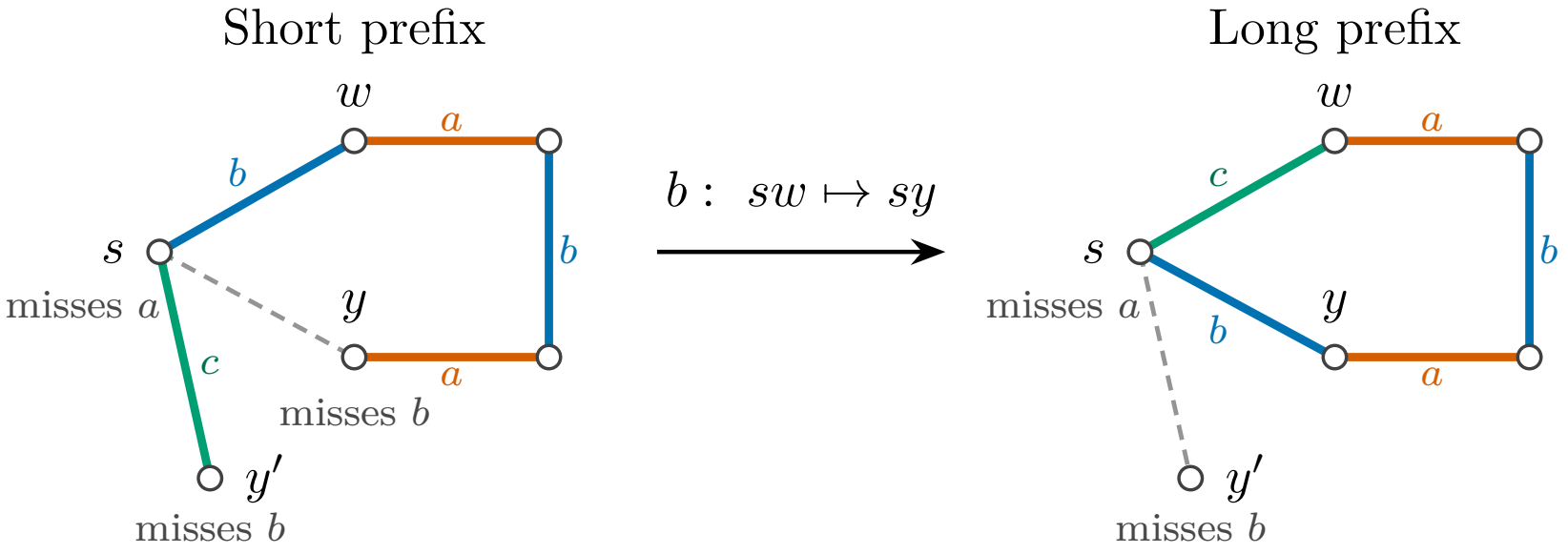
\begin{figure}[t]
\centering
\begin{tikzpicture}[
  x=1cm,y=1cm,font=\small,>=Stealth,
  vtx/.style={circle,draw=black!75,fill=white,inner sep=0pt,minimum size=4.6pt,line width=.65pt},
  edg/.style={line width=1.65pt,line cap=round},
  blankedge/.style={draw=black!42,densely dashed,line width=.9pt},
  lab/.style={font=\scriptsize,inner sep=1.2pt},
  miss/.style={font=\scriptsize,text=black!72}]
\foreach \panel/\shift/\heading in {0/0/Short prefix,1/6.8/Long prefix} {
  \begin{scope}[xshift=\shift cm]
    \node[font=\small] at (1.35,1.58) {\heading};
    \coordinate (s) at (0,0.05);
    \coordinate (w) at (1.35,0.82);
    \coordinate (p) at (2.70,0.82);
    \coordinate (q) at (2.70,-0.68);
    \coordinate (y) at (1.35,-0.68);
    \coordinate (yy) at (0.35,-1.52);
    \draw[edg,ecA] (w)--node[lab,above,text=ecA] {\(a\)} (p);
    \draw[edg,ecB] (p)--node[lab,right,text=ecB] {\(b\)} (q);
    \draw[edg,ecA] (q)--node[lab,below,text=ecA] {\(a\)} (y);
    \ifnum\panel=0
      \draw[edg,ecB] (s)--node[lab,above left,text=ecB] {\(b\)} (w);
      \draw[edg,ecC] (s)--node[lab,right=1pt,text=ecC!70!black] {\(c\)} (yy);
      \draw[blankedge] (s)--(y);
      \node[miss,below=4pt] at (y) {misses \(b\)};
    \else
      \draw[edg,ecB] (s)--node[lab,below left,text=ecB] {\(b\)} (y);
      \draw[edg,ecC] (s)--node[lab,above left,text=ecC!70!black] {\(c\)} (w);
      \draw[blankedge] (s)--(yy);
    \fi
    \foreach \pt in {s,w,p,q,y,yy} {\node[vtx] at (\pt) {};}
    \node[left=3pt] at (s) {\(s\)};
    \node[miss,below left=4pt and -4pt] at (s) {misses \(a\)};
    \node[above=3pt] at (w) {\(w\)};
    \node[above=3pt] at (y) {\(y\)};
    \node[right=3pt] at (yy) {\(y'\)};
    \node[miss,below=3pt] at (yy) {misses \(b\)};
  \end{scope}
}
\draw[->,line width=.85pt] (3.45,0.05)--node[above=3pt] {\(b:\ sw\mapsto sy\)} (5.45,0.05);
\end{tikzpicture}
\caption{Short and long prefixes of a nested fan (\cref{lem:usable}(b)) on a \(2\)-cycle \(sw\to sy'\to sw\); dashed spokes are blank. Moving \(b\) from \(sw\) to \(sy\) preserves the vertex set of the \((a,b)\)-component of \(s\), keeping \(y'\) outside.}
\label{fig:nested}
\end{figure}

\begin{proof}
(a) Since \(s\) misses \(a\), its \((a,b)\)-component is a path with endpoint \(s\), or the single vertex \(s\). A terminal leaf in this component misses \(b\), so it is an endpoint, and the component has only one endpoint other than \(s\). The two terminal leaves are distinct, so one of them lies outside.

(b) The short rotation moves colors of spokes on the short prefix, which are present at \(s\), so none of them is \(a\); and none is \(b\), because \(b\) lies on \(sw\), which is not on the short prefix. The leaves on the short prefix receive the moved colors. Hence the short rotation changes no edge colored \(a\) or \(b\), and \(y\), whose spoke becomes blank, still misses \(b\). If \(y\) lies outside the component of \(s\) in \(\psi_0\), it is therefore usable in \(\psi^{\mathrm{short}}\).

Otherwise the component of \(s\) in \(\psi_0\) is a path \(P\) from \(s\), starting with the \(b\)-spoke \(sw\), whose other endpoint is \(y\), since \(y\) misses \(b\). The long rotation gives \(sy\) the color \(b\) of \(sw\), gives \(sw\) the color of \(f_1\), which is neither \(a\) nor \(b\), and moves only colors present at \(s\) other than \(b\) along the remaining spokes. Thus the \((a,b)\)-subgraph changes exactly by removing \(sw\) and adding \(sy\). Removing \(sw\) separates \(s\) from the rest of \(P\), and adding \(sy\) reattaches \(s\) at the other end, so the component of \(s\) in \(\psi^{\mathrm{long}}\) has the same vertex set as \(P\) (\cref{fig:nested}). In \(\psi_0\) the leaf \(y'\) missed \(b\) and differed from both endpoints \(s\) and \(y\) of \(P\), while every inner vertex of \(P\) has an incident \(b\)-edge; hence \(y'\notin V(P)\). Its spoke becomes blank and receives nothing, so \(y'\) still misses \(b\) and is usable in \(\psi^{\mathrm{long}}\).
\end{proof}

\subsection{Single-center completion via balanced color pools}\label{sec:single}

At a single center, the choices of \cref{lem:choices} are useful only if many of them can finish together. Choices with different terminal marks can, because the center misses many colors and can give each of them a private partner. Choices with a common terminal mark cannot. Hence every color must be nominated by few spokes, and this balance must survive the rotations themselves. In~\cite{ghy} the nominations are spread afresh in every phase, by several rounds of balancing. Here a pool of stored missing colors at every leaf keeps the loads bounded from one phase to the next, so that a single balancing step, an exchange along alternating paths, restores them after each phase.

\begin{lemma}[Single-center completion]\label{lem:single}
Let \(H\) be a loopless multigraph with a proper partial coloring from a palette \(\Gamma\) of \(q\ge2\) colors, all of whose blank edges are incident to one vertex \(s\) with \(d_H(s)\le q-1\). Suppose that every neighbor \(v\) of \(s\) satisfies \(d_H(v)+\mult_H(s,v)\le q\). Then a deterministic CREW PRAM extends the coloring to a proper coloring of \(H\) with colors from \(\Gamma\) in \(O(\log n\log q)\) depth, recoloring other edges as needed.
\end{lemma}

\begin{proof}
Let \(k\) be the current number of blank edges. All blank edges are spokes of \(s\), and we keep it that way.

\paragraph{Pools.} Every spoke \(e=sv\) \emph{owns} one color if it is colored and two colors if it is blank, so that the colors owned by the spokes at \(v\) are distinct and missing at \(v\); together they form the pool \(\Gamma_v^{\mathrm{pool}}\). If \(k_v\) spokes at \(v\) are blank, the pool needs \(\mult_H(s,v)+k_v\) colors, while \(v\) misses at least \(q-d_H(v)+k_v\) colors; the hypothesis \(d_H(v)+\mult_H(s,v)\le q\) is exactly what is needed, so the pools exist. The \emph{load} of a color \(c\) is the number of pools containing it. The pools hold \((d_H(s)-k)+2k\le2q-2\) entries, so fewer than \(2q/5\) colors have load at least five.

\paragraph{Balancing.} We claim that one \emph{balancing step}, computed in \(O(\log n)\) depth, transforms pools of maximum load \(k_{\max}\) into pools of maximum load at most \(\max\{4,\lfloor(k_{\max}+7)/2\rfloor\}\), preserving the ownership. Sort the colors by load and pair the \(i\)-th largest with the \(i\)-th smallest for \(i\le\lfloor q/2\rfloor\). The smaller color of each pair, and an unpaired median, has rank greater than \(q/2>2q/5\) and therefore load at most four. For a pair \(\{c,c'\}\) and a \((c,c')\)-component \(Y\), let \(\operatorname{imb}(Y)\) be the number of pool entries at vertices of \(Y\) equal to \(c\) minus the number equal to \(c'\). Only an endpoint of a path component, which misses exactly one of the two colors, or an isolated vertex can hold such entries, and the entries of a pool are distinct; hence \(|\operatorname{imb}(Y)|\le2\). Interchanging \(c\) and \(c'\) on \(Y\), together with the entries at its vertices (\cref{lem:kempe}(c)), negates \(\operatorname{imb}(Y)\) and preserves the total load of \(c\) and \(c'\). Among the components with \(|\operatorname{imb}(Y)|=1\), ordered by their least vertices, choose the interchanges so that the signed imbalances alternate, and do the same separately for \(|\operatorname{imb}(Y)|=2\). The two loads then differ by at most three, so each becomes at most \((k_{\max}+4+3)/2\). The pairs are disjoint, so all interchanges are performed simultaneously (\cref{lem:kempe}(b)). Sorting, component labels and the alternating signs take \(O(\log n)\) depth (Section~\ref{sec:model}).

We initialize the pools greedily, with maximum load at most \(2q\). Since \(k_{\max}-7\) at least halves in each step, \(O(\log q)\) balancing steps bring the maximum load down to ten.

\paragraph{A phase.} Suppose every load is at most ten. Every spoke nominates a color it owns; a blank spoke nominates the smaller of its two colors. These nominations are missing at the leaves and distinct for parallel spokes. \Cref{lem:choices} gives at least \(\lceil k/3\rceil\) spoke-disjoint choices. Their terminal spokes nominate their terminal marks, and distinct spokes nominate distinct pool entries, so at most ten choices share a terminal mark; we keep one choice per terminal mark, at least \(\lceil k/30\rceil\) in total. The center misses at least \(q-(d_H(s)-k)\ge k+1\) colors. The terminal marks of the kept exits are distinct colors missing at \(s\). We give every kept two-path choice and nested fan \(\chi\) its own color \(a_\chi\) missing at \(s\), different from all exit marks; this is possible because there are at most \(k\) choices. The terminal mark \(b_\chi\) of such a choice is present at \(s\), so the exit marks and the pairs \(\{a_\chi,b_\chi\}\) are pairwise disjoint. Now we proceed in three steps.
\begin{enumerate}[label=\textup{(\arabic*)},leftmargin=2em,itemsep=1pt,topsep=3pt]
\item For every nested fan \(\chi\), test whether its leaf \(y\) lies in the \((a_\chi,b_\chi)\)-component of \(s\) in the current coloring \(\varphi\). Select the long prefix if it does, and the short prefix otherwise.
\item Perform all exits, both paths of every two-path choice, and the selected prefixes of the nested fans simultaneously. Call the result \(\varphi'\).
\item For every two-path choice and nested fan \(\chi\), choose a usable terminal leaf \(v_\chi\) in \(\varphi'\) with respect to \(a_\chi\) and \(b_\chi\), interchange \(a_\chi\) and \(b_\chi\) on the component of \(v_\chi\), and color the blank terminal spoke at \(v_\chi\) with \(a_\chi\), for all \(\chi\) in parallel.
\end{enumerate}
By \cref{lem:rotations}, \(\varphi'\) is proper, and the colors at \(s\) change only by the exit marks, none of which is an \(a_\chi\). For a nested fan \(\chi\), let \(\psi_0\) be obtained from \(\varphi\) by performing the rotations and exit fills of all other choices. None of them changes an edge colored \(a_\chi\) or \(b_\chi\): they move colors present at \(s\) other than \(b_\chi\), which lies on a spoke of \(\chi\), and they add exit marks. Every leaf receives only nominations of its own spokes, which differ from the colors owned by the spokes of \(\chi\). Hence \(\psi_0\) satisfies the hypotheses of \cref{lem:usable}(b), and its \((a_\chi,b_\chi)\)-subgraph equals that of \(\varphi\), so the test in step~(1) selects a prefix whose terminal leaf is usable in \(\varphi'\). For a two-path choice, \(s\) misses \(a_\chi\) and both terminal leaves miss \(b_\chi\) in \(\varphi'\), so \cref{lem:usable}(a) applies. In step~(3) the color pairs are disjoint, so the interchanges commute (\cref{lem:kempe}(b)). The component of \(v_\chi\) does not contain \(s\), so afterwards \(s\) and \(v_\chi\) both miss \(a_\chi\), and the fills are proper; distinct choices use distinct colors \(a_\chi\) at \(s\) and at any common leaf. Every kept choice colors exactly one blank edge, so the phase colors at least \(\lceil k/30\rceil\) blank edges, and every remaining blank edge is still a spoke of \(s\).

\paragraph{Updating the pools.} After step~(2), a spoke that received a color drops it from its owned colors; this color was its nomination. A spoke that lost its old color \(c\), because it changed color or became blank, adds \(c\). Thus a blank spoke that became colored keeps its other color, a colored spoke that became blank owns its old nomination and \(c\), and a spoke that changed color owns \(c\). By \cref{lem:rotations} the added colors are distinct, newly missing, and different from all retained ones, while the dropped colors are now present. Each added color was the color of exactly one spoke at \(s\), so every load increases by at most one. In step~(3), we apply the transposition of \(a_\chi\) and \(b_\chi\) to the owned colors at the vertices of the interchanged component (\cref{lem:kempe}(c)); as in the balancing step, this raises the loads of \(a_\chi\) and \(b_\chi\) by at most two, and each color belongs to at most one pair. The filled spoke at \(v_\chi\) owned its nomination \(b_\chi\), which became \(a_\chi\); it drops \(a_\chi\) and keeps its other color. Hence a phase raises every load by at most three, and one balancing step at the end of the phase restores the bound \(\lfloor(10+3+7)/2\rfloor=10\).

\paragraph{Depth.} A phase takes \(O(\log n)\) depth: the choices by \cref{lem:choices}; keeping one choice per terminal mark by sorting; the colors \(a_\chi\) by prefix sums over the colors missing at \(s\); the tests, interchanges and fills by component labels in the \((a_\chi,b_\chi)\)-subgraphs, which have maximum degree two (Section~\ref{sec:model}); and one balancing step. Since \(k\le q-1\) and each phase leaves at most \(29k/30\) blank edges, \(O(\log q)\) phases suffice. With the initialization, the depth is \(O(\log n\log q)\).
\end{proof}

\subsection{Multi-center completion}\label{sec:multi}

With several centers we can no longer give every choice a private color at its center, since centers that share a leaf would compete for it. Instead, each center \(s\) uses one missing color \(a_s\), its \emph{mark}, and every choice at \(s\) requests the ordered pair consisting of \(a_s\) and its terminal mark. A random matching of the palette activates few requests per center, and a thinning step removes requests that meet at a vertex. Two difficulties remain. Requests with the same ordered pair are activated together, so the marks of nearby centers must be spread over the palette; the weighted balancing below does this, dropping the few centers where balancing fails. And a nested fan must choose between its prefixes before the alternating paths of other fans are known; we choose all prefixes after all other rotations, and show that a small-bias assignment suffices. The activation, the thinning, the two-direction decision tree and the completion follow~\cite{ghy}; the weighted balancing is new.

\begin{lemma}[Multi-center completion]\label{lem:multi}
Let \(H\) be a loopless multigraph of maximum degree at most \(q-1\) with a proper partial coloring from a palette \(\Gamma\) of \(q\ge2\) colors, and let \(S\subseteq V(H)\) meet every blank edge. Suppose that \(d_H(v)+\mult_H(s,v)\le q\) for every \(s\in S\) and every neighbor \(v\) of \(s\), and let
\[
  d_{\mathrm{ctr}}\;=\;\max_{v\in V(H)}\ \sum_{s\in S}\mult_H(s,v).
\]
A deterministic CREW PRAM completes the coloring with colors from \(\Gamma\) in \(O(q\log q\,(d_{\mathrm{ctr}}+\log q)\log n)\) phases of depth \(O(\log q\log^2n)\) each, hence in depth
\[
  O\bigl(q\log^2q\,(d_{\mathrm{ctr}}+\log q)\log^3n\bigr).
\]
A randomized CREW PRAM runs each phase in \(O(\log q\log n)\) depth with high probability, for a total depth of \(O(q\log^2q\,(d_{\mathrm{ctr}}+\log q)\log^2n)\). Throughout, every blank edge remains a spoke of a center.
\end{lemma}

\paragraph{Roadmap of the proof.} A phase runs in four steps. First, weighted balancing (\cref{lem:balance}) spreads the nominations at the leaves, and the marks of nearby centers, over the palette, and drops the centers at which it fails. Second, the surviving centers build their choices, and a random matching of the palette followed by a thinning step selects vertex-disjoint choices (\cref{lem:select}). Third, every selected nested fan is oriented, choosing its short or its long prefix after all other rotations have been performed (\cref{lem:both-ends,lem:prefixes}). Fourth, fixed-pair completion colors most of the designated blank edges (\cref{lem:fixed-pair}). The proof of \cref{lem:multi} at the end of this subsection combines the four steps; we first fix the notation of a phase.

\paragraph{Notation for a phase.} In a phase, write \(k_s\) for the number of blank spokes at \(s\) and \(k_{\mathrm{tot}}=\sum_{s\in S}k_s\); a blank edge joining two centers is counted twice, so \(k_{\mathrm{tot}}\) lies between the number of blank edges and twice that number. At the start of a phase every vertex \(v\) chooses a list \(\Gamma_v^{\mathrm{nom}}\) of \(\max(\{1\}\cup\{\mult_H(s,v):s\in S\})\) distinct colors missing at \(v\), which exists because \(v\) misses at least \(q-d_H(v)\) colors. At every center \(s\) and leaf \(v\), the parallel spokes \(sv\) are numbered, and the \(i\)-th of them nominates the \(i\)-th entry of \(\Gamma_v^{\mathrm{nom}}\). The \emph{mark} \(a_s\) of a center is the first entry of \(\Gamma_s^{\mathrm{nom}}\). For a center \(s\), let \(\Gamma_s^{\mathrm{spk}}\) be the multiset of the nominations of its spokes, and let \(\Gamma_s^{\mathrm{ctr}}\) be the multiset of the marks \(a_t\) of the centers \(t\ne s\) with \(N[t]\cap N[s]\ne\varnothing\), where \(N[\cdot]\) denotes the closed neighborhood. Then \(|\Gamma_s^{\mathrm{spk}}|\le q-1\) and \(|\Gamma_s^{\mathrm{ctr}}|\le q(d_{\mathrm{ctr}}+1)\), because each of the at most \(q\) vertices \(u\in N[s]\) contributes at most itself, if it is a center, and the at most \(d_{\mathrm{ctr}}\) centers adjacent to it.

\begin{lemma}[Weighted balancing of nominations]\label{lem:balance}
There is an absolute constant \(C_{\mathrm{nom}}\) such that Kempe interchanges, with all lists transported along them (\cref{lem:kempe}(c)), together with a set \(T\subseteq S\) of surviving centers, achieve the following. Afterwards \(\sum_{s\in T}k_s\ge\frac34k_{\mathrm{tot}}\), and for every \(s\in T\) every color occurs at most \(C_{\mathrm{nom}}\log q\) times in \(\Gamma_s^{\mathrm{spk}}\) and at most \(C_{\mathrm{nom}}(d_{\mathrm{ctr}}+\log q)\) times in \(\Gamma_s^{\mathrm{ctr}}\). The interchanges form at most \(2\log q\) rounds, and each round takes \(O(\log^2n)\) deterministic depth, or \(O(\log n)\) randomized depth with high probability.
\end{lemma}

\begin{proof}
\emph{Two passes of bit rounds.} Let \(q_{\mathrm{sub}}=2^{\lfloor\log q\rfloor}>q/2\), and let \(\Gamma^{(1)}\) and \(\Gamma^{(2)}\) consist of the first and the last \(q_{\mathrm{sub}}\) colors in a fixed order of \(\Gamma\); they cover \(\Gamma\). We make two passes. In pass \(r\), index the colors of \(\Gamma^{(r)}\) by \(\lfloor\log q\rfloor\) bits; in round \(i\), pair the colors that differ exactly in bit \(i\), and give every component \(Y\) of every such pair a sign \(\eps_Y\), \(+1\) to keep and \(-1\) to interchange. These interchanges preserve the earlier bits of every entry and change only colors in \(\Gamma^{(r)}\).

\emph{Tests.} Call a center \emph{eligible} until it is dropped. In round \(i\) we test, for every eligible \(s\), each multiset \(\Gamma_s^{\ast}\in\{\Gamma_s^{\mathrm{spk}},\Gamma_s^{\mathrm{ctr}}\}\), and each \emph{prefix class} \(\Gamma_{\mathrm{pre}}\subseteq\Gamma^{(r)}\) of colors that agree in bits \(1,\dots,i-1\), the number \(k_{\mathrm{pre}}>0\) of entries of \(\Gamma_s^{\ast}\) with colors in \(\Gamma_{\mathrm{pre}}\). For a component \(Y\) of a pair inside \(\Gamma_{\mathrm{pre}}\), let \(\operatorname{imb}(Y)\) be the number of these entries at vertices of \(Y\) whose color has bit \(i\) equal to zero, minus the number whose color has bit \(i\) equal to one; the two child classes receive \((k_{\mathrm{pre}}\pm\sum_Y\eps_Y\operatorname{imb}(Y))/2\) entries. The entries of \(\Gamma_s^{\mathrm{spk}}\) at one vertex are distinct, and each center contributes one entry to \(\Gamma_s^{\mathrm{ctr}}\), located at the center itself; only the endpoints of a path component, or an isolated vertex, miss a color of the pair, and an endpoint misses only one. Hence
\[
  |\operatorname{imb}(Y)|\le2\quad\text{and}\quad \sum_Y\operatorname{imb}(Y)^2\;\le\;2\sum_Y|\operatorname{imb}(Y)|\;\le\;2k_{\mathrm{pre}} .
\]
The test \emph{passes} if \(|\sum_Y\eps_Y\operatorname{imb}(Y)|\le C_{\mathrm{bal}}\sqrt{k_{\mathrm{pre}}\log q}\). Under independent fair signs, Hoeffding's inequality \eqref{eq:hoeffding} bounds the failure probability by
\[
  2\exp\Bigl(-\frac{C_{\mathrm{bal}}^2\,k_{\mathrm{pre}}\log q}{4k_{\mathrm{pre}}}\Bigr)\;=\;2\exp\Bigl(-\frac{C_{\mathrm{bal}}^2\log q}{4}\Bigr)\;\le\;\frac1{64q\log q}
\]
for a suitable absolute constant \(C_{\mathrm{bal}}\). A center has at most \(2q\) tests per round, each of weight \(k_s/k_{\mathrm{tot}}\), so the failing tests have expected total weight at most \(1/(32\log q)\).

\emph{Choosing the signs and dropping centers.} Deterministically, the tests are counters reading the signs in a fixed order, with weighted failure indicators as values, and \cref{lem:fooling} with accuracy \(1/(32\log q)\) finds signs of failing weight at most \(1/(16\log q)\) in \(O(\log^2n)\) depth. With randomness, Markov's inequality shows that independent fair signs have failing weight at most \(1/(8\log q)\) with probability at least \(3/4\); we try \(O(\log n)\) independent sign vectors in parallel and keep the first that passes, in \(O(\log n)\) depth. Every center with a failing test is dropped. As there are at most \(2\log q\) rounds,
\[
  \sum_{s\in S\setminus T}k_s\;\le\;2\log q\cdot\frac{k_{\mathrm{tot}}}{8\log q}\;=\;\frac{k_{\mathrm{tot}}}{4} .
\]

\emph{Counts at surviving centers.} At a surviving center every test passes, so each child count \(k_{\mathrm{ch}}\) satisfies \(k_{\mathrm{ch}}\le k_{\mathrm{pre}}/2+\frac{C_{\mathrm{bal}}}2\sqrt{k_{\mathrm{pre}}\log q}\), and hence \(\sqrt{k_{\mathrm{ch}}}\le\sqrt{k_{\mathrm{pre}}/2}+C_{\mathrm{bal}}\sqrt{\log q}\). Let \(k_{\mathrm{init}}\) be the number of entries of \(\Gamma_s^{\ast}\) in \(\Gamma^{(r)}\) at the start of a pass, and \(k_{\mathrm{fin}}\) the final count of a single color of \(\Gamma^{(r)}\) after the \(\log q_{\mathrm{sub}}\) rounds of the pass. Iterating,
\begin{align*}
  \sqrt{k_{\mathrm{fin}}}&\;\le\;\sqrt{k_{\mathrm{init}}/q_{\mathrm{sub}}}+C_{\mathrm{bal}}\sqrt{\log q}\,\sum_{i\ge0}2^{-i/2}\;\le\;\sqrt{k_{\mathrm{init}}/q_{\mathrm{sub}}}+4C_{\mathrm{bal}}\sqrt{\log q},\\
  k_{\mathrm{fin}}&\;\le\;2k_{\mathrm{init}}/q_{\mathrm{sub}}+32C_{\mathrm{bal}}^2\log q .
\end{align*}
The second pass leaves the counts of colors outside \(\Gamma^{(2)}\) unchanged, so every color obeys the bound of one of the passes. Using \(k_{\mathrm{init}}<2q_{\mathrm{sub}}\) for \(\Gamma_s^{\mathrm{spk}}\) and \(k_{\mathrm{init}}<2q_{\mathrm{sub}}(d_{\mathrm{ctr}}+1)\) for \(\Gamma_s^{\mathrm{ctr}}\) proves the claim with \(C_{\mathrm{nom}}=8+32C_{\mathrm{bal}}^2\). Within a round, the components of all pairs, their imbalances and the test outcomes are computed via parallel aggregation over polynomially many items (Section~\ref{sec:model}).
\end{proof}

After balancing, we build the choices of \cref{lem:choices} at every surviving center with the current nominations. A choice at \(s\) with terminal mark \(b\) receives the \emph{label} \((a_s,b)\); an exit whose terminal mark equals \(a_s\) receives the label \((a_s,a')\) instead, where \(a'\) is the least color different from \(a_s\), and still fills its blank edge with \(a_s\). Two-path choices and nested fans have \(b\) present at \(s\), so every label consists of two distinct colors. Choices with a common label share their terminal mark or, for at most one further mark, are exits with mark \(a_s\); hence at most \(2C_{\mathrm{nom}}\log q\) choices at \(s\) share a label, and keeping one choice per label at every center leaves at least \(k_s/(6C_{\mathrm{nom}}\log q)\) choices at each \(s\in T\). The \emph{reserved set} \(V(\chi)\) of a choice \(\chi\) at \(s\) consists of \(s\) and the leaves of the spokes of \(\chi\); two choices at different centers \emph{conflict} if their reserved sets intersect.

\begin{lemma}[Selecting disjoint choices]\label{lem:select}
There is an absolute constant \(C_{\mathrm{sel}}\) such that, among \(N_{\mathrm{kept}}\) kept choices, one can select in \(O(\log n)\) deterministic depth at least \(N_{\mathrm{kept}}/(C_{\mathrm{sel}}\,q\,(d_{\mathrm{ctr}}+\log q))\) choices whose reserved sets are pairwise disjoint and whose labels, read as unordered pairs, are pairwise equal or disjoint.
\end{lemma}

\begin{proof}
\emph{A random matching of the palette.} Let \(p\) be a prime with \(\max\{5,q\}\le p<2\max\{5,q\}\), and identify \(\Gamma\) with distinct elements of \(\mathbb{F}_p\). For \(\lambda_0\in\mathbb{F}_p\) and \(\lambda_1\in\mathbb{F}_p^\times\), \emph{match} distinct colors \(x,x'\) with \((x-\lambda_0)(x'-\lambda_0)=\lambda_1\). Every color has at most one partner, because \(x\ne\lambda_0\) determines \(x'\). A fair bit orients all matched pairs in increasing or in decreasing order, and a choice is \emph{active} if its label is a matched pair in the chosen orientation. Since all labels at \(s\) have first color \(a_s\), at most one choice per center is active.

\emph{Activation probabilities.} Write \(\mathsf{Act}(x,x')\) for the event that the ordered pair \((x,x')\) is active. For uniform \((\lambda_0,\lambda_1)\) and orientation, each \(\lambda_0\notin\{x,x'\}\) determines \(\lambda_1\). For two disjoint unordered pairs, equating the two products gives an equation in \(\lambda_0\) whose quadratic terms cancel; if its linear coefficient vanished, the pairs would have equal sums and equal products and hence coincide. So at most one \(\lambda_0\) activates both, and for \(\{y,y'\}\cap\{x,x'\}=\varnothing\),
\begin{align*}
  \Pr\bigl[\mathsf{Act}(x,x')\bigr]&\;=\;\frac{p-2}{2p(p-1)}\;\ge\;\frac1{40q},\\
  \Pr\bigl[\mathsf{Act}(y,y')\bigm|\mathsf{Act}(x,x')\bigr]&\;\le\;\frac1{p-2}\;\le\;\frac2q .
\end{align*}
Pairs sharing exactly one color, and the same pair in opposite orientations, are never active together.

\emph{Expected conflicts.} Let \(\chi\) be a choice at \(s\), write \(\mathsf{Act}(\chi)\) for the event that it is active, and let \(N_{\mathrm{conf}}(\chi)\) be the number of active choices that conflict with it. A choice \(\chi'\) at a center \(t\ne s\) meets \(V(\chi)\) either at a leaf of \(\chi'\) or at \(t\) itself. Since the choices at \(t\) are spoke-disjoint, at most \(\mult_H(t,u)\) of them have \(u\) as a leaf, so at most \(d_{\mathrm{ctr}}\) choices at other centers have a given vertex \(u\) as a leaf; and at most \(d_{\mathrm{ctr}}\) vertices of \(V(\chi)\setminus\{s\}\) are centers, each holding fewer than \(q\) kept choices. As \(|V(\chi)|\le q\), at most \(2qd_{\mathrm{ctr}}\) choices conflict with \(\chi\). A conflicting choice with the same label lies at a center \(t\) with \(a_t=a_s\) and \(N[t]\cap N[s]\ne\varnothing\); by \cref{lem:balance} there are at most \(C_{\mathrm{nom}}(d_{\mathrm{ctr}}+\log q)\) such centers, each with at most one choice of this label. Hence, with \(C_{\mathrm{conf}}=C_{\mathrm{nom}}+4\),
\[
  \mathbb{E}\bigl[N_{\mathrm{conf}}(\chi)\bigm|\mathsf{Act}(\chi)\bigr]\;\le\;\frac2q\cdot2qd_{\mathrm{ctr}}+C_{\mathrm{nom}}(d_{\mathrm{ctr}}+\log q)\;\le\;C_{\mathrm{conf}}(d_{\mathrm{ctr}}+\log q).
\]

\emph{Thinning.} Mark every center with a pairwise independent rate \(p_{\mathrm{mark}}\in[1/(4C_{\mathrm{conf}}(d_{\mathrm{ctr}}+\log q)),\,1/(2C_{\mathrm{conf}}(d_{\mathrm{ctr}}+\log q))]\), realized exactly by \cref{lem:pairwise} over a prime of polynomial size, and \emph{retain} an active choice if its center is marked and no conflicting active choice has a marked center. Retained choices are pairwise disjoint, and their labels are matched pairs. Write \(\mathsf{Ret}(\chi)\) for the event that \(\chi\) is retained and \(N_{\mathrm{ret}}\) for the number of retained choices. By pairwise independence,
\begin{align*}
  \Pr\bigl[\mathsf{Ret}(\chi)\bigm|\mathsf{Act}(\chi)\bigr]&\;\ge\;p_{\mathrm{mark}}-p_{\mathrm{mark}}^2\,C_{\mathrm{conf}}(d_{\mathrm{ctr}}+\log q)\;\ge\;\frac{p_{\mathrm{mark}}}2,\\
  \mathbb{E}N_{\mathrm{ret}}&\;\ge\;\frac{N_{\mathrm{kept}}}{40q}\cdot\frac{p_{\mathrm{mark}}}2\;\ge\;\frac{N_{\mathrm{kept}}}{320\,C_{\mathrm{conf}}\,q\,(d_{\mathrm{ctr}}+\log q)},
\end{align*}
which gives the claim with \(C_{\mathrm{sel}}=320C_{\mathrm{conf}}\).

\emph{Enumeration.} We enumerate all parameters \((\lambda_0,\lambda_1)\), orientations and marking seeds, polynomially many in total, and keep the trial with the most retained choices; it retains at least the expectation. Listing the conflicting pairs once by sorting vertex incidences, every trial is evaluated by parallel aggregation in \(O(\log n)\) depth.
\end{proof}

After the selection, we perform all exits and fill them, and rotate both paths of every two-path choice. The retained choices are vertex-disjoint, so by \cref{lem:rotations} the result is proper, every center still misses its mark unless its retained choice is an exit, and every terminal leaf of a retained choice still misses its terminal mark. Each retained nested fan \(\chi\) now receives a bit, \(0\) for its short and \(1\) for its long prefix. For an assignment \(x\) of these bits, let \(\psi_x\) denote the resulting coloring. In \(\psi_x\), the colorings for the two values of the bit of a fan \(\chi'\) at \(t\) differ only on the spokes of its long prefix. In particular the set of colors present at \(t\) does not depend on the bit, and at a leaf \(u\ne t\) of \(\chi'\) only edges between \(u\) and \(t\) can differ. By \cref{lem:usable}(b), applied with all other bits fixed, at least one value of the bit of \(\chi\) makes \(\chi\) \emph{usable}, that is, gives it a usable terminal leaf with respect to its label \((a_s,b)\).

The obstacle to choosing the bits deterministically is that the alternating path that decides usability can pass through many other fans and depend on their bits. The next lemma shows that, with good probability, it depends on only logarithmically many of them, by reading the path from both of its ends.

\begin{lemma}[Reading an alternating path from both ends]\label{lem:both-ends}
Fix a retained nested fan \(\chi\) at \(s\) with label \((a,b)\), and fix its bit. Starting at \(s\) with its edge of color \(b\), trace the \((a,b)\)-component of \(s\) in \(\psi_x\), reading the bit of another fan only when the next vertex of the trace depends on it. For integers \(k_{\mathrm{fw}},k_{\mathrm{rev}}\ge1\), if the other bits are independent and fair, the probability that more than \(k_{\mathrm{fw}}+k_{\mathrm{rev}}-1\) bits are read is at most \(2^{-k_{\mathrm{fw}}}+2|V(H)|\,2^{-k_{\mathrm{rev}}}\).
\end{lemma}

\begin{proof}
The idea is that every bit read by the trace can be blamed on a fair coin flip that some trace had to win. A read at a leaf of a fan is such a flip: one value of the bit continues to the center, and the other stops the trace. A read at a center costs nothing in the forward direction, since both values continue; but the trace then leaves the center along a spoke that depends on the bit, and the same path traced backwards, on arriving at the leaf of that spoke, must win a fair test on the same bit. Winning many fresh tests is unlikely in either direction, and the backward trace has only \(2|V(H)|\) possible starting instructions.

\emph{What a bit can change.} Reserved sets are disjoint, so the edges at a vertex \(v\) depend on at most one bit, that of the fan whose reserved set contains \(v\). Suppose that the trace is at \(v\) and needs its edge of color \(c\in\{a,b\}\). If \(v\) is the center \(t\) of a fan \(\chi'\), then \(c\) is present at \(t\) for both values of its bit or for neither, and only the edge carrying \(c\) can vary. If \(v=u\) is a leaf of \(\chi'\) with \(u\ne t\), suppose that for one value \(c\) lies on an edge \(ut\). Then no other edge at \(u\) has color \(c\) for that value, hence for either value, so for the other value \(c\) lies on an edge \(ut\) as well, giving the same next vertex \(t\), or \(u\) has no edge of color \(c\). Thus a read at a leaf decides between continuing to the center and stopping; we call it a \emph{leaf test}, which \emph{passes} if the trace continues.

\emph{Forward tests.} A leaf test on a bit not read before passes with probability exactly \(1/2\), conditional on everything read so far. Hence the forward trace passes at least \(k_{\mathrm{fw}}\) such fresh tests with probability at most \(2^{-k_{\mathrm{fw}}}\).

\emph{Charging to the reverse trace.} Since \(s\) misses \(a\), the realized trace follows a simple path \(P\) from \(s\) to its other endpoint \(v_{\mathrm{end}}\). Consider a bit of a fan \(\chi'\) with center \(t\) that the forward trace reads, and its first read. If this read is a leaf test at \(u\), either it passes, so that \(P\) contains an edge \(ut\) traversed toward \(t\), or the trace stops; the latter happens at most once. If the first read occurs at \(t\), the realized value sends the trace along a spoke \(tu\), and the other value puts \(c\) on a spoke to a different leaf, since otherwise the next vertex would not depend on the bit. Then, for the other value, \(u\) has no edge of color \(c\) at all, because its edges other than those to \(t\) do not depend on the bit. So the reverse trace along \(P\), arriving at \(u\) and asking for \(c\), performs a passing leaf test on this bit. The test is fresh for the reverse trace: an earlier reverse read of this bit would have occurred at a vertex of \(V(\chi')\) and either moved the reverse trace to \(t\), which it visits right after \(u\), contradicting that \(P\) is simple, or stopped it. Distinct bits give distinct tests. Hence every bit read by the forward trace, except possibly one at which it stops, is charged to a distinct passing fresh test of the forward trace or of the reverse trace.

\emph{Reverse tests.} The reverse trace starts at \(v_{\mathrm{end}}\) with the color of the last edge of \(P\). For each fixed starting vertex and starting color in \(\{a,b\}\), the trace from it passes at least \(k_{\mathrm{rev}}\) fresh leaf tests with probability at most \(2^{-k_{\mathrm{rev}}}\), as in the forward case, and the realized reverse trace is one of these \(2|V(H)|\) traces. If neither tail event occurs, the number of bits read is at most
\[
  (k_{\mathrm{fw}}-1)+(k_{\mathrm{rev}}-1)+1\;=\;k_{\mathrm{fw}}+k_{\mathrm{rev}}-1 .
\qedhere
\]
\end{proof}

\begin{lemma}[Choosing the prefixes]\label{lem:prefixes}
In \(O(\log n)\) depth, after an \(O(\log^2n)\)-depth preprocessing performed once, one can deterministically choose the bits of all retained nested fans so that at least a third of them are usable.
\end{lemma}

\begin{proof}
Test a fan \(\chi\) by reading its own bit and then tracing as in \cref{lem:both-ends}, with \(k_{\mathrm{fw}}=6\) and \(k_{\mathrm{rev}}=\lceil\log|V(H)|\rceil+7\); reject if more than \(k_{\mathrm{fw}}+k_{\mathrm{rev}}-1\) other bits would be read, and otherwise accept exactly when the terminal leaf selected by the bit lies outside the traced component. Acceptance implies usability. Under independent fair bits, \(\chi\) is usable with probability at least \(1/2\), and the trace is truncated with probability at most \(1/32\). The test is a decision tree of depth at most \(k_{\mathrm{tree}}=\lceil\log|V(H)|\rceil+13\) that reads distinct bits, so acceptance is a disjoint union of at most \(2^{k_{\mathrm{tree}}}\) conjunctions of literals. Under the small-bias bits of \cref{lem:small-bias} with \(\eps_{\mathrm{bias}}=2^{-k_{\mathrm{tree}}}/32\), the acceptance probability is therefore at least \(1/2-1/32-1/32>1/3\). Hence some assignment in the list makes at least a third of the fans usable. For every assignment in parallel, we perform the rotations, compute the \((a,b)\)-components of all labels (Section~\ref{sec:model}), and count the usable fans; we keep the best assignment. The underlying field depends only on \(|V(H)|\), which bounds the number of fans, so it is constructed once for all phases.
\end{proof}

Every two-path choice is usable after its rotation, by \cref{lem:usable}(a). For each retained usable choice, \emph{designate} the blank terminal spoke at one usable terminal leaf. The two endpoints of a designated spoke miss the two colors of its label, one each, and lie in different components of their two-color subgraph. Designated spokes are pairwise vertex-disjoint, and the labels of designated spokes, as unordered pairs, are equal or disjoint. The following lemma colors most of them; it is the fixed-pair completion of~\cite{ghy}.

\begin{lemma}[Fixed-pair completion]\label{lem:fixed-pair}
Let \(\psi\) be a proper partial coloring, \(\{a,b\}\) a pair of colors, and \(F\) a set of pairwise vertex-disjoint blank edges such that every \(e\in F\) has one endpoint missing \(a\) and the other missing \(b\), and its endpoints lie in different \((a,b)\)-components. Interchanging \(a\) and \(b\) on some \((a,b)\)-components and coloring blank edges of \(F\) with \(a\) or \(b\) colors at least two thirds of \(F\) properly, in \(O(\log n)\) depth.
\end{lemma}

\begin{proof}
Let \(H^+_{a,b}\) consist of the \((a,b)\)-subgraph of \(\psi\) together with \(F\). An endpoint of a blank edge in \(F\) misses one of the two colors and meets one blank edge of \(F\), so \(H^+_{a,b}\) has maximum degree two. Coloring a path or an even cycle of \(H^+_{a,b}\) alternately with \(a\) and \(b\) either keeps or interchanges the colors of each original component on it, and colors its blank edges properly. On a cycle, the old edges at the two ends of a blank edge have different colors, because the ends miss different colors; so the old edges, read around the cycle while skipping the blank edges, alternate in color, and their number is even. An odd cycle therefore contains an odd number of blank edges. It cannot contain exactly one, since the old edges would then form a single path joining the two endpoints of that blank edge inside one original component. So every odd cycle contains at least three blank edges, and leaving one blank edge per odd cycle uncolored loses at most a third of \(F\). Components, ranks and parities are computed in \(O(\log n)\) depth (Section~\ref{sec:model}).
\end{proof}

\begin{proof}[Proof of \cref{lem:multi}]
A phase consists of the lists and marks, the balancing of \cref{lem:balance}, the choices and labels, the selection of \cref{lem:select}, the exits and two-path rotations, the prefixes of \cref{lem:prefixes}, and the fixed-pair completion of \cref{lem:fixed-pair}, applied to all designated spokes of each active pair simultaneously; distinct pairs use disjoint colors, so these completions are compatible (\cref{lem:kempe}(b)). Every exit colors its blank edge, at least a third of the non-exit retained choices are designated, and at least two thirds of these are colored, so at least \(2/9\) of the retained choices color a blank edge, and distinct retained choices color distinct blank edges. By \cref{lem:balance,lem:select} the number of retained choices is at least
\[
  \frac{1}{C_{\mathrm{sel}}\,q\,(d_{\mathrm{ctr}}+\log q)}\sum_{s\in T}\frac{k_s}{6C_{\mathrm{nom}}\log q}
  \;\ge\;\frac{k_{\mathrm{tot}}}{8C_{\mathrm{sel}}C_{\mathrm{nom}}\,q\log q\,(d_{\mathrm{ctr}}+\log q)} .
\]
Since \(k_{\mathrm{tot}}\) is at least the number of blank edges, every phase colors a fraction \(\Omega(1/(q\log q\,(d_{\mathrm{ctr}}+\log q)))\) of the remaining blank edges, and \(O(q\log q\,(d_{\mathrm{ctr}}+\log q)\log n)\) phases suffice. Rotations move blank edges only along spokes of their centers, and interchanges and fills create no blank edges, so every blank edge remains a spoke of a center; the hypotheses concern the fixed multigraph and hold in every phase.

The balancing takes \(O(\log q)\) steps of \(O(\log^2n)\) deterministic or \(O(\log n)\) randomized depth. Every other step of a phase takes \(O(\log n)\) depth, by \cref{lem:choices,lem:select,lem:prefixes,lem:fixed-pair} and the primitives of Section~\ref{sec:model}, after the one-time preprocessing of \cref{lem:prefixes}. This gives the stated depth per phase, and the randomized steps fail with polynomially small probability.
\end{proof}

\begingroup
\small
\let\standardbibitem\bibitem
\RenewDocumentCommand{\bibitem}{o m}{%
  \IfNoValueTF{#1}{\standardbibitem{#2}}{%
    \ifstrequal{#2}{cgg}{\standardbibitem[CGGRT26]{#2}}{\standardbibitem[#1]{#2}}}}
\AtBeginEnvironment{thebibliography}{\setlength{\parskip}{0pt}}
\bibliographystyle{alpha}
\bibliography{references}
\endgroup

\end{document}